\documentclass[10pt]{article}

\usepackage{authblk}
\usepackage{natbib}
\usepackage{mathtools}
\usepackage{amsmath}
\usepackage{amsthm}
\usepackage{amssymb}
\usepackage{amsbsy}
\usepackage{amsfonts}
\usepackage{amscd}
\usepackage{mathrsfs}
\usepackage{bm}
\usepackage{breqn}
\usepackage{color, soul}
\usepackage{enumerate}
\usepackage{empheq}
\usepackage{rotating}
\usepackage{ftnxtra}
\usepackage{fnpos}
\usepackage[titletoc,toc,title]{appendix}
\usepackage{euscript}
\usepackage{graphicx}
\usepackage{epsfig}
\usepackage{epstopdf}
\DeclareGraphicsExtensions{.pdf,.png,.jpg,.eps}
\usepackage{pstool}
\usepackage{upgreek}
\usepackage{mathrsfs}

\usepackage{psfrag}

\numberwithin{equation}{section}

\theoremstyle{plain}	
\newtheorem{thm}{Theorem}[section]

\newtheorem{prop}[thm]{Proposition}
\newtheorem*{prop*}{Proposition} 
\theoremstyle{definition}	

\newtheorem{remark}[thm]{Remark}

\usepackage{graphicx}
\usepackage{lipsum}

\usepackage{caption}
\usepackage{subcaption}

\usepackage{hyperref}
\hypersetup{colorlinks=true, linkcolor=blue}
\hypersetup{colorlinks=true,citecolor=blue}

\DeclareMathAlphabet{\mathpzc}{OT1}{pzc}{m}{it}

\usepackage{amsmath, amsthm, amssymb}

\usepackage{cleveref}

\DeclarePairedDelimiter\abs{\lvert}{\rvert}

\makeatletter
\newsavebox{\@brx}
\newcommand{\llangle}[1][]{\savebox{\@brx}{\(\m@th{#1\langle}\)}%
  \mathopen{\copy\@brx\mkern2mu\kern-0.9\wd\@brx\usebox{\@brx}}}
\newcommand{\rrangle}[1][]{\savebox{\@brx}{\(\m@th{#1\rangle}\)}%
  \mathclose{\copy\@brx\mkern2mu\kern-0.9\wd\@brx\usebox{\@brx}}}%
\let\oldabs\abs
\def\abs{\@ifstar{\oldabs}{\oldabs*}}
\makeatother

\usepackage{accents}

    {\end{bmatrix}}%

\usepackage{enumitem}

\usepackage[utf8]{inputenc}
\usepackage{dutchcal}
\usepackage{multirow}

\renewcommand{\arraystretch}{2.0}

\usepackage{xcolor}

\usepackage{setspace}

\usepackage{hyperref} 

\newcommand{\n}{\accentset{1}{\boldsymbol{\mathsf{n}}}}

\newcommand{\nn}{\accentset{2}{\boldsymbol{\mathsf{n}}}}

\usepackage{adjustbox}
\usepackage{graphicx}

\usepackage{makecell}

\begin{document}


\title{\textbf{Universal Deformations of Ideal \\Fiber-Reinforced Solids}}

\author[1]{Seyedemad Motaghian\thanks{e-mail: em.motaghian@ut.ac.ir}}
\author[2,3]{Arash Yavari\thanks{Corresponding author, e-mail: arash.yavari@ce.gatech.edu}}

\affil[1]{\small \textit{College of Engineering, University of Tehran, Tehran, Iran}}
\affil[2]{\small \textit{School of Civil and Environmental Engineering, Georgia Institute of Technology, Atlanta, GA 30332, USA}}
\affil[3]{\small \textit{The George W. Woodruff School of Mechanical Engineering, Georgia Institute of Technology, Atlanta, GA 30332, USA}}

\maketitle

\begin{abstract}
In this paper, we classify the universal deformations of compressible isotropic Cauchy elastic solids reinforced by a single family of inextensible fibers. We consider several fiber distributions in the reference configuration and investigate universal deformations that map the fibers into straight lines or planar curves with nonzero curvature. First, we classify universal deformations that map inextensible fibers into straight lines for three fiber distributions in the reference configuration, namely, cylindrically radial, concentric circular, and spherically radial. For cylindrically radial fibers, we identify two families of universal deformations, provided that at least one of the principal invariants of the right Cauchy--Green tensor is nonconstant: (i) \textit{Family $S_1$} of combined straightening and shearing deformations of a cylindrical shell sector, and (ii) \textit{Family $S_2$} consisting of combined radial deformation, bending, torsion, extension, and shearing of a cylindrical sector. When all three principal invariants are constant, we show that a family of homogeneous deformations (\textit{Family $0_S$}) and a subset of \textit{Family $S_2$} deformations are universal. Moreover, we show that no universal deformation maps concentric circular fibers into straight lines, whereas \textit{Family $P_1$}, consisting of radial deformations of a spherical shell of the form $r=R+a_0$, is the only family of universal deformations that maps spherically radial fibers into straight lines. We then investigate universal deformations mapping initially straight fibers into planar curves with nonzero curvature, considering fibers parallel to the X-axis and cylindrically radial fibers. Assuming that two principal invariants of the right Cauchy--Green tensor are functionally independent, we find two families of universal deformations for each fiber distribution. 
The first family (\textit{Family $X_1$} and \textit{Family $S_3$}) describes the straightening of a cylindrical sector into a rectangular block, followed by an in-plane deformation.
The second family (\textit{Family $X_2$} and \textit{Family $S_4$}) combines an in-plane deformation with a uniform stretch along the constant binormal direction. We also investigate the case of mutually parallel gradients of the principal invariants and show that, in several subcases, no additional families of universal deformations arise. However, the classification of universal deformations for which the gradients of the principal invariants are mutually parallel and aligned with an eigenvector of the Finger deformation tensor remains an open problem. Finally, we show that Family $5$ deformations are universal provided that the inextensibility constraint is satisfied, whereas homogeneous deformations cannot map the initially straight inextensible fibers into planar curves of nonzero curvature.
\end{abstract}

\begin{description}
\item[Keywords:] Universal deformations, fiber-reinforced solids, inextensible fibers, inextensibility constraint, Cauchy elasticity.
\end{description}

\tableofcontents

\section{Introduction}
A deformation is said to be \emph{universal} for a given class of elastic solids if it can be sustained only by applying boundary tractions, in the absence of body forces. Thus, a universal deformation is independent of the particular material response within the specified class. In nonlinear elasticity, universal deformations have long played an important role both experimentally \citep{Rivlin1951} and theoretically \citep{Tadmor2012,Goriely2017}.

For compressible isotropic elastic solids,   \citet{Ericksen1955} showed that homogeneous deformations are the only universal deformations. In another seminal work, motivated by earlier works of Ronald Rivlin \citep{Rivlin1948,Rivlin1949a,Rivlin1949b}, \citet{Ericksen1954} identified four families of universal deformations for incompressible isotropic elastic solids. A deformation with constant principal strain invariants was not considered in Ericksen's study, as he assumed that any such deformation must necessarily be homogeneous. However, \citet{Fosdick1966} provided counterexamples to this conjecture. Subsequently, \citet{SinghPipkin1965} and \citet{KlingbeilShield1966} independently discovered a fifth family of inhomogeneous universal deformations with constant principal
invariants. The possibility of further inhomogeneous universal deformations possessing constant principal invariants has yet to be established.

Since Ericksen's pioneering work, universal deformations have been investigated for a broader range of material classes. \citet{Yavari2021} found universal deformations of inhomogeneous isotropic solids. For anisotropic solids, \citet{Ericksen1954Anisotropic} and \citet{Adkins1955a,Adkins1955b} investigated particular families of deformations for some cases of anisotropy. A systematic study of universal deformations for transversely isotropic, orthotropic, and monoclinic solids was carried out in \citep{YavariGoriely2021,Yavari2022Universal}. In anisotropic elasticity, universal deformations with finite eigenstrains have been studied for compressible \citep{YavariGoriely2016} and incompressible \citep{Goodbrake2020} elastic bodies. Ericksen's problem has also been extended to the setting of linear elasticity, with studies addressing universal displacements in inhomogeneous \citep{YavariGoriely2022}, anisotropic \citep{Yavari2020}, and anelastic \citep{Yavari2022Anelastic-Universality} linear elastic solids.

Universal deformations in Cauchy elasticity have been investigated in recent studies. In a Cauchy elastic solid, stress at a given point and at an instance of time is a function of strain at that point and that exact moment in time, without requiring the existence of an energy function \citep{Cauchy1828,Truesdell1952,YavariGoriely2025Cauchy}. In fact, hyperelasticity is a special case of Cauchy elasticity where such a function exists. For inhomogeneous isotropic Cauchy elastic solids, it was shown that the sets of universal deformations of isotropic Cauchy elasticity and isotropic hyperelasticity are identical, in both compressible and incompressible materials \citep{Yavari2024Cauchy}. In another study \citep{MotaghianYavari2026}, it was further proved that for compressible and incompressible transversely isotropic, orthotropic, and monoclinic solids, the sets of universal deformations and universal material preferred directions coincide with those previously obtained in the hyperelastic case. This demonstrates that universal deformations and material preferred directions are independent of whether the constitutive equation is derived from an energy function. Moreover, \citet{YavariSfyris2025} showed that the sets of universal displacements for anisotropic linear Cauchy elastic solids and anisotropic linear hyperelastic solids coincide.

Compressible fiber-reinforced solids with inextensible fibers are an important class of internally constrained materials in engineering. This class of materials can be used to model various natural and engineered solids, including fibrous biological tissues and fiber-reinforced elastomeric composites, in which a soft matrix is reinforced by stiff fibers. Several studies have investigated specific families of deformations in ideal fiber-reinforced solids, including spherically radial deformations of hollow spheres reinforced with spherically radial ideal fibers \citep{Erdemir2007} and plane deformations of solids reinforced with inextensible fibers \citep{Pipkin1971,Pipkin1974,Pipkin1979}. However, relatively few studies have investigated universal deformations in fiber-reinforced solids. \citet{Beskos1972,Beskos1973} studied universal deformations in compressible and incompressible isotropic elastic bodies reinforced with inextensible fibers. In \citep{Beskos1972}, he examined whether the universal deformations identified for incompressible isotropic solids also satisfy the universality conditions for compressible solids reinforced with ideal fibers. Considering several fiber distributions including straight, radial, circumferential, and helical fibers, he showed that all the resulting universal deformations are homogeneous, except for shearing of a circular-tube sector reinforced with circumferential fibers. \citet{Beatty1978} determined the fiber distributions for which homogeneous deformations are universal in solids reinforced with a single family of inextensible fibers. Only three such fiber distributions were found to exist, and in all three cases, the fibers remain straight in both the reference and deformed configurations. Assuming a uniform distribution of straight ideal fibers, \citet{Yavari2024Fibers} characterized the universal displacements of fiber-reinforced anisotropic linear elastic solids. It was shown that the presence of inextensible fibers enlarges the set of universal displacements for all material symmetry classes except triclinic and cubic.

In a recent work, \citet{Yavari2025Fibers} initiated a systematic study of universal deformations of compressible isotropic Cauchy elastic solids reinforced by a single family of inextensible fibers. In particular, a uniform distribution of straight fibers parallel to a fixed direction in the reference configuration was considered. It was shown that the universality constraints depend explicitly on the geometry of the deformed fibers, a feature that distinguishes the inextensibility constraint from isotropic internal constraints such as incompressibility. When the deformed fibers remain straight, a complete classification was obtained. It was shown that, when at least one of the principal invariants is nonconstant, the deformed fiber direction must be an eigenvector of the Finger tensor and the principal invariants can vary only along the fibers. The universality constraints then impose strong geometric restrictions on the surfaces orthogonal to the deformed fibers, which must be planes, circular cylinders, or spheres. 
This analysis led to the identification of, in addition to homogeneous deformations, an inhomogeneous family consisting of combined bending and stretching deformations.
The case in which initially straight fibers deform into curves of non-vanishing curvature was also considered, but a complete classification was left open. The present work is a continuation of that study and makes substantial further progress toward the classification of universal deformations of ideal fiber-reinforced solids. In addition to considering several nonuniform fiber distributions in the reference configuration, including cylindrically radial, concentric circular, and spherically radial fibers, one obtains new classes of universal deformations in which initially straight fibers are mapped into planar curves of non-vanishing curvature. Thus, the present analysis substantially extends the results of \citet{Yavari2025Fibers} both in terms of the admissible fiber geometries in the reference configuration and the geometry of the fibers in the deformed configuration.

This paper is organized as follows. In \S\ref{Sec:NonlinearElasticity} we provide a brief review of the fundamental concepts of nonlinear elasticity. In \S\ref{Sec:Fibers to Straight Lines} we determine the universal deformations of ideal fiber-reinforced compressible isotropic Cauchy elastic solids that map fibers with various distributions in the reference configuration into straight lines. These distributions include cylindrically radial, concentric circular, and spherically radial fibers. In \S\ref{Sec:Straight fibers to Planar curves} we investigate the universal deformations that map straight fibers parallel to the $X$-axis and cylindrically radial fibers into planar curves with nonzero curvature. Conclusions are given in \S\ref{Sec:Conclusions}.

\section{Nonlinear Elasticity} \label{Sec:NonlinearElasticity}

\paragraph{Kinematics and balance of linear and angular momenta.}
This section provides a brief review of some basic concepts of nonlinear elasticity. In nonlinear elasticity, a deformation is defined as a mapping $\varphi:\mathcal{B}\rightarrow\mathcal{S}$ from the undeformed stress-free body $\mathcal{B}$, identified with the Riemannian manifold $(\mathcal{B},\mathbf{G})$, into the Riemannian ambient space $(\mathcal{S},\mathbf{g})$. Note that $(\mathcal{S},\mathbf{g})$ is the Euclidean $3$-space and $(\mathcal{B},\mathbf{G})$ is an embedded submanifold of the Euclidean $3$-space, and hence the material metric $\mathbf{G}$ and the ambient space metric $\mathbf{g}$ are both flat. The deformation gradient is the tangent map of $\varphi$ at each point $X \in \mathcal{B}$, i.e., $\mathbf{F}(X):T_{X}\mathcal{B}\rightarrow T_{\varphi(X)}\mathcal{S}$, with components $F^a{}_{A}(X)=\frac{\partial \varphi^a}{\partial X^A}(X)$, where $\{x^a \}$ and $\{X^A\}$ are local coordinate charts on $\mathcal{S}$ and $\mathcal{B}$, respectively. 
Transpose of $\mathbf{F}$ is a linear map $\mathbf{F}^{\textsf{T}}(X): T_{x}\mathcal{S} \rightarrow T_{X}\mathcal{B}$, where $T_{x}\mathcal{S}$ and $T_{X}\mathcal{B}$ are the tangent spaces to $\mathcal{S}$ at $x=\varphi(X)$ and to $\mathcal{B}$ at $X$, respectively, such that for each $\mathbf{V} \in T_{X}\mathcal{B}$ and $\mathbf{v} \in T_{x} \mathcal{S}$, $\llangle \mathbf{FV},\mathbf{v} \rrangle_{\mathbf{g}} =\llangle\mathbf{V},\mathbf{F}^{\textsf{T}}\mathbf{v}\rrangle_{\mathbf{G}}$. In components, it reads $\left(F^{\textsf{T}}\right)^A{}_{a}=g_{ab}\,F^b{}_{B}\,G^{AB}$.
The dual of the deformation gradient, denoted by $\mathbf{F}^\star(X): T^*_{x}\mathcal{S} \rightarrow T^*_{X}\mathcal{B}$, where $T^*_{x}\mathcal{S}$ and $T^*_{X}\mathcal{B}$ are the cotangent spaces to $\mathcal{S}$ at $x=\varphi(X)$ and to $\mathcal{B}$ at $X$, respectively, is defined by
\begin{equation} \label{eq: Dual of the deformation gradient}
	\mathbf{F}^\star = F^a{}_A\,dX^A \otimes \frac{\partial}{\partial x^a} \,.
\end{equation}
The right Cauchy--Green tensor is defined as $\mathbf{C}(X)=\mathbf{F}^{\textsf{T}}(X)\,\mathbf{F}(X): T_{X}\mathcal{B} \rightarrow T_{X}\mathcal{B}$.
Its associated tensor $\mathbf{C}^\flat$ ($\flat$ is the flat operator induced by the metric $\mathbf{G}$) is the pull-back of the spatial metric, i.e. $\mathbf{C}^\flat=\varphi^* \mathbf{g}$ with components $C_{AB}=F^a{}_{A} \,F^b{}_{B} \,g_{ab}$ \citep{marsden1983mathematical}. 
We can similarly define the push-forward of the material metric as $\mathbf{c}^\flat=\varphi_* \mathbf{G}: T_x\mathcal{S}\rightarrow T_x^*\mathcal{S}$ which in components reads $c_{ab}=F^{-A}{}_{a} \,F^{-B}{}_{b} \, G_{AB}$, where $F^{-A}{}_{a}$ are components of $\mathbf{F}^{-1}$. The Finger deformation tensor $\mathbf{b}^\sharp=\varphi_* \mathbf{G}^\sharp: T_x^*\mathcal{S}\rightarrow T_x\mathcal{S}$ is the inverse of $\mathbf{c}^\flat$ and has components $b^{ab}=F^{a}{}_{A} \,F^{b}{}_{B} \, G^{AB}$.
The principal invariants of the tensor $\mathbf{b}$ are given as \citep{Ogden1984}
\begin{equation}\label{eq:Principal invariants}
	I_1 =\operatorname{tr}\mathbf{b}\,,\qquad
	I_2 =\frac{1}{2}\left(I_1^2-\operatorname{tr}\mathbf{b}^2\right)    \,,\qquad
	I_3 =\det \mathbf{b}.
\end{equation}
Note that since the principal invariants of $\mathbf{b}$ and $\mathbf{C}$ are the same, \eqref{eq:Principal invariants} can equivalently be expressed in terms of $\mathbf{C}$.

In the absence of body forces, the balance of linear momentum in terms of the Cauchy stress $\boldsymbol{\sigma}$ reads
\begin{equation} \label{eq:Balance of linear momentum-Cauchy stress}
	\operatorname{div}\boldsymbol{\sigma}=0 \,.
\end{equation}
In components, \eqref{eq:Balance of linear momentum-Cauchy stress} is written as
\begin{equation} \label{eq:Balance of linear momentum-Cauchy stress-Components}
	\sigma^{ab}{}_{|b}=\frac{\partial \sigma^{ab}}{\partial x^b}+\gamma^a{}_{bc} \,\sigma^{cb}
	+\gamma^b{}_{bc} \,\sigma^{ac}=0\,,
\end{equation}
where $\gamma^a{}_{bc}$ denotes the Christoffel symbols associated with the spatial metric $\mathbf{g}$. Note that the balance of angular momentum is equivalent to the symmetry of the Cauchy stress, i.e., $\sigma^{ab}=\sigma^{ba}$ or $\boldsymbol{\sigma}=\boldsymbol{\sigma}^\star$. We can also express the balance of linear momentum in terms of the first Piola-Kirchhoff stress $\mathbf{P}$ as follows 
\begin{equation} \label{eq:Balance of linear momentum- First Piola stress}
	\operatorname{Div}\mathbf{P}=0 \,,
\end{equation}
which in components reads
\begin{equation} \label{eq:Balance of linear momentum- First Piola stress-Components}
	P^{aA}{}_{|A}= \frac{\partial P^{aA}}{\partial X^A}+\Gamma^A{}_{AB} \, P^{aB}
	+\gamma^a{}_{bc} \, F^b{}_A P^{cA}=0 \,,
\end{equation}
where $\Gamma^A{}_{BC}$ denotes the Christoffel symbols associated with the material metric $\mathbf{G}$. The first Piola–Kirchhoff stress and the Cauchy stress are related by $P^{aA}=J \,F^{-A}{}_{b} \, \sigma^{ba}$, where $J$ is the Jacobian of deformation given as
\begin{equation} \label{eq:Jacobian}
	J=\sqrt{\frac{\det\mathbf{g}}{\det\mathbf{G}}}\det\mathbf{F} \,.
\end{equation}
The symmetry of the Cauchy stress then implies that $\mathbf{P}\mathbf{F}^{\star}=\mathbf{F}\mathbf{P}^{\star}$.
\paragraph{Constitutive equations.}
For homogeneous isotropic hyperelastic solids the energy function (per unit undeformed volume) depends on the principal invariants of the right Cauchy--Green tensor, i.e., $W=W(I_1,I_2,I_3)$. The Cauchy stress is then represented as \citep{DoyleEricksen1956} 
\begin{equation} \label{eq:Constitutive-Hyperelastic-Cauchy stress}
	\sigma^{ab}=\frac{2}{\sqrt{I_3}}\left[W_1b^{ab}+(I_2W_2+I_3W_3)g^{ab}-I_3W_2\,c^{ab}\right]
	\,,
\end{equation}
where $W_i=W_i(X,I_1,I_2,I_3)=\frac{\partial W(X,I_1,I_2,I_3)}{\partial I_i}, \, i=1,2,3$, and $c^{ab}=c_{mn} \,g^{ma} \,g^{nb}$.

In Cauchy elasticity, however, an energy function does not necessarily exist. In a Cauchy elastic solid, the stress at a given point and instant is an explicit function of the strain at that same point and time \citep{YavariGoriely2025Cauchy}. The first and second Piola–Kirchhoff stress tensors have the functional forms $\mathbf{P}=\hat{\mathbf{P}}(X,\mathbf{F},\mathbf{G},\mathbf{g})$ and $\mathbf{S}=\hat{\mathbf{S}}(X,\mathbf{C}^\flat,\mathbf{G})$, respectively \citep{Truesdell1952,TruesdellNoll2004,Ogden1984}. For a homogeneous isotropic Cauchy elastic solid, the Cauchy stress is expressed as
\begin{equation} \label{eq:Constitutive-Cauchyelast-Cauchy stress}
	\boldsymbol{\sigma}^\sharp= \alpha \,\mathbf{g}^\sharp 
	+\beta \,\mathbf{b}^\sharp+\gamma \,\mathbf{c}^\sharp \,,
\end{equation}
where $\alpha=\alpha (I_1,I_2,I_3)$, $\beta=\beta (I_1,I_2,I_3)$ and $\gamma=\gamma (I_1,I_2,I_3)$ are some arbitrary response functions.

\paragraph{Compressible isotropic Cauchy elastic bodies reinforced by inextensible fibers.}
We assume that a homogeneous isotropic compressible Cauchy elastic solid is reinforced by a single family of inextensible fibers. At each point of the undeformed body, the unit tangent vector to the fiber is represented as 
\begin{equation} \label{eq:N-General}
	\mathbf{N}(X)=N^A \,\frac{\partial}{\partial {X}^A}\,,
\end{equation}
where $\{X^A\}$ is a coordinate chart in the reference configuration. Since $\mathbf{N}$ is a unit vector, we have $\mathbf{N}\cdot\mathbf{N} = \llangle \mathbf{N},\mathbf{N} \rrangle_{\mathbf{G}}=N^A \,N^B \,G_{AB}=1$. The tangent vector to the corresponding deformed fiber in the current configuration at $x=\varphi (X)$ is given as
\begin{equation} \label{eq:n-General}
	\mathbf{n}(x)= \mathbf{F}(X)\,\mathbf{N}(X)\,,
\end{equation}
which in components reads $n^a=F^a{}_{A} \,N^A$. Considering the lengths of an infinitesimal undeformed fiber $d\ell_0$ and its corresponding deformed fiber $d\ell$, we have $d\ell^2=g_{ab} \,F^{a}{}_{A} \,F^{b}{}_{B} \,N^A \,N^B \,d\ell_0^2=C_{AB} \,N^A \,N^B \,d\ell_0^2$. Since the fibers are inextensible, the length of an infinitesimal fiber is preserved under deformation, i.e., $d\ell_0=d\ell$. This implies that $C_{AB} \,N^A \,N^B=1$, or
\begin{equation} \label{eq:Inextensibility Constraint}
	\llangle \mathbf{N},\mathbf{N} \rrangle_{\mathbf{C}^\flat}=1 \,.
\end{equation}
Knowing that $g_{ab} \,n^a \,n^b=C_{AB} \,N^A \,N^B$, one obtains $\llangle \mathbf{n},\mathbf{n} \rrangle_{\mathbf{g}}=1$ which shows that $\mathbf{n}$ is a unit vector in the current configuration.

The Cauchy stress is given as \citep{Adkins1955,TruesdellNoll2004,Saccomandi2002}
\begin{equation} \label{eq:Cauchy stress-Fiber}
	\boldsymbol{\sigma} =T \mathbf{n}\otimes\mathbf{n}+\bar{\boldsymbol{\sigma}}
	\,, 
\end{equation}
where $T=T (x)$ is the Lagrange multiplier corresponding to the inextensibility constraint \eqref{eq:Inextensibility Constraint} and $\bar{\boldsymbol{\sigma}}$ is the constitutive part of the Cauchy stress. From \eqref{eq:Constitutive-Cauchyelast-Cauchy stress}, one can express $\bar{\boldsymbol{\sigma}}$ as
\begin{equation} \label{eq:Cauchy stress-Constitutive part-Fiber}
	\bar{\boldsymbol{\sigma}}^\sharp= \alpha \,\mathbf{g}^\sharp 
	+\beta \,\mathbf{b}^\sharp+\gamma \,\mathbf{c}^\sharp \,.
\end{equation}
The first Piola-Kirchhoff stress is written as  
\begin{equation} \label{eq:1Piola stress-Fiber}
	\mathbf{P} = \mathring{T} \, \mathbf{n} \otimes \mathbf{N} + \bar{\mathbf{P}} \,,
\end{equation}
where $\mathring{T} = J T$, $\mathring{T} = \mathring{T}(X)$, and $\bar{\mathbf{P}}= J \bar{\boldsymbol{\sigma}} \mathbf{F}^{-\star}$.

\section{Fibers Deformed into Straight Lines}
\label{Sec:Fibers to Straight Lines}

Let us consider a compressible, isotropic Cauchy elastic body reinforced by a single family of inextensible fibers. For several fiber distributions in the undeformed configuration, we will seek universal deformations that map these fibers to straight lines. The equilibrium equations are written as 
\begin{equation} \label{eq:Equilibrium-Straight fibers-to Straight lines}
	\langle d\,T,\mathbf{n} \rangle\,\mathbf{n}
	+T\, \nabla_{\mathbf{n}} \mathbf{n} 
	+T\,(\operatorname{div}\mathbf{n})\,\mathbf{n}
	+\operatorname{div} \bar{\boldsymbol{\sigma}}
	=\mathbf{0}\,,
\end{equation}  
where $\langle.,.\rangle$ is the natural pairing of $1$-forms and vectors and $\mathbf{n}=\mathbf{F} \mathbf{N}$ is the fiber direction in the deformed configuration. Since the fibers in the deformed configuration are straight lines, it follows that $\nabla_{\mathbf{n}} \mathbf{n}=0$, and the equilibrium equation \eqref{eq:Equilibrium-Straight fibers-to Straight lines} reduces to
\begin{equation} \label{eq:Equilibrium-Straight fibers-to Straight lines-Simplified}
	\operatorname{div} \bar{\boldsymbol{\sigma}}=-\left[\langle d\,T,\mathbf{n} \rangle	
	+T\,(\operatorname{div}\mathbf{n})  \right]\mathbf{n} \,.
\end{equation}  
Using \eqref{eq:Cauchy stress-Constitutive part-Fiber} and after some algebraic manipulation, one obtains \citep{Yavari2025Fibers}
\begin{equation} \label{eq:div sigma-Fibers-to Straight lines}
	\operatorname{div} \bar{\boldsymbol{\sigma}}= \beta \,\operatorname{div}\mathbf{b}^\sharp
	+\gamma \,\operatorname{div}\mathbf{c}^\sharp
	+\sum_{i=1}^{3} (\alpha_i \,\nabla I_i+\beta_i \,\mathbf{b} \cdot \nabla I_i
	+\gamma_i \,\mathbf{c} \cdot \nabla I_i) \,,
\end{equation}  
where $\alpha_i=\frac{\partial \alpha}{\partial I_i}$, $\beta_i=\frac{\partial \beta}{\partial I_i}$ and $\gamma_i=\frac{\partial \gamma}{\partial I_i}, \,i=1,2,3$. 
From \eqref{eq:Equilibrium-Straight fibers-to Straight lines-Simplified} one writes
\begin{equation} \label{eq:Equilibrium-Straight fibers-to Straight lines-Simplified-2}
	(\operatorname{div} \bar{\boldsymbol{\sigma}}) \times \mathbf{n}=-\left[\langle d\,T,\mathbf{n} \rangle	
	+T\,(\operatorname{div}\mathbf{n}) \right] \,(\mathbf{n} \times \mathbf{n})=\mathbf{0}\,.
\end{equation}  
This is the integrability condition for the tension field $T$. To see this, note that when the deformed fibers are straight, the divergence of the constraint stress is parallel to the deformed fiber direction. Therefore, a necessary condition for the existence of a tension field satisfying the equilibrium equations is that $\operatorname{div}\bar{\boldsymbol{\sigma}}$ be parallel to $\mathbf{n}$. Conversely, if this condition is satisfied, the equilibrium equations reduce to a single scalar first-order linear ordinary differential equation for $T$ along each deformed fiber, which can be integrated locally for any prescribed initial value of $T$ on that fiber. Thus, \eqref{eq:Equilibrium-Straight fibers-to Straight lines-Simplified-2} is a necessary and locally sufficient condition for the existence of the tension field $T$.

Substituting \eqref{eq:div sigma-Fibers-to Straight lines} into \eqref{eq:Equilibrium-Straight fibers-to Straight lines-Simplified-2} gives us
\begin{equation} \label{eq:div sigma-Fibers-to Straight lines-2}
	 \beta \,(\operatorname{div}\mathbf{b}^\sharp \times \mathbf{n)}
	 +\gamma \,(\operatorname{div}\mathbf{c}^\sharp \times \mathbf{n})
	 +\sum_{i=1}^{3} \{\alpha_i \,(\nabla I_i \times \mathbf{n})
	 +\beta_i \,\left[(\mathbf{b} \cdot \nabla I_i) \times \mathbf{n}\right]
	 +\gamma_i \,\left[(\mathbf{c} \cdot \nabla I_i) \times \mathbf{n}\right]=\mathbf{0} \,.
\end{equation}  
Since $\alpha$, $\beta$, $\gamma$, $\alpha_i$, $\beta_i$ and $\gamma_i$ are independent functions, \eqref{eq:div sigma-Fibers-to Straight lines-2} yields the following universality constraints (for more details see \citep{Yavari2025Fibers}):
\begin{empheq}[left={\empheqlbrace }]{align} 
	\label{eq:Universality-Constraints-Straight to straight-1}
	& \operatorname{div}\mathbf{b}^\sharp= \bar{\beta} \mathbf{n}\,, \\
	\label{eq:Universality-Constraints-Straight to straight-2}
	& \operatorname{div}\mathbf{c}^\sharp= \bar{\gamma} \mathbf{n}\,, \\
	\label{eq:Universality-Constraints-Straight to straight-3}
	& \nabla I_i= \lambda_i \mathbf{n}\,, \qquad i=1,2,3\,, \\
	\label{eq:Universality-Constraints-Straight to straight-4}
	& \mathbf{b}\cdot\nabla I_i= \xi_i \mathbf{n}\,,\quad i=1,2,3\,, \\
	\label{eq:Universality-Constraints-Straight to straight-5}
	& \mathbf{c}\cdot\nabla I_i= \eta_i \mathbf{n}\,,\quad i=1,2,3\,,
\end{empheq}
where $\bar{\beta}$, $\bar{\gamma}$, $\lambda_i$, $\xi_i$ and $\eta_i$ are scalar fields. 
At any point where at least one of the principal invariant gradients is nonzero, it follows from \eqref{eq:Universality-Constraints-Straight to straight-3}--\eqref{eq:Universality-Constraints-Straight to straight-5} that $\mathbf{n}$ is an eigenvector of both $\mathbf{b}$ and $\mathbf{c}$. Thus,
\begin{equation} \label{eq:n-eigenvector-b-StoS}
	b^{ab} \,n_b=\mu \, n^a \,,
\end{equation}
where $\mu>0$ is a scalar field. Substituting $n^a=F^a{}_A \,N^A$ into \eqref{eq:n-eigenvector-b-StoS} and using $b^{ab}=F^a{}_{A} \,F^b{}_{B} \,G^{AB}$ and $C_{AB}=F^a{}_{A} \,F^b{}_{B} \,g_{ab}$, one ultimately obtains
\begin{equation} 
	C^A{}_C\,N^C = \mu \,N^A\,.
\end{equation}
Upon applying the inextensibility constraint $N_A \,C^A{}_C \,N^C=1$, one concludes that $\mu=1$, and hence
\begin{equation} \label{eq:CN=N & bn=n-StoS} 
	\mathbf{C} \cdot \mathbf{N}=\mathbf{N} \,, \qquad 
	\mathbf{b} \cdot \mathbf{n}=\mathbf{n} \,. 
\end{equation}
%
Taking the constraint \eqref{eq:Universality-Constraints-Straight to straight-3} into consideration and using $I_{i,A}=F^a{}_A \,I_{i,a}$, one obtains
\begin{equation} \label{eq:I and C-relation-StoS-Radial-Cylinder}
	I_{i,A}=\lambda_i \,F^a{}_A \,n_a= \lambda_i \,F^a{}_A \, g_{ab} \,n^b
	=\lambda_i \,F^a{}_A \, g_{ab} \,\,F^b{}_B \,N^B=\lambda_i \,C_{AB} \,N^B\,,
\end{equation}
and hence
\begin{equation} \label{eq:I and C-relation-StoS-Radial-Cylinder-2}
	I_{i,A}=\lambda_i \,N_A\,, \qquad i=1,2,3 \,.
\end{equation}
In what follows we use the universality constraints and conditions \eqref{eq:CN=N & bn=n-StoS} and \eqref{eq:I and C-relation-StoS-Radial-Cylinder-2} to determine the universal deformations mapping cylindrically radial, concentric circular and spherically radial fibers into straight lines. Recall that the constraints \eqref{eq:CN=N & bn=n-StoS} and \eqref{eq:I and C-relation-StoS-Radial-Cylinder-2} are valid if at least one of the principal invariants of the right Cauchy--Green tensor is not constant.

\subsection{Cylindrically Radial fibers in reference configuration} 

In this section, we assume that the fibers in the reference configuration are distributed along the radial direction in cylindrical coordinates $(R,\Theta,Z)$, lying in planes orthogonal to the cylinder's axis. Thus, in cylindrical coordinates $\mathbf{N}=\dfrac{\partial{}}{\partial{R}}$. The reference configuration can be viewed as being foliated by circular cylindrical surfaces normal to the radially distributed fibers. Under the deformation, each such surface is mapped to a corresponding surface in the current configuration, and the resulting family of these surfaces foliates the deformed body. Since $R$ is constant on each undeformed surface, the corresponding deformed surface is parametrized by $\Theta$  and $Z$. However, along each undeformed fiber, $R$ is the only variable parameter, and hence the corresponding deformed fiber is parametrized by $R$. Assuming that the deformed fibers are straight lines, each fiber can be parametrized in the deformed configuration using Cartesian coordinates $(x,y,z)$ as follows
\begin{equation} 
\begin{dcases}
	x = a_1(\Theta_0,Z_0)+ n_1(\Theta_0,Z_0)\,R\,, \\
	y = a_2(\Theta_0,Z_0)+ n_2(\Theta_0,Z_0)\,R\,, \\
	z = a_3(\Theta_0,Z_0) + n_3(\Theta_0,Z_0)\,R\,,
\end{dcases}
\end{equation}
where $\mathbf{a}(\Theta,Z)=(a_1(\Theta,Z),a_2(\Theta,Z),a_3(\Theta,Z))$ and $\mathbf{n}(\Theta,Z)=(n_1(\Theta,Z),n_2(\Theta,Z),n_3(\Theta,Z))$ are smooth functions, and $\Theta_0$ and $Z_0$ denote some fixed values of $\Theta$ and $Z$, respectively. Consider a point on a fiber in the undeformed body. As $R$ varies, the point moves along a radial fiber in the reference configuration, while its image moves from one deformed surface to another in the current configuration in the direction of $\mathbf{n}$. Repeating this process for all points on a cylindrical leaf amounts to moving from one leaf to the next along the fibers. In the deformed body, the corresponding surfaces are generated successively in the direction of $\mathbf{n}$. Therefore, one can represent the deformation as follows 
\begin{equation} \label{eq:Deformation-R-Lines-StoS-Radial-Cylinder}
	\begin{dcases}
	x = a_1(\Theta,Z) + n_1(\Theta,Z)\,R\,, \\
	y = a_2(\Theta,Z) + n_2(\Theta,Z)\,R\,, \\
	z = a_3(\Theta,Z) + n_3(\Theta,Z)\,R\,.
	\end{dcases}
\end{equation}
Recall that $R=R_0$, where $R_0$ is a constant, defines a cylindrical surface in the reference configuration. Thus, the corresponding deformed surface is parametrized as
\begin{equation} \label{eq:Paramerized deformed surface-StoS-Radial-Cylinder}
	\begin{dcases}
	x = a_1(\Theta,Z) + n_1(\Theta,Z)\,R_0\,, \\
	y = a_2(\Theta,Z) + n_2(\Theta,Z)\,R_0\,, \\
	z = a_3(\Theta,Z) + n_3(\Theta,Z)\,R_0\,.
	\end{dcases}
\end{equation}

The deformation gradient corresponding to the deformation \eqref{eq:Deformation-R-Lines-StoS-Radial-Cylinder} is given as
\begin{equation} \label{eq:Deformation gradient-StoS-Radial-Cylinder}
	\mathbf{F}= \begin{bmatrix}
	n_1 &  a_{1,\Theta} +n_{1,\Theta} \,R & a_{1,Z} +n_{1,Z} \,R  \\
	n_2 &  a_{2,\Theta} +n_{2,\Theta} \,R & a_{2,Z} +n_{2,Z} \,R \\
	n_3 &  a_{3,\Theta} +n_{3,\Theta} \,R & a_{3,Z} +n_{3,Z} \,R \\
	\end{bmatrix}  \,.
\end{equation}
In the Cartesian coordinates of the ambient space, the metric tensor $\mathbf{g}$ is simply the unit tensor. Thus, $\mathbf{C}^\flat$ is written as
\begin{equation} \label{eq:Cauchy-Deformation-StoS-Radial-Cylinder-2}
	\mathbf{C}^\flat= \begin{bmatrix}
	\lVert \mathbf{n} \rVert^2_{\mathbf{g}} & \llangle \mathbf{n} , \mathbf{a}_{,\Theta} \rrangle_{\mathbf{g}}&  	\llangle \mathbf{n} , \mathbf{a}_{,Z} \rrangle_{\mathbf{g}} \\
	\llangle \mathbf{n} , \mathbf{a}_{,\Theta} \rrangle_{\mathbf{g}} &C _{\Theta \Theta}  & C _{\Theta Z} \\
	\llangle \mathbf{n} , \mathbf{a}_{,Z} \rrangle_{\mathbf{g}}  & C_{\Theta Z}  & C_{ZZ}   \\
	\end{bmatrix}  \,,
\end{equation}
where $\llangle \cdot,\cdot \rrangle_{\mathbf{g}}$ is the inner product with respect to the metric tensor $\mathbf{g}$, and
\begin{equation} \label{eq:Cauchy-Deformation-Components-StoS-Radial-Cylinder}
\begin{split}
	&C _{\Theta \Theta} =\lVert \mathbf{a}_{,\Theta} \rVert^2_{\mathbf{g}}
	+2\, R \, \llangle \mathbf{a}_{,\Theta}, \mathbf{n}_{,\Theta}\rrangle_{\mathbf{g}}
	+R^2 \,\lVert \mathbf{n}_{,\Theta} \rVert^2_{\mathbf{g}} \,,\\[2mm]
	&C _{\Theta Z} =\llangle \mathbf{a}_{,\Theta} , \mathbf{a}_{,Z} \rrangle_{\mathbf{g}}
	+R \,\left[\llangle \mathbf{a}_{,\Theta} , \mathbf{n}_{,Z} \rrangle_{\mathbf{g}}
	+\llangle \mathbf{n}_{,\Theta} , \mathbf{a}_{,Z} \rrangle_{\mathbf{g}}\right]
	+R^2 \, \llangle \mathbf{n}_{,\Theta} , \mathbf{n}_{,Z} \rrangle_{\mathbf{g}} \,,\\[2mm]
	&C _{ZZ} =\lVert \mathbf{a}_{,Z} \rVert^2_{\mathbf{g}}+ 2 \,R \, \llangle \mathbf{a}_{,Z} , \mathbf{n}_{,Z} 	\rrangle_{\mathbf{g}}+R^2 \,\lVert \mathbf{n}_{,Z} \rVert^2_{\mathbf{g}} \,.
\end{split}
\end{equation}
 Note that in calculating \eqref{eq:Cauchy-Deformation-StoS-Radial-Cylinder-2}, use was made of $\llangle \mathbf{n} , \mathbf{n}_{,\Theta} \rrangle_{\mathbf{g}}= \llangle\mathbf{n} , \mathbf{n}_{,Z} \rrangle_{\mathbf{g}}=0$, which follow from the unit-norm condition $\llangle \mathbf{n} , \mathbf{n} \rrangle_{\mathbf{g}}=1$.

\subsubsection{At least one principal invariant is not constant} 

Considering \eqref{eq:CN=N & bn=n-StoS}$_1$, $\mathbf{C}^\flat$ must have the following representation 
\begin{equation} \label{eq:Cauchy-Deformation-StoS-Radial-Cylinder}
	\mathbf{C}^\flat= \begin{bmatrix}
	   1 & 0 & 0  \\
	   0 & C_{\Theta\Theta }& C _{\Theta Z} \\
	   0 & C_{\Theta Z}  & C_{ZZ}   \\
	\end{bmatrix} \,.
\end{equation}
Note that since $\mathbf{N}=\dfrac{\partial}{\partial R}$, the condition \eqref{eq:I and C-relation-StoS-Radial-Cylinder-2} implies that $I_{i,\Theta}=I_{i,Z}=0$, and hence
\begin{equation}
	I_i=I_i(R)\,,\qquad i=1,2,3\,.
\end{equation}
Comparing \eqref{eq:Cauchy-Deformation-StoS-Radial-Cylinder-2} with \eqref{eq:Cauchy-Deformation-StoS-Radial-Cylinder}, one concludes that
\begin{equation} \label{eq:n-unit normal-StoS-Radial-Cylinder}
	\llangle \mathbf{n} , \mathbf{a}_{,\Theta}\rrangle_{\mathbf{g}} = \llangle \mathbf{n} 
	, \mathbf{a}_{,Z} \rrangle_{\mathbf{g}} =0\,,  
\end{equation}
which implies that $\mathbf{n}$ is orthogonal to both $\mathbf{a}_{,\Theta}$ and $\mathbf{a}_{,Z}$. Now consider \eqref{eq:Paramerized deformed surface-StoS-Radial-Cylinder}. The deformed surface corresponding to $R=R_0$ is parametrized by $\bar{\mathbf{a}} (\Theta,Z)=\mathbf{a}(\Theta,Z)+R_0 \,\mathbf{n}(\Theta,Z)$. Therefore, its tangent plane is spanned by $\bar{\mathbf{a}}_{,\Theta}=\mathbf{a}_{,\Theta}+R_0 \,\mathbf{n}_{,\Theta}$ and $\bar{\mathbf{a}}_{,Z}=\mathbf{a}_{,Z}+R_0 \,\mathbf{n}_{,Z}$, provided these vectors are linearly independent. Since $\mathbf{n}$ is orthogonal to $\mathbf{a}_{,\Theta}$, $\mathbf{a}_{,Z}$, $\mathbf{n}_{,\Theta}$ and $\mathbf{n}_{,Z}$, it is also orthogonal to $\bar{\mathbf{a}}_{,\Theta}$ and $\bar{\mathbf{a}}_{,Z}$. Thus $\mathbf{n}$ is normal to the deformed surface at every point. This implies that the cylindrical surfaces $R=\mathrm{constant}$, which are orthogonal to the radial fibers in the reference configuration, are mapped to surfaces that remain orthogonal to the fibers in the deformed configuration. More precisely, the unit tangent vector $\mathbf{n}$ to each deformed fiber is also the unit normal vector to the corresponding deformed surfaces.

Note that $\mathbf{a}_{,\Theta}$, $\mathbf{a}_{,Z}$, $\mathbf{n}_{,\Theta}$ and $\mathbf{n}_{,Z}$ all lie in the tangent plane at each point of a deformed surface (because $\mathbf{n}$ is orthogonal to each of them). It follows that the tangent plane at any point on this surface is also spanned by the vectors $\mathbf{a}_{,\Theta}$ and $\mathbf{a}_{,Z}$, provided these vectors are linearly independent. In cases where either $\mathbf{a}_{,\Theta}$ or $\mathbf{a}_{,Z}$ is zero, or where $\mathbf{a}_{,\Theta}$ and $\mathbf{a}_{,Z}$ are parallel, we use $\bar{\mathbf{a}}_{,\Theta}$ and $\bar{\mathbf{a}}_{,Z}$ instead of $\mathbf{a}_{,\Theta}$ and $\mathbf{a}_{,Z}$.
We now compute the third principal invariant of the right Cauchy--Green tensor as follows
\begin{equation}  
	I_3\,(R)=\frac{\alpha_1 \,(\Theta,Z)}{R^2}+\frac{\alpha_2 \,(\Theta,Z)}{R}
	+\alpha_3 \,(\Theta,Z)+\alpha_4 \,(\Theta,Z) \,R+\alpha_5 \,(\Theta,Z) \,R^2 \,,
\end{equation}
where
\begin{equation}  \label{eq:alpha_i-StoS-Radial-Cylinder}
\begin{split}
	&\alpha_1=(\mathbf{a}_{,\Theta} \, \times \,\mathbf{a}_{,Z}) \cdot (\mathbf{a}_{,\Theta} \, \times \,
	\mathbf{a}_{,Z})   \,,\\[2mm]
	&\alpha_2= 2 \,(\mathbf{a}_{,\Theta} \, \times \,\mathbf{a}_{,Z}) \cdot 
	\left(\mathbf{a}_{,\Theta} \, \times \,\mathbf{n}_{,Z}+\mathbf{n}_{,\Theta} \, 
	\times \,\mathbf{a}_{,Z}\right) \,, \\[2mm]
	&\alpha_3= \lVert \mathbf{a}_{,\Theta} \, \times \,\mathbf{n}_{,Z}+\mathbf{n}_{,\Theta} \, 
	\times \,\mathbf{a}_{,Z} \rVert_{\mathbf{g}} ^2 +2 \,(\mathbf{a}_{,\Theta} \, \times \,\mathbf{a}_{,Z}) 
	\cdot (\mathbf{n}_{,\Theta} \, \times \,\mathbf{n}_{,Z}) \,,\\[2mm]
	&\alpha_4=2\, (\mathbf{n}_{,\Theta} \, \times \,\mathbf{n}_{,Z}) \cdot\left(\mathbf{n}_{,\Theta} \, 
	\times \,\mathbf{a}_{,Z}+\mathbf{a}_{,\Theta} \, \times \,\mathbf{n}_{,Z} \right)   \,, \\[2mm]
	&\alpha_5=(\mathbf{n}_{,\Theta} \, \times \,\mathbf{n}_{,Z}) \cdot (\mathbf{n}_{,\Theta} \, 
	\times \,\mathbf{n}_{,Z})   \,.
\end{split}
\end{equation}
Because $I_3$ is a function of $R$ only, $\alpha_i \,(i=1,2,3,4,5)$ must be constant. We know that the Gaussian curvature $K$ and the mean curvature $H$ of the deformed surface defined by $\mathbf{a}$ are determined as follows \citep{doCarmo1976,ONeill2006}
\begin{equation} \label{Gaussian and Mean curvature-StoS-Radial-Cylinder}  
	K = \frac{ \left( \mathbf{n}_{,\Theta} \times \mathbf{n}_{,Z} \right) \cdot \mathbf{n}}
	{\left(\mathbf{a}_{,\Theta} \times \mathbf{a}_{,Z} \right) \cdot \mathbf{n}} \,, \qquad 
	H = -\frac{(\mathbf{a}_{,\Theta} \, \times \,\mathbf{a}_{,Z}) \cdot \left(\mathbf{a}_{,\Theta} \, 
	\times \,\mathbf{n}_{,Z}+\mathbf{n}_{,\Theta} \, \times \,\mathbf{a}_{,Z}\right)}{2\,(\mathbf{a}_{,\Theta} 
	\, \times \,\mathbf{a}_{,Z}) \cdot (\mathbf{a}_{,\Theta} \, \times \,\mathbf{a}_{,Z})}\,,
\end{equation}
where $\mathbf{a}_{,\Theta}$ and $\mathbf{a}_{,Z}$ are tangent vectors to the surface, and $\mathbf{n}=\frac{\mathbf{a}_{,\Theta} \, \times \,\mathbf{a}_{,Z}}{\lVert\mathbf{a}_{,\Theta} \, \times \,\mathbf{a}_{,Z}\rVert}_{\mathbf{g}}$ is the unit normal vector to the deformed surface. Considering \eqref{Gaussian and Mean curvature-StoS-Radial-Cylinder}$_1$, \eqref{eq:alpha_i-StoS-Radial-Cylinder}$_1$ and \eqref{eq:alpha_i-StoS-Radial-Cylinder}$_5$ together with the orthogonality of $\mathbf{n}_{,\Theta}$ and $\mathbf{n}_{,Z}$ to $\mathbf{n}$, one finds that $K^2=\frac{\alpha_5}{\alpha_1}$, which implies that $K$ is constant on each connected surface. Moreover, according to \eqref{eq:alpha_i-StoS-Radial-Cylinder}, we find the mean curvature to be $H=-\frac{\alpha_2}{4 \,\alpha_1}$. Therefore, the Gaussian curvature and mean curvature of the deformed surfaces are constant, and hence each deformed surface must be a plane, a cylinder, or a sphere \citep{doCarmo1976,Spivak1979,Kuhnel2006}. In what follows, we investigate these three cases.

\paragraph{Deformed surfaces are planes.}
In this case, one can write
\begin{equation}  \label{eq:Deformed surface-StoS-Radial-Cylinder-Plane}
	\mathbf{a} \,(\Theta,Z)=\mathbf{a}_0 +\mathbf{p}_0 \,\Theta+\mathbf{q}_0 \,Z \,,
\end{equation}
where $\mathbf{a}_0$, $\mathbf{p}_0$ and $\mathbf{q}_0$ are constant vectors. Moreover, $\mathbf{n}=\frac{\mathbf{p}_0 \times \mathbf{q}_0}{\lVert\mathbf{p}_0 \times \mathbf{q}_0 \rVert_{\mathbf{g}}}=\mathbf{n}_0$, where $\mathbf{n}_0$ is a constant vector. Thus, the unit normal vectors to the surfaces, or equivalently the unit tangent vectors to the fibers, are constant everywhere, implying that the deformed fibers are parallel lines. Without loss of generality, we can assume that $\mathbf{n}_0=(1,0,0)$ in Cartesian coordinates. All other possibilities correspond to rigid body rotations of this case. Thus, $\mathbf{p}_0=(0,p_1,p_2)$ and $\mathbf{q}_0=(0,q_1,q_2)$  where $p_1$, $p_2$, $q_1$ and $q_2$ are constants. In view of \eqref{eq:Deformation-R-Lines-StoS-Radial-Cylinder} and \eqref{eq:Deformed surface-StoS-Radial-Cylinder-Plane}, and noting that in \eqref{eq:Deformation-R-Lines-StoS-Radial-Cylinder} $n_1=1$ and $n_2=n_3=0$, the resulting deformation is represented as
\begin{equation}  \label{eq:Deformation-StoS-Radial-Cylinder-Plane}
\begin{dcases}
	x=R+x_0\,, \\
	y=p_1 \,\Theta +q_1 \,Z +y_0\,, \\
	z=p_2 \,\Theta+q_2 \,Z +z_0\,,
\end{dcases}
\end{equation}
where $x_0$, $y_0$ and $z_0$ are constants. Knowing that $\mathbf{G}=\operatorname{diag} (1,R^2,1)$, the Finger deformation tensor is found to be
\begin{equation}  \label{eq:Finger def-StoS-Radial-Cylinder-Plane}
\mathbf{b}=\begin{bmatrix}
	1& 0 & 0 \\
	0& \dfrac{p_1^2}{(x-x_0)^2}+q_1^2 & \dfrac{p_1 \,p_2}{(x-x_0)^2}+q_1 \,q_2 \\
	0&\dfrac{p_1 \,p_2}{(x-x_0)^2}+q_1 \,q_2 & \dfrac{p_2^2}{(x-x_0)^2}+q_2^2\\
\end{bmatrix}  \,.
\end{equation}

It is clear that $I_i=I_i(x)$, and thus $\nabla I_i= I_{i,x} \,\mathbf{e}_x$ for $i=1,2,3$. Combining this with \eqref{eq:Finger def-StoS-Radial-Cylinder-Plane}, one obtains $\mathbf{b} \cdot \nabla I_i=I_{i,x} \,\mathbf{e}_x$. Since $\mathbf{n}=\mathbf{e}_x$, it follows that the universality constraint \eqref{eq:Universality-Constraints-Straight to straight-4} is satisfied. Moreover, as $\operatorname{div} \mathbf{b}=0$, the constraint \eqref{eq:Universality-Constraints-Straight to straight-1} is satisfied. Similarly, one can show that the constraints \eqref{eq:Universality-Constraints-Straight to straight-2} and \eqref{eq:Universality-Constraints-Straight to straight-5} are also satisfied. Therefore, the deformation \eqref{eq:Deformation-StoS-Radial-Cylinder-Plane} satisfies all the universality constraints. We refer to this class of deformations as \textit{Family $S_1$ Universal Deformations}, a family that describes the straightening and shearing of a sector of a cylindrical shell. This deformation is completely different from the classical families, as it is not a subset of any of the known families of universal deformations of incompressible isotropic solids.

\paragraph{Deformed surfaces are cylinders.}
In this case, the cylindrical surfaces normal to $\mathbf{N}$ in the undeformed body are mapped into circular cylindrical surfaces in the deformed configuration. Since a deformed fiber is orthogonal to all deformed surfaces, the axes of these surfaces must be parallel. We assume that the axes of the cylinders are parallel to the $z$-axis. This assumption does not restrict the generality of the problem, since all other possible configurations are equivalent to this one up to a rigid body motion. Based on this assumption, and noting that the tangent vectors to the deformed fibers are unit vectors normal to the cylindrical surfaces, one can express $\mathbf{n}$ as
\begin{equation}  
	\mathbf{n}=\cos \theta(\Theta,Z) \,\mathbf{e}_x + \sin \theta(\Theta,Z) \,\mathbf{e}_y \,,
\end{equation}
where $\mathbf{e}_x$ and $\mathbf{e}_y$ are Cartesian basis vectors and $\theta=\theta(\Theta,Z)$ is a smooth function. Thus, \eqref{eq:Deformation-R-Lines-StoS-Radial-Cylinder} reduces to
\begin{equation}  \label{eq:Deformation-StoS-Radial-Cylinder-Cylinder-1}
\begin{dcases}
	x=a_1(\Theta,Z)+R \,\cos\theta(\Theta,Z)\,,\\
	y =a_2(\Theta,Z)+R \,\sin \theta(\Theta,Z)\,,\\
	z=a_3 \,(\Theta,Z)\,.
\end{dcases}
\end{equation}
Now, we use cylindrical coordinates $(r,\theta,z)$ with the basis vectors $\{\mathbf{e}_r,\mathbf{e}_\theta,\mathbf{e}_z\}$ in the current configuration. Using \eqref{eq:Deformation-StoS-Radial-Cylinder-Cylinder-1}$_1$ and \eqref{eq:Deformation-StoS-Radial-Cylinder-Cylinder-1}$_2$, $r^2=x^2+y^2$ is simplified to read
\begin{equation}  \label{eq:r-StoS-Radial-Cylinder-Cylinder}
	r^2=a_1^2(\Theta,Z)+a_2^2(\Theta,Z) +2 \,\left[a_1(\Theta,Z) \,\cos\theta 
	+a_2(\Theta,Z) \,\sin\theta\right] \,R+R^2 \,.
\end{equation}
Knowing that $r$ is a function of $R$ only, one has
\begin{equation}  \label{eq:r-StoS-Radial-Cylinder-Cylinder-2}
	a_1^2(\Theta,Z)+a_2^2(\Theta,Z)=a_0^2 \,, \qquad 
	a_1(\Theta,Z) \,\cos\theta +a_2(\Theta,Z) \,\sin\theta=c_0\,,
\end{equation}
where $a_0 \ne 0$ and $c_0$ are constants. Let us consider the following change of variables
\begin{equation}  \label{eq:r-a_0-StoS-Radial-Cylinder-Cylinder}
	a_1(\Theta,Z)=a_0 \,\cos \phi(\Theta,Z) \,, \qquad a_2(\Theta,Z)=a_0 \,\sin \phi(\Theta,Z) \,,
\end{equation}
for some function $\phi=\phi(\Theta,Z)$. Substituting \eqref{eq:r-a_0-StoS-Radial-Cylinder-Cylinder} into \eqref{eq:r-StoS-Radial-Cylinder-Cylinder-2}$_2$ gives us $a_0 \cos (\phi-\theta)=c_0$, which implies that $\phi(\Theta,Z)=\theta(\Theta,Z)+\theta_0$, where $\theta_0$ is a constant. Therefore, \eqref{eq:r-StoS-Radial-Cylinder-Cylinder} is simplified to read
\begin{equation}  
	r=\sqrt{(R+R_0)^2+r_0^2} \,,
\end{equation}
where $R_0=a_0 \,\cos \theta_0$ and $r_0=a_0 \,\sin \theta_0$. Note that $r$ is a smooth function of $R$, and hence the deformed cylindrical surfaces are coaxial. We now impose the condition that $\mathbf{n}$ is orthogonal to both $\mathbf{a}_{,\Theta}$ and $\mathbf{a}_{,Z}$. 

After some simplifications, it can be shown that
\begin{equation}  \label{eq:r.a-StoS-Radial-Cylinder-Cylinder}
	\mathbf{n} \cdot \mathbf{a}_{,\Theta}=-a_0 \,\theta_{,\Theta} \,\sin \theta_0 \,, \qquad \mathbf{n} \cdot 	\mathbf{a}_{,Z}=-a_0 \,\theta_{,Z} \,\sin \theta_0 \,.
\end{equation}
Since $\theta_{,\Theta}=\theta_{,Z}=0$ implies that $J=0$, at least one of these derivatives must be nonzero. The orthogonality conditions \eqref{eq:r.a-StoS-Radial-Cylinder-Cylinder} then imply that $\sin \theta_0=0$, or $\theta_0=k\pi$, where $k$ is an arbitrary integer. Therefore, \eqref{eq:r-a_0-StoS-Radial-Cylinder-Cylinder} can be written in either of the following forms:
\begin{equation}  \label{eq:r-a_0-StoS-Radial-Cylinder-Cylinder-1}
	a_1(\Theta,Z)=a_0 \,\cos \theta(\Theta,Z) \,, \qquad
	a_2(\Theta,Z)=a_0 \,\sin \theta(\Theta,Z) \,,
\end{equation}
or
\begin{equation}  \label{eq:r-a_0-StoS-Radial-Cylinder-Cylinder-2}
	a_1(\Theta,Z)=-a_0 \,\cos \theta(\Theta,Z) \,, \qquad
	a_2(\Theta,Z)=-a_0 \,\sin \theta(\Theta,Z) \,.
\end{equation}
Substituting these expressions into \eqref{eq:Deformation-StoS-Radial-Cylinder-Cylinder-1} one finds $x=\left(R \pm a_0 \right) \,\cos\theta$ and $y=\left(R \pm a_0 \right) \,\sin\theta$, and hence $r=R \pm a_0$, assuming $R \pm a_0>0$. Thus, the deformation \eqref{eq:Deformation-StoS-Radial-Cylinder-Cylinder-1} is rewritten as
\begin{equation}  \label{eq:Deformation-StoS-Radial-Cylinder-Cylinder-2}
	r=R+R_0\,, \qquad \theta=\theta(\Theta,Z) \,, \qquad z=z(\Theta,Z)\,,
\end{equation}
where $R_0$ is an arbitrary constant such that $r>0$. Accordingly, the deformation gradient takes the following form
\begin{equation} 
	\mathbf{F}= \begin{bmatrix}
	1& 0 & 0 \\
	0& \theta_{,\Theta} & \theta_{,Z} \\
	0& z_{,\Theta} & z_{,Z} \\
\end{bmatrix}  \,.
\end{equation}
Knowing that $\mathbf{g}=\operatorname{diag}(1,r^2,1)$, $\mathbf{C}^\flat$ is written as
\begin{equation} 
	\mathbf{C}^\flat= \begin{bmatrix}
	1& 0 & 0 \\
	0& r^2 \,\theta_{,\Theta}^2+z_{,\Theta}^2& r^2 \,\theta_{,\Theta} \,\theta_{,Z}+z_{,\Theta} \, z_{,Z} \\
	0&r^2 \,\theta_{,\Theta} \,\theta_{,Z}+z_{,\Theta} \, z_{,Z} & r^2 \,\theta_{,Z}^2+z_{,Z}^2 \\
\end{bmatrix} \,.
\end{equation}
The first principal invariant of $\mathbf{C}$ is computed as
\begin{equation} 
	I_1=1+\frac{(R+a_0)^2}{R^2} \,\theta_{,\Theta}^2+\frac{z_{,\Theta}^2}{R^2}
	+ (R+a_0)^2 \,\theta_{,Z}^2+z_{,Z}^2 \,, 
\end{equation}
which can be further simplified to read
\begin{equation} 
	I_1=\frac{1}{R^2} \,\left(a_0^2 \,\theta_{,\Theta}^2+z_{,\Theta}^2\right)
	+\frac{2 \,a_0 \,\theta_{,\Theta}^2}{R}+ \left(1+\theta_{,\Theta}^2+a_0^2 \,\theta_{,Z}^2+z_{,Z}^2 \right)
	+2 \,a_0 \,\theta_{,Z}^2 \,R+\theta_{,Z}^2 \,R^2 \,. 
\end{equation}
We know that $I_1$ depends only on $R$. This requires that
 \begin{equation}  \label{eq:First invar-Cond-StoS-Radial-Cylinder-Cylinder-1}
	a_0^2 \, \theta_{,\Theta}^2+z_{,\Theta}^2 =c_1 \,,\qquad
	\theta_{,\Theta}^2=c_2 \,,\qquad
	1+\theta_{,\Theta}^2+a_0^2 \, \theta_{,Z}^2+z_{,Z}^2 =c_3 \,,\qquad
	\theta_{,Z}^2=c_4 \,,
\end{equation}
where $c_i \,(i=1\cdots4)$ are constants. The conditions \eqref{eq:First invar-Cond-StoS-Radial-Cylinder-Cylinder-1} imply that
\begin{equation}  
	\theta_{,\Theta}=C_1 \,,\qquad
	\theta_{,Z}=C_2 \,,\qquad
	z_{,\Theta}=C_3 \,,\qquad
	z_{,Z}=C_4 \,,
\end{equation}
where $C_1$, $C_2$, $C_3$ and $C_4$ are constants. Therefore, the class of deformations \eqref{eq:Deformation-StoS-Radial-Cylinder-Cylinder-2} is simplified as follows
\begin{equation}  \label{eq:Deformation-StoS-Radial-Cylinder-Cylinder-3} 
\begin{dcases}
	r=R+a_0\,,\\
	\theta =C_1 \,\Theta +C_2 \,Z+C_5\,,\\
	z=C_3 \,\Theta +C_4 \,Z+C_6\,,
\end{dcases}
\end{equation}
where $C_5$ and $C_6$ are constants. The Finger deformation tensor then reads
\begin{equation}  \label{eq:Finger def-StoS-Radial-Cylinder-Cylinder}
	\mathbf{b}^\sharp= \begin{bmatrix}
	1& 0 & 0 \\
	0& \dfrac{C_1^2}{(r-a_0)^2}+C_2^2 & \dfrac{C_1 \,C_3}{(r-a_0)^2}+C_2 \,C_4 \\
	0&\dfrac{C_1 \,C_3}{(r-a_0)^2}+C_2 \,C_4 & \dfrac{C_3^2}{(r-a_0)^2}+C_4^2\\
\end{bmatrix} \,.
\end{equation}
From \eqref{eq:Finger def-StoS-Radial-Cylinder-Cylinder}, one finds that 
\begin{equation} 
	\operatorname{div} \mathbf{b}^\sharp=\left[-r \,\left( \dfrac{C_1^2}{R^2}+C_2^2\right)
	+\dfrac{1}{r} \right] \mathbf{e}_r\,.
\end{equation}
Since $\mathbf{n}=\mathbf{e}_r$, the universality constraint \eqref{eq:Universality-Constraints-Straight to straight-1} is satisfied. Note that the principal invariants are functions of $r$ only, and hence $\nabla I_i=I_{i,r} \,\mathbf{e}_r \,(i=1,2,3)$. From \eqref{eq:Finger def-StoS-Radial-Cylinder-Cylinder}, we have $\mathbf{b} \cdot \nabla I_i=I_{i,r} \,\mathbf{e}_r$, and thus the constraint \eqref{eq:Universality-Constraints-Straight to straight-4} is also satisfied. Similarly, one can show that \eqref{eq:Universality-Constraints-Straight to straight-2} and \eqref{eq:Universality-Constraints-Straight to straight-5} hold. Therefore, \eqref{eq:Deformation-StoS-Radial-Cylinder-Cylinder-3} satisfies all the universality constraints and thus constitutes a universal deformation. We call this \textit{Family $S_2$ Universal Deformations}. This family combines the radial mapping $r=R+a_0$ with bending, torsion, extension, and shearing of a cylindrical sector.

\begin{remark}
Consider Family $3$ universal deformations of incompressible isotropic solids:
\begin{equation} \label{eq:Family 3}
	r=\sqrt{\frac{R^2}{K}+C_7}\,, \qquad
	\theta =C_1 \,\Theta +C_2 \,Z+C_5\,, \qquad
	z=C_3 \,\Theta +C_4 \,Z+C_6\,,
\end{equation}
where $C_7$ is a constant and $K=C_1 \,C_4-C_2 \,C_3$. From \eqref{eq:Deformation-StoS-Radial-Cylinder-Cylinder-3} and \eqref{eq:Family 3}, it is evident that when $a_0=0$, $K=1$, and $C_7=0$, \textit{Family $S_2$} reduces to a subset of Family $3$ universal deformations. Indeed, in this case, the radial component of the deformation becomes $r = R$, while the remaining components have the same functional form as those of Family $3$. Thus, the two families have a non-trivial intersection. 
\end{remark}

\paragraph{Deformed surfaces are spheres.} 
Let us assume that the cylindrical surfaces in the undeformed body are mapped to concentric spherical surfaces with normal $\mathbf{n} (\Theta,Z)$. Since $\mathbf{n}$ is a unit vector field one can write it as
\begin{equation}  
	\mathbf{n}= \sin \theta(\Theta,Z) \, \cos \phi(\Theta,Z) \,\mathbf{e}_x 
	+ \sin \theta(\Theta,Z) \, \sin \phi(\Theta,Z) \,\mathbf{e}_y +\cos \theta (\Theta,Z) \,\mathbf{e}_z\,,
\end{equation}
where $(r,\theta,\phi)$ are spherical coordinates in the current space. Thus, \eqref{eq:Deformation-R-Lines-StoS-Radial-Cylinder} is written as
\begin{equation}  
\begin{dcases}
	x=a_1(\Theta,Z)+R \,\sin \theta(\Theta,Z) \, \cos \phi(\Theta,Z)\,,\\
	y =a_2(\Theta,Z)+R \,\sin \theta(\Theta,Z) \, \sin \phi(\Theta,Z)\,,\\
	z=a_3 \,(\Theta,Z)+ R \,\cos \theta (\Theta,Z) \,.
\end{dcases}
\end{equation}
We know that $r^2=x^2+y^2+z^2$, where $r$ is a function of $R$ only. Hence,
\begin{equation}  
	r^2(R)=a_1^2(\Theta,Z)+a_2^2(\Theta,Z)+a_3^2(\Theta,Z) 
	+2 \,[a_1(\Theta,Z) \, \sin\theta \, \cos \phi+a_2(\Theta,Z) \, \sin\theta \, \sin \phi
	+a_3(\Theta,Z) \, \cos\theta] \,R+R^2 \,,
\end{equation}
or
\begin{equation}  \label{eq:r-StoS-Radial-Cylinder-Sphere-2}
	r^2 (R)= \lVert \mathbf{a}\rVert_{\mathbf{g}}^2 +2 \, (\mathbf{a} \cdot \mathbf{n})\,R+R^2 \,.
\end{equation}
This implies that
\begin{equation}  \label{eq:r-StoS-Radial-Cylinder-Sphere-3}
	\lVert \mathbf{a}\rVert_{\mathbf{g}}^2=a_0^2 \,, \qquad 
	\mathbf{a} \cdot \mathbf{n}=c_0\,,
\end{equation}
where $a_0$ and $c_0$ are constants. Taking the derivatives of \eqref{eq:r-StoS-Radial-Cylinder-Sphere-3}$_2$ with respect to $\Theta$ and $Z$, respectively, gives us
\begin{equation}  
	\mathbf{a}_{,\Theta} \cdot \mathbf{n}+\mathbf{a} \cdot \mathbf{n}_{,\Theta}=0 \,, \qquad 
	\mathbf{a}_{,Z} \cdot \mathbf{n}+\mathbf{a} \cdot \mathbf{n}_{,Z}=0\,.
\end{equation}
Considering $\mathbf{a}_{,\Theta} \cdot \mathbf{n}=\mathbf{a}_{,Z} \cdot \mathbf{n}=0$, one concludes that $\mathbf{a} \cdot \mathbf{n}_{,\Theta}=\mathbf{a} \cdot \mathbf{n}_{,Z}=0$, or equivalently $\mathbf{a} \perp \mathbf{n}_{,\Theta}$ and $\mathbf{a} \perp \mathbf{n}_{,Z}$. Since $\mathbf{n}$ is also orthogonal to $\mathbf{n}_{,\Theta}$ and $\mathbf{n}_{,Z}$, it follows that $\mathbf{n}$ and $\mathbf{a}$ are parallel, and hence $\mathbf{a}=f(\Theta,Z) \,\mathbf{n}$ for some functions $f=f(\Theta,Z)$. The condition \eqref{eq:r-StoS-Radial-Cylinder-Sphere-3}$_1$ implies that $f(\Theta,Z)=a_0$ and $\mathbf{a} \cdot \mathbf{n}=a_0$. Therefore, $\mathbf{a}$ is expressed as
\begin{equation}  
	\mathbf{a}=a_0 \, \sin \theta(\Theta,Z) \, \cos \phi(\Theta,Z) \,\mathbf{e}_x 
	+a_0  \, \sin \theta(\Theta,Z) \, \sin \phi(\Theta,Z) \,\mathbf{e}_y 
	+a_0  \,\cos \theta (\Theta,Z) \,\mathbf{e}_z\,.
\end{equation}
Moreover, \eqref{eq:r-StoS-Radial-Cylinder-Sphere-2} gives us $r^2=(R+a_0)^2$, and thus $r(R)=R+a_0$.
We use cylindrical and spherical coordinates in the reference and current configurations, respectively, to represent the deformation as
\begin{equation}  
	r=R+R_0\,, \qquad \theta=\theta(\Theta,Z) \,, \qquad \phi=\phi(\Theta,Z)\,,
\end{equation}
where $R_0$ is an arbitrary constant such that $r>0$. The deformation gradient reads
\begin{equation} 
	\mathbf{F}= \begin{bmatrix}
	1& 0 & 0 \\
	0& \theta_{,\Theta} & \theta_{,Z} \\
	0& \phi_{,\Theta} & \phi_{,Z} \\
\end{bmatrix}  \,.
\end{equation}
Using the metric tensor $\mathbf{g}=\operatorname{diag} (1,r^2,r^2 \,\sin^2 \theta)$, $\mathbf{C}^\flat$ is found to be
\begin{equation} \label{eq:Cauchy deformation-StoS-Radial-Cylinder-Sphere}
	\mathbf{C}^\flat=\begin{bmatrix}
	1& 0 & 0 \\
	0& r^2 \,\theta_{,\Theta}^2+r^2 \,\phi_{,\Theta}^2 \,\sin^2 \theta & r^2 \,\theta_{,\Theta} \,\theta_{,Z}
	+r^2 \,\phi_{,\Theta} \, \phi_{,Z} \,\sin^2 \theta  \\
	0& r^2 \,\theta_{,\Theta} \,\theta_{,Z}+r^2 \,\phi_{,\Theta} \, \phi_{,Z} \,\sin^2 \theta 
	& r^2 \,\theta_{,Z}^2+r^2 \,\phi_{,Z}^2 \,\sin^2 \theta \\
\end{bmatrix}  \,.
\end{equation}
The first principal invariant of the right Cauchy--Green tensor is then given as
\begin{equation} 
	I_1=1+\frac{(R+a_0)^2}{R^2} \,\theta_{,\Theta}^2+\frac{(R+a_0)^2}{R^2} 
	\,\phi_{,\Theta}^2 \,\sin^2 \theta+(R+a_0)^2 \,\theta_{,Z}^2+(R+a_0)^2 \,\phi_{,Z}^2 \,\sin^2 \theta  \,, 
\end{equation}
which can be further simplified to read
\begin{equation} 
\begin{split}
	I_1=&\frac{a_0^2}{R^2} \,(\theta_{,\Theta}^2+\phi_{,\Theta}^2 \,\sin^2 \theta)+
	\frac{2\, a_0}{R} \,(\theta_{,\Theta}^2+\phi_{,\Theta}^2 \,\sin^2 \theta)+(1+\theta_{,\Theta}^2
	+\phi_{,\Theta}^2 \,\sin^2 \theta+a_0^2 \,\theta_{,Z}^2+a_0^2 \,\phi_{,Z}^2 \,\sin^2 \theta ) \\[2mm]
	&+2 \,a_0 \,(\theta_{,Z}^2+\phi_{,Z}^2 \,\sin^2 \theta) \,R+(\theta_{,Z}^2
	+\phi_{,Z}^2 \,\sin^2 \theta) \,R^2\,.
\end{split}
\end{equation}
The first principal invariant depends only on $R$ if the following conditions are satisfied
 \begin{equation}  \label{eq:First invar-Cond-StoS-Radial-Cylinder-Sphere-1}
	\theta_{,\Theta}^2+\phi_{,\Theta}^2 \,\sin^2 \theta =c_1 \,,\qquad
	 \theta_{,Z}^2+\phi_{,Z}^2 \,\sin^2 \theta =c_2\,,
\end{equation}
where $c_1$ and $c_2$ are constants. Moreover, the third principal invariant is calculated as
 \begin{equation} 
	I_3=\frac{(R+a_0)^4 \,}{R^2} \,(\theta_{,\Theta} \,\phi_{,Z}-\theta_{,Z} \,\phi_{,\Theta})^2 \,\sin^2 \theta \,.
\end{equation}
Thus, $I_3$ is independent of $\Theta$ and $Z$ if and only if
 \begin{equation}  \label{eq:Third invar-Cond-StoS-Radial-Cylinder-Sphere-1}
	(\theta_{,\Theta} \,\phi_{,Z}-\theta_{,Z} \,\phi_{,\Theta})^2 \sin^2 \theta=c_3^2 \,,
\end{equation}
where $c_3$ is a constant. Multiplying \eqref{eq:First invar-Cond-StoS-Radial-Cylinder-Sphere-1}$_1$ by \eqref{eq:First invar-Cond-StoS-Radial-Cylinder-Sphere-1}$_2$ and subtracting \eqref{eq:Third invar-Cond-StoS-Radial-Cylinder-Sphere-1} from the result yields
 \begin{equation}  \label{eq:First and Third invar-Cond-StoS-Radial-Cylinder-Sphere}
	\theta_{,\Theta} \,\theta_{,Z}+\phi_{,\Theta} \, \phi_{,Z} \,\sin^2 \theta=c_4 \,,
\end{equation}
where $c_4=\pm \sqrt{c_1 \,c_2-c_3^2}$. 
From \eqref{eq:First invar-Cond-StoS-Radial-Cylinder-Sphere-1} and \eqref{eq:First and Third invar-Cond-StoS-Radial-Cylinder-Sphere}, $\mathbf{C}^\flat$ reduces to read
\begin{equation}
	\mathbf{C}^\flat= \begin{bmatrix}
	1& 0 & 0 \\
	0& c_1 \,(R+a_0)^2  & c_4 \,(R+a_0)^2  \\
	0& c_4 \,(R+a_0)^2 & c_2 \,(R+a_0)^2 \\
\end{bmatrix} \,.
\end{equation}
Consider the motion of a body $\varphi_t:\mathcal{B} \to\mathcal{S}$, where $(\mathcal{B},\mathbf{G})$ and $(\mathcal{S},\mathbf{g})$ are three-dimensional Euclidean spaces. Since the current space is Euclidean, the metric tensor $\mathbf{g}$ is flat, and hence its Riemann curvature tensor vanishes: $\boldsymbol{\mathscr{R}}(\mathbf{g})=\mathbf{0}$,
where $\boldsymbol{\mathscr{R}}$ is the Riemann curvature tensor. Thus, pull-back of $\boldsymbol{\mathscr{R}}$ to $\mathcal{B}$, i.e., $\varphi^*\boldsymbol{\mathscr{R}}(\mathbf{g})$ also vanishes. We know that $\varphi^*\boldsymbol{\mathscr{R}}(\mathbf{g})=\boldsymbol{\mathscr{R}}(\varphi^* \mathbf{g})$. Therefore,
\begin{equation}  
	\boldsymbol{\mathscr{R}}(\mathbf{C^\flat})=\mathbf{0}\,,
\end{equation}
where $\mathbf{C}^\flat=\varphi^* \mathbf{g}$. The components of $\boldsymbol{\mathscr{R}}(\mathbf{C^\flat})$ are
\begin{equation}  \label{eq:Riemann curvature-StoS-Radial-Cylinder-Sphere}
\mathscr{R}^A{}_{BCD}=\frac{\partial \Gamma^A{}_{DB}}{\partial X^C}-\frac{\partial \Gamma^A{}_{CB}}{\partial X^D}+\Gamma^A{}_{CE} \,\Gamma^E{}_{DB}-\Gamma^A{}_{DE} \,\Gamma^E{}_{CB} \,,
\end{equation}
where $\{X^A\}$ is the cylindrical coordinate chart $(R,\Theta,Z)$ in the reference configuration, and $\Gamma^A{}_{BC}$ are the components of the Levi–Civita connection associated with the metric $\mathbf{C^\flat}$ given by
\begin{equation}  \label{eq:Connection-StoS-Radial-Cylinder-Sphere}
	2 \,C_{AB} \, \Gamma^A{}_{DC}=\frac{\partial C_{CB}}{\partial X^D}
	+\frac{\partial C_{DB}}{\partial X^C}-\frac{\partial C_{DC}}{\partial X^B} \,.
\end{equation}
We first substitute the components of $\mathbf{C}^\flat$ into \eqref{eq:Connection-StoS-Radial-Cylinder-Sphere} to compute $\Gamma^A{}_{BC}$. The resulting components are then inserted into \eqref{eq:Riemann curvature-StoS-Radial-Cylinder-Sphere} to obtain
\begin{equation}  
	\mathscr{R}^3{}_{332}=-\mathscr{R}^3{}_{323}=\mathscr{R}^2{}_{223}
	=-\mathscr{R}^2{}_{232}=-c_4 \,, \quad
	\mathscr{R}^3{}_{223}=-\mathscr{R}^3{}_{232}=c_1 \,, \quad
	\mathscr{R}^2{}_{332}=-\mathscr{R}^2{}_{323}=c_2 \,.
\end{equation}
Note that all other components of $\boldsymbol{\mathscr{R}}$ vanish identically. Thus, $\boldsymbol{\mathscr{R}}(\mathbf{C^\flat})$ vanishes if and only if $c_1=c_2=c_4=0$. Since deformations associated with this solution are inadmissible (because $I_3=0$), one concludes that there are no universal deformations mapping cylindrically radial fibers to spherically radial lines.

\subsubsection{All principal invariants are constant}

Let us assume that all principal invariants of the right Cauchy--Green tensor are constant. From \eqref{eq:Cauchy-Deformation-Components-StoS-Radial-Cylinder}, the first principal invariant is written as
\begin{equation} 
	I_1= \frac{\lVert \mathbf{a}_{,\Theta} \rVert^2_{\mathbf{g}}}{R^2}
	+\frac{2 \, \llangle \mathbf{a}_{,\Theta} , \mathbf{n}_{,\Theta} \rrangle_{\mathbf{g}}}{R}
	+\left(1+\lVert \mathbf{n}_{,\Theta} \rVert^2_{\mathbf{g}}
	+\lVert \mathbf{a}_{,Z} \rVert^2_{\mathbf{g}} \right)
	+2 \,R \, \llangle \mathbf{a}_{,Z} , \mathbf{n}_{,Z} \rrangle_{\mathbf{g}}
	+R^2 \,\lVert \mathbf{n}_{,Z} \rVert^2_{\mathbf{g}} \,,
\end{equation}
which is constant if and only if the following conditions hold
\begin{equation} \label{eq:First invar-Constant-StoS-Radial-Cylinder-Constant Invar}
	\mathbf{a}_{,\Theta}=0 \,, \qquad
	\mathbf{n}_{,Z}=0 \,, \qquad
	\lVert \mathbf{n}_{,\Theta} \rVert^2_{\mathbf{g}}+\lVert \mathbf{a}_{,Z} \rVert^2_{\mathbf{g}}=c_1 \,,
\end{equation}
where $c_1$ is a constant. From \eqref{eq:First invar-Constant-StoS-Radial-Cylinder-Constant Invar}$_1$ and \eqref{eq:First invar-Constant-StoS-Radial-Cylinder-Constant Invar}$_2$ it follows that $\mathbf{a}=\mathbf{a}(Z)$ and $\mathbf{n}=\mathbf{n} (\Theta)$. Thus, \eqref{eq:First invar-Constant-StoS-Radial-Cylinder-Constant Invar}$_3$ implies that
\begin{equation} \label{eq:n,Theta & a,Z-Constant-StoS-Radial-Cylinder-Constant Invar}
	\lVert \mathbf{n}_{,\Theta} \rVert_{\mathbf{g}}=c_2 \,, \qquad
	\lVert \mathbf{a}_{,Z} \rVert_{\mathbf{g}}=c_3 \,,
\end{equation}
where $c_2$ and $c_3$ are nonzero constants. The deformation gradient is now written as 
\begin{equation}
	\mathbf{F}=\begin{bmatrix}
	n_1 &  n_{1,\Theta} \,R & a_{1,Z}   \\
	n_2 &  n_{2,\Theta} \,R & a_{2,Z}   \\
	n_3 &  n_{3,\Theta} \,R & a_{3,Z}   \\
\end{bmatrix}\,,
\end{equation}
where $\mathbf{n}$, $\mathbf{n}_{,\Theta}$ and $\mathbf{a}_{,Z}$ are three linearly independent vectors. Knowing that $\llangle \mathbf{n} , \mathbf{n}_{,\Theta} \rrangle_{\mathbf{g}}=0$, the right Cauchy--Green tensor reads
\begin{equation} \label{eq:Cauchy deformation-StoS-Radial-Cylinder-Constant Invar}
	\mathbf{C}^\flat=\begin{bmatrix}
	1& 0 & \llangle \mathbf{n} , \mathbf{a}_{,Z} \rrangle_{\mathbf{g}} \\
	0& c_2^2 \,R^2 & \llangle\mathbf{a}_{,Z} , \mathbf{n}_{,\Theta}\rrangle_{\mathbf{g}} \,R  \\
	\llangle \mathbf{n} , \mathbf{a}_{,Z} \rrangle_{\mathbf{g}}& \llangle\mathbf{a}_{,Z} , \mathbf{n}_{,\Theta} \rrangle_{\mathbf{g}} \,R & c_3^2 \\
\end{bmatrix} \,,
\end{equation}
where we have used \eqref{eq:n,Theta & a,Z-Constant-StoS-Radial-Cylinder-Constant Invar} together with $\lVert \mathbf{n} \rVert_{\mathbf{g}}=1$. From \eqref{eq:Cauchy deformation-StoS-Radial-Cylinder-Constant Invar}, we have $I_1=1+c_2^2+c_3^2$, $I_2=c_2^2 \,c_3^2+c_2^2+c_3^2-\llangle\mathbf{a}_{,Z} , \mathbf{n}_{,\Theta} \rrangle_{\mathbf{g}}^2 -\llangle\mathbf{n} , \mathbf{a}_{,Z} \rrangle_{\mathbf{g}}^2$, and $I_3=c_2^2 \,c_3^2- \llangle \mathbf{a}_{,Z} , \mathbf{n}_{,\Theta} \rrangle_{\mathbf{g}}^2-c_2^2 \, \llangle \mathbf{n} , \mathbf{a}_{,Z} \rrangle_{\mathbf{g}}^2$. Thus, the principal invariants are constant if $c_2^2 \,c_3^2+c_2^2+c_3^2-\llangle\mathbf{a}_{,Z} , \mathbf{n}_{,\Theta} \rrangle_{\mathbf{g}}^2 -\llangle\mathbf{n} , \mathbf{a}_{,Z} \rrangle_{\mathbf{g}}^2=\bar{c}_1$ and
$c_2^2 \,c_3^2- \llangle \mathbf{a}_{,Z} , \mathbf{n}_{,\Theta} \rrangle_{\mathbf{g}}^2-c_2^2 \, \llangle \mathbf{n} , \mathbf{a}_{,Z} \rrangle_{\mathbf{g}}^2=\bar{c}_2$, where $\bar{c}_1$ and $\bar{c}_2$ are constants. Subtracting these two expressions gives us  
\begin{equation} \label{eq:I_2 and I_3-Constant-StoS-Radial-Cylinder-Constant Invar}
	(1-c_2^2) \,\llangle\mathbf{n} , \mathbf{a}_{,Z} \rrangle_{\mathbf{g}}^2=\bar{c}_2-\bar{c}_1+c_2^2+c_3^2\,.
\end{equation}
First assume that $c_2 \ne 1$. Then, \eqref{eq:I_2 and I_3-Constant-StoS-Radial-Cylinder-Constant Invar} implies that $\llangle\mathbf{n} , \mathbf{a}_{,Z} \rrangle_{\mathbf{g}}$ is constant. Therefore, $\llangle \mathbf{a}_{,Z} , \mathbf{n}_{,\Theta}\rrangle_{\mathbf{g}}$ must also be constant, and $\mathbf{C}^\flat$ can be rewritten as
\begin{equation} 
	\mathbf{C}^\flat=\begin{bmatrix}
	1& 0 & \bar{c}_3 \\
	0& c_2^2 \,R^2 & c_4 \,R  \\
	\bar{c}_3 & c_4 \,R  & c_3^2 \\
\end{bmatrix} \,,
\end{equation}
where $\bar{c}_3$ and $c_4$ are constants. It can be shown that the compatibility condition $\boldsymbol{\mathscr{R}} (\mathbf{C}^\flat)=\mathbf{0}$ is satisfied if and only if $c_4=\llangle \mathbf{a}_{,Z} , \mathbf{n}_{,\Theta}\rrangle_{\mathbf{g}}=0$. This implies that $\llangle \mathbf{a}_{,ZZ} , \mathbf{n}_{,\Theta}\rrangle_{\mathbf{g}}=0$. Moreover, from $\llangle \mathbf{a}_{,Z} ,\mathbf{n}\rrangle_{\mathbf{g}}=\bar{c}_3$ and $\llangle\mathbf{a}_{,Z} , \mathbf{a}_{,Z}\rrangle_{\mathbf{g}}=c_3^2$, it follows that $\llangle \mathbf{a}_{,ZZ} ,\mathbf{n}\rrangle_{\mathbf{g}}=0$ and $\llangle\mathbf{a}_{,ZZ} , \mathbf{a}_{,Z}\rrangle_{\mathbf{g}}=0$. We know that $\mathbf{n}$, $\mathbf{n}_{,\Theta}$ and $\mathbf{a}_{,Z}$ are three linearly independent vectors in the Euclidean $3$-space. Since the inner product of $\mathbf{a}_{,ZZ}$ with each of these three vectors is zero, it follows that $\mathbf{a}_{,ZZ}=\mathbf{0}$, and hence $\mathbf{a}_{,Z}=\mathbf{a}_0$, where $\mathbf{a}_0$ is a constant vector.

Since $\mathbf{a}_{,\Theta}=\mathbf{0}$, we introduce $\bar{\mathbf{a}}$ to parametrize a deformed surface as follows
\begin{equation} \label{eq:Position vector-StoS-Radial-Cylinder-Constant Invar}
	\bar{\mathbf{a}} (\Theta,Z)=\mathbf{a}(Z)+R_0 \,\mathbf{n}(\Theta)\,,
\end{equation}
where $R_0$ is a constant. Differentiating both sides of \eqref{eq:Position vector-StoS-Radial-Cylinder-Constant Invar} with respect to $\Theta$ and $Z$ gives us $\bar{\mathbf{a}}_{,\Theta}=R_0 \,\mathbf{n}_{,\Theta}$ and $\bar{\mathbf{a}}_{,Z}=\mathbf{a}_0$. Therefore, the unit normal to each deformed surface is given as $\bar{\mathbf{n}}=\frac{\mathbf{n}_{,\Theta} \times \mathbf{a}_0}{\lVert \mathbf{n}_{,\Theta} \times \mathbf{a}_0 \rVert_{\mathbf{g}}}$. Using \eqref{eq:n,Theta & a,Z-Constant-StoS-Radial-Cylinder-Constant Invar} and $\llangle \mathbf{a}_0 , \mathbf{n}_{,\Theta}\rrangle_{\mathbf{g}}=0$, we have $\bar{\mathbf{n}}=\frac{\mathbf{n}_{,\Theta} \times \mathbf{a}_0}{c_2 \,c_3}$, which implies that $\bar{\mathbf{n}}=\bar{\mathbf{n}} (\Theta)$. Therefore, the Gaussian curvature of each deformed surface is zero. This means that the deformed surfaces are generalized cylindrical surfaces with a constant ruling direction. Without loss of generality, and noting that $\lVert \mathbf{a}_{,Z} \rVert_{\mathbf{g}}=\lVert \mathbf{a}_0 \rVert_{\mathbf{g}}=c_3$, we may take $\mathbf{a}_0=c_3 \,\mathbf{e}_z$. The other possibilities differ from this solution only by a rigid body motion. Thus, $\mathbf{a}(Z)=x_0 \,\mathbf{e}_x+y_0 \,\mathbf{e}_y+(c_3 \,Z+z_0) \,\mathbf{e}_z$, where $x_0$, $y_0$ and $z_0$ are constants. Since $\llangle \mathbf{a}_0 , \mathbf{n}\rrangle_{\mathbf{g}}$ is constant, $\mathbf{n}$ can be written as $\mathbf{n} (\Theta)=\sin \psi_0 \,\cos \phi(\Theta) \,\mathbf{e}_x+\sin \psi_0 \,\sin \phi(\Theta) \,\mathbf{e}_y+\cos \psi_0 \,\mathbf{e}_z$, where $\phi=\phi (\Theta)$ is a smooth function and $\psi_0$ is a constant. Thus, $\mathbf{n}_{,\Theta} (\Theta)=-\phi_{,\Theta} \,\sin \psi_0 \,\sin \phi(\Theta) \,\mathbf{e}_x+\phi_{,\Theta} \,\sin \psi_0 \,\cos \phi(\Theta) \,\mathbf{e}_y$. The condition \eqref{eq:n,Theta & a,Z-Constant-StoS-Radial-Cylinder-Constant Invar}$_1$ gives us $\rvert \phi_{,\Theta}\lvert \,\sin \psi_0 =c_2$, and hence $\phi(\Theta)=\frac{c_2}{\sin \psi_0} \,\Theta+\theta_0$, where $\theta_0$ is a constant and $\sin \psi_0 \ne 0$. Recalling that $\bar{\mathbf{n}}=\bar{\mathbf{n}} (\Theta)$, the mean curvature of the deformed surface corresponding to the cylindrical surface $R = R_0$ in the reference configuration is given by
\begin{equation} 
	H = -\frac{R_0\,(\mathbf{n}_{,\Theta} \, \times \,\mathbf{a}_{0}) \cdot \left(\bar{\mathbf{n}}_{,\Theta} \, \times \,\mathbf{a}_{0}\right)}{2 \,R_0^2\,(\mathbf{n}_{,\Theta} 
	\, \times \,\mathbf{a}_{0}) \cdot (\mathbf{n}_{,\Theta} \, \times \,\mathbf{a}_{0})}=-\frac{1}{2 \,R_0 \,\sin \psi_0}\,.
\end{equation}
This, together with zero Gaussian curvature, implies that the deformed surface is necessarily a circular cylinder with radius $R_0 \,\sin \psi_0$. 

According to \eqref{eq:Deformation-R-Lines-StoS-Radial-Cylinder}, the deformation can be expressed as
\begin{equation} 
	x=x_0+R\, \sin \psi_0 \,\cos \phi(\Theta)\,, \qquad
    y=y_0+R\, \sin \psi_0 \,\sin \phi(\Theta)\,, \qquad
    z=c_3 \,Z+z_0+R\, \cos \psi_0 \,.
\end{equation}
Thus, using cylindrical coordinates $(r,\theta,z)$ in the ambient space, one has
\begin{equation} \label{eq:Def-Cylindrical-StoS-Radial-Cylinder-Constant Invar}
	r=\sin \psi_0 \,R, \qquad
    \theta=\theta(\Theta)\,, \qquad
    z=R\, \cos \psi_0+c_3 \,Z+z_0\,,
\end{equation}
where $\theta_{,\Theta}=\phi_{,\theta}=\frac{c_2}{\sin \psi_0}$.
The Finger deformation tensor reads
\begin{equation} 
	\mathbf{b}^\sharp=\begin{bmatrix}
	\sin^2 \psi_0& 0 & \sin \psi_0 \,\cos \psi_0 \\
	0&\dfrac{c_2^2}{\sin^2 \psi_0 \,R^2} & 0  \\
	\sin \psi_0 \,\cos \psi_0 & 0  & c_3^2+\cos^2 \psi_0\\
\end{bmatrix} \,.
\end{equation}
Consequently, $\operatorname{div} \mathbf{b}^\sharp$ is obtained to be
\begin{equation} 
	\operatorname{div} \mathbf{b}^\sharp=\left(\frac{\sin \psi_0}{R}-\frac{c_2^2}{R \,\sin \psi_0} \right) \mathbf{e}_r+\frac{\cos \psi_0}{R} \,\mathbf{e}_z\,.
\end{equation}
From \eqref{eq:Def-Cylindrical-StoS-Radial-Cylinder-Constant Invar}, it follows that $\mathbf{n}=\sin \psi_0 \,\mathbf{e}_r+\cos \psi_0 \,\mathbf{e}_z$. Now consider the universality constraint \eqref{eq:Universality-Constraints-Straight to straight-1}. If $\cos \psi_0 \ne 0$, this constraint requires that $c_2=0$ which is an inadmissible solution. Therefore, the universality constraint is satisfied if and only if $\cos \psi_0=0$, which implies that $\mathbf{n}=\bar{\mathbf{n}}=\mathbf{e}_r$ and $\mathbf{a}_0$ is orthogonal to $\mathbf{n}$. Hence, $\mathbf{n}$ is orthogonal to the deformed surfaces. Noting that $\sin \psi_0=1$, the deformation is written as    
\begin{equation} \label{eq:Universal Def-StoS-Radial-Cylinder-Constant Invar} 
	r=R\,, \qquad
	\theta= c_2 \,\Theta+\theta_0\,, \qquad
	z= c_3 \,Z+z_0 \,.
\end{equation}
The resulting deformation is characterized by the bending and stretching of a cylindrical sector, which is inhomogeneous if $c_2\ne1$. However, this deformation is a special case of \eqref{eq:Deformation-StoS-Radial-Cylinder-Cylinder-3} and hence is not a new universal deformation.

\begin{remark}
Consider Family $5$ universal deformations of incompressible isotropic solids:
\begin{equation}
	r=c_1 \,R\,, \qquad
	\theta=c_5 \,\log R+c_2 \,\Theta+\theta_0\,  \qquad
        z=\frac{1}{c_1^2 \,c_2}\,Z +z_0\,,
\end{equation}
where $c_5$ is a constant. 
When $c_1=1$, $c_5=0$, and $c_3=\frac{1}{c_2}$, Family $5$ deformations reduce to a subset of the family of deformations given by \eqref{eq:Universal Def-StoS-Radial-Cylinder-Constant Invar}. Thus, the two families have a non-trivial intersection.
\end{remark}

Now assume that $c_2=\rVert \mathbf{n}_{,\Theta} \rVert=1$. Thus, $I_1=2+c_3^2$, $I_2=2 \,c_3^2+1-\llangle\mathbf{a}_{,Z} , \mathbf{n}_{,\Theta} \rrangle_{\mathbf{g}}^2 -\llangle\mathbf{n} , \mathbf{a}_{,Z} \rrangle_{\mathbf{g}}^2$, and $I_3=c_3^2- \llangle \mathbf{a}_{,Z} , \mathbf{n}_{,\Theta} \rrangle_{\mathbf{g}}^2-\llangle \mathbf{n} , \mathbf{a}_{,Z} \rrangle_{\mathbf{g}}^2$. The principal invariants in this case are constant if and only if
\begin{equation} \label{eq:Cond2-StoS-Radial-Cylinder-Constant Invar} 
	\llangle\mathbf{a}_{,Z} , \mathbf{n}_{,\Theta} \rrangle_{\mathbf{g}}^2 +\llangle\mathbf{n} , \mathbf{a}_{,Z} \rrangle_{\mathbf{g}}^2=c_0^2 \,,
\end{equation}
where $c_0$ is a constant. We showed that if either $\llangle\mathbf{a}_{,Z} , \mathbf{n}_{,\Theta} \rrangle_{\mathbf{g}}$ or $\llangle\mathbf{n} , \mathbf{a}_{,Z} \rrangle_{\mathbf{g}}$ is constant, then both must necessarily be zero. Thus, it is assumed that they are nonconstant functions. We define the vector $\mathbf{u}=\mathbf{u}(\Theta)$ as $\mathbf{u}=\mathbf{n} \times \mathbf{n}_{,\Theta}$, which is a unit vector since $\mathbf{n}$ and $\mathbf{n}_{,\Theta}$ are orthonormal vectors. Knowing that $\{\mathbf{n},\mathbf{n}_{,\Theta},\mathbf{u}\}$ form an orthonormal basis, and that $\lVert \mathbf{a}_{,Z} \rVert_{\mathbf{g}}=c_3$, one can express $\mathbf{a}_{,Z}$ as $\mathbf{a}_{,Z}=c_3 \sin \alpha \,\cos \beta \,\mathbf{n}+c_3 \sin \alpha \,\sin \beta \,\mathbf{n}_{,\Theta}+c_3 \,\cos \alpha \, \mathbf{u}$, where $\alpha=\alpha(\Theta,Z)$ and $\beta=\beta(\Theta,Z)$ are smooth functions. Substituting this into \eqref{eq:Cond2-StoS-Radial-Cylinder-Constant Invar} gives us $c_3^2 \,\sin^2 \alpha=c_0^2$, which implies that $\alpha=\alpha_0$, where $\alpha_0$ is constant. Noting that $\alpha$ is the angle between $\mathbf{a}_{,Z}$ and $\mathbf{u}$, and that $\lVert \mathbf{u} \rVert_{\mathbf{g}}$ and $\lVert \mathbf{a}_{,Z} \rVert_{\mathbf{g}}$ are constant, one concludes that $\llangle \mathbf{a}_{,Z},\mathbf{u}\rrangle_{\mathbf{g}}$ is constant, and hence $\llangle \mathbf{u}_{,\Theta} , \mathbf{a}_{,Z}\rrangle_{\mathbf{g}}=0$. Moreover, from $\llangle \mathbf{u},\mathbf{u}\rrangle_{\mathbf{g}}=1$ and $\llangle \mathbf{u},\mathbf{n}\rrangle_{\mathbf{g}}=\llangle \mathbf{u},\mathbf{n}_{,\Theta}\rrangle_{\mathbf{g}}=0$, one can show that $\llangle \mathbf{u}_{,\Theta},\mathbf{u}\rrangle_{\mathbf{g}}=\llangle \mathbf{u}_{,\Theta},\mathbf{n}\rrangle_{\mathbf{g}}=0$. Note that $\mathbf{a}_{,Z}$ does not lie in the plane spanned by $\{\mathbf{n},\mathbf{u}\}$, since $\llangle \mathbf{a}_{,Z},\mathbf{n}_{,\Theta}\rrangle_{\mathbf{g}}\ne 0$. Thus, the vectors $\mathbf{a}_{,Z}$, $\mathbf{u}$ and $\mathbf{n}$ are linearly independent, and the inner product of $\mathbf{u}_{,\Theta}$ with each of them is zero. This implies that $\mathbf{u}_{,\Theta}=\mathbf{0}$, and hence $\mathbf{u}=\mathbf{u}_0$, where $\mathbf{u}_0$ is a constant vector. Without loss of generality, we can take $\mathbf{u}_0=\mathbf{e}_z$. Thus, $\mathbf{n}=\cos \psi(\Theta) \,\mathbf{e}_x+\sin \psi(\Theta) \,\mathbf{e}_y$ and $\mathbf{n}_{,\Theta}=-\psi_{,\Theta} \,\sin \psi(\Theta) \,\mathbf{e}_x+\psi_{,\Theta} \,\cos \psi(\Theta) \,\mathbf{e}_y$, where $\psi=\psi(\Theta)$ is a smooth function. From $\lVert \mathbf{n}_{,\Theta} \rVert_{\mathbf{g}}=1$, it follows that $\psi_{,\Theta}=1$, and hence $\psi=\Theta+\Theta_0$ ($\Theta_0$ is a constant). The deformation is then written as 
\begin{equation} \label{eq:Def2-StoS-Radial-Cylinder-Constant Invar} 
	x=R\, \cos (\Theta+\Theta_0)+a_1(Z) \,, \qquad
    y=R \,\sin  (\Theta+\Theta_0)+a_2(Z) \,, \qquad
    z=a_3(Z) \,.
\end{equation}
Imposing the condition \eqref{eq:Cond2-StoS-Radial-Cylinder-Constant Invar} gives us $a_{1,Z}^2(Z)+a_{2,Z}^2(Z)=c_0^2$. Recalling that $a_{1,Z}^2(Z)+a_{2,Z}^2(Z)+a_{3,Z}^2(Z)=c_3^2$, one obtains $a_{3,Z}(Z)= \sqrt{c_3^2-c_0^2}$, and hence $a_3(Z)=\bar{c}_0 \,Z+z_0$, where $z_0$ is a constant, $\bar{c}_0=\sqrt{c_3^2-c_0^2}$, and $c_3^2 >c_0^2$. Using Cartesian coordinates in the reference and current configurations and ignoring rigid body rotation, \eqref{eq:Def2-StoS-Radial-Cylinder-Constant Invar} is rewritten as   
\begin{equation} \label{eq:Def3-StoS-Radial-Cylinder-Constant Invar} 
	x=X+a_1(Z) \,, \qquad
    y=Y+a_2(Z) \,, \qquad
    z=\bar{c}_0 \,Z+z_0 \,.
\end{equation}
Note that \eqref{eq:Def3-StoS-Radial-Cylinder-Constant Invar} is, in general, an inhomogeneous deformation with constant principal stretches. The Finger deformation tensor reads
\begin{equation} 
	\mathbf{b}^\sharp=\begin{bmatrix}
	1+a^2_{1,Z}& a_{1,Z} \,a_{2,Z} &  \bar{c}_0 \,a_{1,Z} \,\\
	a_{1,Z} \,a_{2,Z}& 1+a^2_{2,Z} & \bar{c}_0 \, a_{2,Z}   \\
	 \bar{c}_0 \,a_{1,Z}& \bar{c}_0 \,a_{2,Z} & c_3^2 \\
\end{bmatrix} \,.
\end{equation}
It can be shown that the universality constraints \eqref{eq:Universality-Constraints-Straight to straight-1} and \eqref{eq:Universality-Constraints-Straight to straight-2} are satisfied if and only if $a_{1,ZZ}=a_{2,ZZ}=0$. Thus, the deformation \eqref{eq:Def3-StoS-Radial-Cylinder-Constant Invar} is rewritten as
\begin{equation} \label {eq:Def-Universal-StoS-Radial-Cylinder-Constant Invar}
\begin{dcases}
	x=X+k_1 \,Z+x_0\,,\\
	y =Y+k_2 \,Z+y_0\,,\\
	z=\bar{c}_0 \,Z+z_0,
\end{dcases}
\end{equation}
where $k_1$, $k_2$, $x_0$ and $y_0$ are constants. Note that since the principal invariants are constant, the remaining universality constraints are also satisfied, and hence \eqref{eq:Def-Universal-StoS-Radial-Cylinder-Constant Invar} is universal. We refer to this family of homogeneous deformations as \textit{Family $0_S$ Universal Deformations}.

\begin{prop}
For a compressible isotropic Cauchy elastic solid reinforced by a single family of cylindrically radial inextensible straight fibers, if the deformed fibers remain straight lines, then there are only three families of universal deformations: (i) the \textit{Family $0_S$ universal deformations} (a subset of homogeneous deformations), given by
\begin{equation} 
\begin{dcases}
	x=X+k_1 \,Z+x_0\,,\\
	y =Y+k_2 \,Z+y_0\,,\\
	z=\bar{c}_0 \,Z+z_0,
\end{dcases}
\end{equation}
(ii) the \textit{Family $S_1$ universal deformations}, given by
\begin{equation} 
\begin{dcases}
	x=R+x_0\,,\\
	y=p_1 \,\Theta +q_1 \,Z +y_0\,,\\
	z=p_2 \,\Theta+q_2 \,Z +z_0\,,
\end{dcases}
\end{equation}
and (iii) the \textit{Family $S_2$ universal deformations}, given by
\begin{equation} 
\begin{dcases}
	r=R+R_0\,,\\
	\theta =C_1 \,\Theta +C_2 \,Z+C_5\,,\\
	z=C_3 \,\Theta +C_4 \,Z+C_6\,,
\end{dcases}
\end{equation}
where $x_0$, $y_0$, $z_0$, $k_1$, $k_2$, $\bar{c}_0$, $p_1$, $p_2$, $q_1$, $q_2$, $R_0$, $C_1$, $C_2$, $C_3$, $C_4$, $C_5$ and $C_6$ are constants.
\end{prop}

\subsection{Concentric circular fibers in parallel planes in the reference configuration} 

In this section we assume that the undeformed fibers are tangent to a fixed family of planes and form concentric circles within each plane. In the cylindrical coordinate system $(R,\Theta,Z)$ of the undeformed configuration, the unit vector tangent to the concentric circular fibers is given as $\mathbf{N}=\frac{1}{R} \,\frac{\partial}{\partial \Theta}$.

Consider the surface $\Theta=\Theta_0$, where $\Theta_0$ is a constant, in the undeformed body, which is a plane normal to $\mathbf{N}$. After deformation, this plane is mapped to a surface in the current configuration parametrized by
\begin{equation} 
	\mathbf{x}_{\Theta_0} (R,Z)=\mathbf{a}(R,Z)+\mathbf{n} (R,Z) \,\Theta_0 \,,
\end{equation}
where $\mathbf{a}(R,Z)=(a_1(R,Z),a_2(R,Z),a_3(R,Z))$ and $\mathbf{n}(R,Z)=(n_1(R,Z),n_2(R,Z),n_3(R,Z))$ are smooth vector-valued functions of $R$ and $Z$. Note that $\mathbf{a}$ and $\mathbf{n}$ are independent of $\Theta$ because on the undeformed plane $\Theta$ is constant. Moreover, the deformation is assumed to map the undeformed fibers into straight lines whose tangent vectors are given by $\mathbf{n}=\mathbf{F} \mathbf{N}$. Along each of these lines, $\Theta$ is the varying parameter, while $R$ and $Z$ remain constant. Thus, these lines cannot lie on the deformed surfaces, since each of these surfaces corresponds to a constant value of $\Theta$ in the undeformed configuration. This means that, at each point of a deformed surface corresponding to a plane of constant $\Theta$ in the undeformed configuration, moving along a deformed fiber leads to a point on another deformed surface in the undeformed configuration. In other words, if the reference body is considered as a foliation by planes of constant $\Theta$, then the deformed body is foliated by the corresponding deformed surfaces. Therefore, using Cartesian coordinates $(x,y,z)$ in the current configuration, the deformation is expressed as
\begin{equation}  \label{eq:Deformation-CtoS-1}
\begin{dcases}
	x=a_1(R,Z)+n_1(R,Z)\, \Theta\,,\\
	y =a_2(R,Z)+n_2(R,Z)\, \Theta\,,\\
	z=a_3 \,(R,Z)+n_3(R,Z)\, \Theta \,.
\end{dcases}
\end{equation}
The deformation gradient reads
\begin{equation} 
	\mathbf{F}=\begin{bmatrix}
	a_{1,R} +n_{1,R} \,\Theta &  n_1 &  a_{1,Z} +n_{1,Z} \,\Theta  \\
	a_{2,R} +n_{2,R} \,\Theta & n_2 & a_{2,Z} +n_{2,Z} \,\Theta \\
	a_{3,R} +n_{3,R} \,\Theta & n_3 & a_{3,Z} +n_{3,Z} \,\Theta \\
\end{bmatrix} \,.
\end{equation}
Considering $C_{AB}= F^{a}{}_{A} \,F^{b}{}_{B} \,g_{ab}$, where $\mathbf{g}$ denotes the metric tensor of the Cartesian coordinates in the current configuration, we have
\begin{equation} \label{eq:Cauchy-Deformation-CtoS-2}
	\mathbf{C}^\flat=\begin{bmatrix}
	C_{RR} & \llangle \mathbf{n} , \mathbf{a}_{,R} \rrangle_{\mathbf{g}}+\llangle \mathbf{n} , 
	\mathbf{n}_{,R} \rrangle_{\mathbf{g}} \,\Theta&  C_{RZ} \\
	\llangle \mathbf{n} , \mathbf{a}_{,R} \rrangle_{\mathbf{g}}+ \llangle \mathbf{n} , \mathbf{n}_{,R} 
	\rrangle_{\mathbf{g}} \,\Theta &\lVert \mathbf{n} \rVert^2_{\mathbf{g}}   
	&  \llangle \mathbf{n} , \mathbf{a}_{,Z} \rrangle_{\mathbf{g}}+ \llangle \mathbf{n} , \mathbf{n}_{,Z} 
	\rrangle_{\mathbf{g}} \,\Theta \\
	C_{RZ}  & \llangle \mathbf{n} , \mathbf{a}_{,Z} \rrangle_{\mathbf{g}}
	+ \llangle \mathbf{n} , \mathbf{n}_{,Z} \rrangle_{\mathbf{g}} \,\Theta  & C_{ZZ}   \\
\end{bmatrix}  \,,
\end{equation}
where 
\begin{equation} \label{eq:Cauchy-Deformation-Components-CtoS-Concentric fibers}
\begin{split}
	&C _{RR} =\lVert \mathbf{a}_{,R} \rVert^2_{\mathbf{g}}
	+2\, \Theta \, \llangle \mathbf{a}_{,R}, \mathbf{n}_{,R}\rrangle_{\mathbf{g}}
	+\Theta^2 \,\lVert \mathbf{n}_{,R} \rVert^2_{\mathbf{g}} \,,\\[2mm]
	&C _{R Z} =\llangle \mathbf{a}_{,R} , \mathbf{a}_{,Z} \rrangle_{\mathbf{g}}
	+\Theta \,\left[\llangle \mathbf{a}_{,R} , \mathbf{n}_{,Z} \rrangle_{\mathbf{g}}
	+\llangle \mathbf{n}_{,R} , \mathbf{a}_{,Z} \rrangle_{\mathbf{g}}\right]
	+\Theta^2 \, \llangle \mathbf{n}_{,R} , \mathbf{n}_{,Z} \rrangle_{\mathbf{g}} \,,\\[2mm]
	&C _{ZZ} =\lVert \mathbf{a}_{,Z} \rVert^2_{\mathbf{g}}+ 2 \,\Theta \, \llangle \mathbf{a}_{,Z} , \mathbf{n}_{,Z} 	\rrangle_{\mathbf{g}}+\Theta^2 \,\lVert \mathbf{n}_{,Z} \rVert^2_{\mathbf{g}} \,.
\end{split}
\end{equation}

\subsubsection{At least one principal invariant is not constant} 

First assume that at least one of the principal invariants of the right Cauchy--Green strain tensor is not constant. Using condition \eqref{eq:CN=N & bn=n-StoS}$_1$, we have $C_{AB} \,N^B=N_A=G_{AC} \,N^C$, where $\mathbf{G}=\operatorname{diag} (1,R^2,1)$. This implies that $C_{\Theta R}=C_{\Theta Z}=0$ and $C_{\Theta \Theta}=R^2$, and hence $\mathbf{C}^\flat$ takes the following form
\begin{equation} \label{eq:Cauchy-Deformation-CtoS-1}
\mathbf{C}^\flat= \begin{bmatrix}
	C_{RR} & 0 & C_{RZ}  \\
	0 & R^2& 0 \\
	C_{RZ} & 0 & C_{ZZ}   \\
\end{bmatrix} \,.
\end{equation}
Imposing the constraint \eqref{eq:I and C-relation-StoS-Radial-Cylinder-2} gives us $I_{i,R}=I_{i,Z}=0$, and thus the principal invariants of the right Cauchy--Green tensor depend only on $\Theta$, i.e., $
I_i=I_i (\Theta)\,, \quad i=1,2,3$.

A direct comparison of \eqref{eq:Cauchy-Deformation-CtoS-2} and \eqref{eq:Cauchy-Deformation-CtoS-1}, and noting that $C_{R\Theta}=0$ for all $\Theta$, implies that
\begin{equation} \label{eq:Norm n-CtoS}
	\llangle \mathbf{n} , \mathbf{n} \rrangle_{\mathbf{g}}=R^2\,, \qquad
	\llangle \mathbf{n} , \mathbf{n}_{,R} \rrangle_{\mathbf{g}} =0 \,.
\end{equation}
Differentiating \eqref{eq:Norm n-CtoS}$_1$ with respect to $R$ gives us
\begin{equation} \label{eq:n and n_R-CtoS-1}
	 \llangle \mathbf{n} , \mathbf{n}_{,R} \rrangle_{\mathbf{g}} =R \,.
\end{equation}
Evidently, \eqref{eq:n and n_R-CtoS-1} is inconsistent with \eqref{eq:Norm n-CtoS}$_2$. Thus, the conditions $C_{\Theta\Theta}=R^2$ and $C_{R\Theta}=0$ cannot be satisfied simultaneously. In other words, \eqref{eq:Deformation-CtoS-1} does not admit a solution satisfying the constraint $\mathbf{C} \cdot \mathbf{N}=\mathbf{N}$. Consequently, no universal deformation exists that maps concentric circular fibers in parallel planes to straight lines.

\subsubsection{All principal invariants are constant}

The inextensibility constraint implies that $\lVert \mathbf{n} \rVert^2_{\mathbf{g}}=R^2$. Using this constraint and \eqref{eq:Cauchy-Deformation-Components-CtoS-Concentric fibers}, one calculates $I_1$ as follows
\begin{equation} 
	I_1=\left( 1+\lVert \mathbf{a}_{,R} \rVert^2_{\mathbf{g}}+\lVert \mathbf{a}_{,Z} \rVert^2_{\mathbf{g}} \right)
	+2\, \Theta \,\left[ \llangle \mathbf{a}_{,R}, \mathbf{n}_{,R}\rrangle_{\mathbf{g}}+\llangle \mathbf{a}_{,Z} , \mathbf{n}_{,Z} 	\rrangle_{\mathbf{g}} \right]
	+\Theta^2 \, \left( \lVert \mathbf{n}_{,R} \rVert^2_{\mathbf{g}}+\lVert \mathbf{n}_{,Z} \rVert^2_{\mathbf{g}} \right) \,,
\end{equation}
which is constant if $\mathbf{n}_{,R}=\mathbf{n}_{,Z}=0$. This implies that $\mathbf{n}$ is a constant vector which is inconsistent with the inextensibility constraint $\lVert \mathbf{n} \rVert^2_{\mathbf{g}}=R^2$. Thus, there are no universal deformations satisfying the constraints.

\begin{prop}
For a compressible isotropic Cauchy elastic solid reinforced by a single family of concentric circular fibers in parallel planes, there is no universal deformation that maps the fibers to straight lines. 
\end{prop}

\subsection{Spherically radial fibers in reference configuration} 

Consider a compressible, isotropic Cauchy elastic material reinforced by a single family of inextensible fibers that are distributed radially from the center of a sphere. We use spherical coordinates $(R,\Theta,\Phi)$ in the reference configuration and define the directions of the undeformed fibers as $\mathbf{N}=\frac{\partial}{\partial R}$.

We use an argument similar to that in the previous sections and regard the undeformed body as a foliation by concentric spherical surfaces with normal vectors $\mathbf{N}$. Consider a leaf in the undeformed body that is mapped to a surface in the current configuration. Moving from each point on this leaf in the direction of $\mathbf{N}$ corresponds to moving from the associated point on the deformed surface to another point along $\mathbf{n}=\mathbf{F} \mathbf{N}$ in the current space. Thus, the second spherical leaf is obtained from the first by increasing $R$ by the same amount at every point. Correspondingly, in the current configuration, the second deformed surface is generated from the first by moving each point in the direction of $\mathbf{n}$. The deformed body is therefore foliated by the resulting family of deformed surfaces. Since each deformed fiber is a straight line, we can use Cartesian coordinates $(x,y,z)$, with basis vectors $\{\mathbf{e}_x,\mathbf{e}_y,\mathbf{e}_z\}$, to parametrize a deformed fiber in the ambient space as follows
\begin{equation} 
\begin{dcases}
	x = a_1(\Theta_0,\Phi_0) + n_1(\Theta_0,\Phi_0)\,R\,, \\
	y = a_2(\Theta_0,\Phi_0) + n_2(\Theta_0,\Phi_0)\,R\,, \\
	z = a_3(\Theta_0,\Phi_0) + n_3(\Theta_0,\Phi_0)\,R\,,
\end{dcases}
\end{equation}
where $\mathbf{a}(\Theta,\Phi)=(a_1(\Theta,\Phi),a_2(\Theta,\Phi),a_3(\Theta,\Phi))$ and $\mathbf{n}(\Theta,\Phi)=(n_1(\Theta,\Phi),n_2(\Theta,\Phi),n_3(\Theta,\Phi))$ are smooth functions, and $\Theta_0$ and $\Phi_0$ denote fixed values of $\Theta$ and $\Phi$, respectively. As a result, the deformation is written as
\begin{equation} \label{eq:Deformation-StoS-Radial-Sphere-1}
\begin{dcases}
	x = a_1(\Theta,\Phi) + n_1(\Theta,\Phi)\,R\,, \\
	y = a_2(\Theta,\Phi) + n_2(\Theta,\Phi)\,R\,, \\
	z = a_3(\Theta,\Phi) + n_3(\Theta,\Phi)\,R\,.
\end{dcases}
\end{equation}
Note that the spherical leaf corresponding to $R=R_0$ in the undeformed body is mapped to a surface parametrized by $\bar{\mathbf{a}}(\Theta,\Phi)= \mathbf{a}(\Theta,\Phi)+ \mathbf{n}(\Theta,\Phi)\,R_0$. Thus, the tangent plane at each point is spanned by $\bar{\mathbf{a}}_{,\Theta} $ and $\bar{\mathbf{a}}_{,\Phi}$. The deformation gradient reads
\begin{equation} \label{eq:Deformation gradient-StoS-Radial-Sphere}
	\mathbf{F}=\begin{bmatrix}
	n_1 &  a_{1,\Theta} +n_{1,\Theta} \,R & a_{1,\Phi} +n_{1,\Phi} \,R  \\
	n_2 &  a_{2,\Theta} +n_{2,\Theta} \,R & a_{2,\Phi} +n_{2,\Phi} \,R \\
	n_3 &  a_{3,\Theta} +n_{3,\Theta} \,R & a_{3,\Phi} +n_{3,\Phi} \,R \\
\end{bmatrix} \,.
\end{equation}
We know that the ambient space metric $\mathbf{g}$ is the unit tensor and that both $\mathbf{n}_{,\Theta}$ and $\mathbf{n}_{,\Phi}$ are orthogonal to $\mathbf{n}$. Hence $\mathbf{C}^\flat$ takes the following form
\begin{equation} \label{eq:Cauchy-Deformation-StoS-Radial-Sphere-0} 
	\mathbf{C}^\flat=\begin{bmatrix}
	\lVert \mathbf{n} \rVert^2_{\mathbf{g}} & \llangle \mathbf{n} , \mathbf{a}_{,\Theta} \rrangle_{\mathbf{g}}&  	\llangle \mathbf{n} , \mathbf{a}_{,\Phi} \rrangle_{\mathbf{g}} \\
	\llangle \mathbf{n} , \mathbf{a}_{,\Theta} \rrangle_{\mathbf{g}} &C _{\Theta \Theta}  
	& C _{\Theta \Phi} \\
	\llangle \mathbf{n} , \mathbf{a}_{,\Phi} \rrangle_{\mathbf{g}}  & C_{\Theta \Phi}  & C_{\Phi \Phi}   \\
\end{bmatrix} \,,
\end{equation}
where 
\begin{equation} \label{eq:Cauchy-Deformation-Components-StoS-Radial-Sphere}
\begin{split}
	&C _{\Theta \Theta} =\lVert \mathbf{a}_{,\Theta} \rVert^2_{\mathbf{g}}
	+2\, R \, \llangle \mathbf{a}_{,\Theta} , \mathbf{n}_{,\Theta} \rrangle_{\mathbf{g}}
	+R^2 \,\lVert \mathbf{n}_{,\Theta} \rVert^2_{\mathbf{g}} \,,\\[2mm]
	&C _{\Theta \Phi} =\llangle \mathbf{a}_{,\Theta} , \mathbf{a}_{,\Phi} \rrangle_{\mathbf{g}}
	+R \,\left[\llangle \mathbf{a}_{,\Theta} , \mathbf{n}_{,\Phi} \rrangle_{\mathbf{g}}
	+ \llangle \mathbf{n}_{,\Theta} , \mathbf{a}_{,\Phi} \rrangle_{\mathbf{g}}\right]
	+R^2 \,\llangle \mathbf{n}_{,\Theta} , \mathbf{n}_{,\Phi}\rrangle_{\mathbf{g}} \,,\\[2mm]
	&C _{\Phi \Phi} =\lVert \mathbf{a}_{,\Phi} \rVert^2_{\mathbf{g}}
	+ 2 \,R \, \llangle \mathbf{a}_{,\Phi} , \mathbf{n}_{,\Phi} \rrangle_{\mathbf{g}}
	+R^2 \,\lVert \mathbf{n}_{,\Phi} \rVert^2_{\mathbf{g}} \,.
\end{split}
\end{equation}

\subsubsection{At least one principal invariant is not constant} 

By imposing the condition \eqref{eq:CN=N & bn=n-StoS}$_1$, $\mathbf{C}^\flat$ takes the following form
\begin{equation} \label{eq:Cauchy-Deformation-StoS-Radial-Sphere-1}
\mathbf{C}^\flat=\begin{bmatrix}
	1 & 0 & 0  \\
	0 & C_{\Theta\Theta }& C _{\Theta \Phi} \\
	0 & C_{\Theta \Phi}  & C_{\Phi \Phi}   \\
\end{bmatrix} \,.
\end{equation}
Applying the universality constraint \eqref{eq:I and C-relation-StoS-Radial-Cylinder-2}, one finds that $I_{i,\Theta}=I_{i,\Phi}=0$ and hence
\begin{equation} 
	I_i=I_i(R)\,,\qquad i=1,2,3\,.
\end{equation}

Comparing \eqref{eq:Cauchy-Deformation-StoS-Radial-Sphere-1} with \eqref{eq:Cauchy-Deformation-StoS-Radial-Sphere-0}, one concludes that
\begin{equation} 
	\lVert \mathbf{n} \rVert_{\mathbf{g}}=1 \,,  \qquad
	\llangle \mathbf{n} , \mathbf{a}_{,\Theta} \rrangle_{\mathbf{g}} 
	= \llangle \mathbf{n} , \mathbf{a}_{,\Phi} \rrangle_{\mathbf{g}} =0\,.  
\end{equation}
This shows that $\mathbf{n}$ is a unit vector orthogonal to $\mathbf{a}_{,\Theta}$ and $\mathbf{a}_{,\Phi}$. Knowing that $\mathbf{n}$ is also orthogonal to $\mathbf{n}_{,\Theta}$ and $\mathbf{n}_{,\Phi}$, one concludes that $\mathbf{n}$ is orthogonal to $\bar{\mathbf{a}}_{,\Theta}$ and $\bar{\mathbf{a}}_{,\Phi}$, and hence is normal to the deformed surfaces. In addition, since $\mathbf{a}_{,\Theta}$, $\mathbf{a}_{,\Phi}$, $\mathbf{n}_{,\Theta}$ and $\mathbf{n}_{,\Phi}$ all lie in the same plane, $\mathbf{a}_{,\Theta}$ and $\mathbf{a}_{,\Phi}$ span the tangent plane at each point of a deformed surface, provided that they are linearly independent.

The third principal invariant of the right Cauchy--Green tensor reads
\begin{equation}  
	I_3\,(R)=\frac{\alpha_1 \,(\Theta,\Phi)}{R^4}+\frac{\alpha_2 \,(\Theta,\Phi)}{R^3}
	+\frac{\alpha_3 \,(\Theta,\Phi)}{R^2}+\frac{\alpha_4 \,(\Theta,\Phi)}{R}+\alpha_5 \,(\Theta,\Phi) \,,
\end{equation}
where
\begin{equation}  \label{eq:alpha_i-StoS-Radial-Sphere}
\begin{split}
	&\alpha_1=\frac{(\mathbf{a}_{,\Theta} \, \times \,\mathbf{a}_{,\Phi}) \cdot 
	(\mathbf{a}_{,\Theta} \, \times \,\mathbf{a}_{,\Phi})}{\sin ^2 \Theta}   \,,\\[2mm]
	&\alpha_2=\frac{ 2 \,(\mathbf{a}_{,\Theta} \, \times \,\mathbf{a}_{,\Phi}) \cdot 
	\left(\mathbf{a}_{,\Theta} \, \times \,\mathbf{n}_{,\Phi}
	+\mathbf{n}_{,\Theta} \, \times \,\mathbf{a}_{,\Phi}\right)}{\sin ^2 \Theta} \,, \\[2mm]
	&\alpha_3= \frac{\lVert \mathbf{a}_{,\Theta} \, \times \,\mathbf{n}_{,\Phi}
	+\mathbf{n}_{,\Theta} \, \times \,\mathbf{a}_{,\Phi} \rVert_{\mathbf{g}}^2 
	+2 \,(\mathbf{a}_{,\Theta} \, \times \,\mathbf{a}_{,\Phi}) \cdot 
	(\mathbf{n}_{,\Theta} \, \times \,\mathbf{n}_{,\Phi})}{\sin ^2 \Theta} \,,\\[2mm]
	&\alpha_4=\frac{2\, (\mathbf{n}_{,\Theta} \, \times \,\mathbf{n}_{,\Phi}) \cdot
	\left(\mathbf{n}_{,\Theta} \, \times \,\mathbf{a}_{,\Phi}
	+\mathbf{a}_{,\Theta} \, \times \,\mathbf{n}_{,\Phi} \right)}{\sin ^2 \Theta}   \,, \\[2mm]
	&\alpha_5=\frac{(\mathbf{n}_{,\Theta} \, \times \,\mathbf{n}_{,\Phi}) \cdot 
	(\mathbf{n}_{,\Theta} \, \times \,\mathbf{n}_{,\Phi})}{\sin ^2 \Theta}   \,.
\end{split}
\end{equation}
As $I_3$ depends only on $R$, \eqref{eq:alpha_i-StoS-Radial-Sphere} implies that $\alpha_i=c_i \, (i=1,2,3,4,5)$, where $c_i$ are constants. The Gaussian curvature of a deformed surface reads
\begin{equation}  
	 K = \frac{ \left( \mathbf{n}_{,\Theta} \times \mathbf{n}_{,\Phi} \right) \cdot \mathbf{n}}
	{\left(\mathbf{a}_{,\Theta} \times \mathbf{a}_{,\Phi} \right) \cdot \mathbf{n}}=\sqrt{\frac{c_5}{c_1}} \,, 
\end{equation}
which indicates that the Gaussian curvature of each deformed surface is constant. Moreover, the mean curvatures of the deformed surfaces are determined as
\begin{equation} \label{Mean curvature-StoS-Radial-Sphere}  
	H = -\frac{(\mathbf{a}_{,\Theta} \, \times \,\mathbf{a}_{,\Phi}) \cdot 
	\left(\mathbf{a}_{,\Theta} \, \times \,\mathbf{n}_{,\Phi}
	+\mathbf{n}_{,\Theta} \, \times \,\mathbf{a}_{,\Phi}\right)}{2\,(\mathbf{a}_{,\Theta} 
	\, \times \,\mathbf{a}_{,\Phi}) \cdot (\mathbf{a}_{,\Theta} \, \times \,\mathbf{a}_{,\Phi})}
	=-\dfrac{c_2}{4 \,c_1} \,.
 \end{equation}
This demonstrates that the Gaussian and mean curvatures of each deformed surface are constant. Thus, each deformed leaf can only be a plane, a cylinder, or a sphere. 

\paragraph{Deformed surfaces are planes.}
The most general parametrization of a plane in the current space in terms of the parameters $\Theta$ and $\Phi$ is given as
\begin{equation}  
	\mathbf{a} \,(\Theta,\Phi)=\mathbf{a}_0 +\mathbf{p}_0 \,\Theta+\mathbf{q}_0 \,\Phi \,,
\end{equation}
where $\mathbf{a}_0$, $\mathbf{p}_0$ and $\mathbf{q}_0$ are constant vectors, and $\mathbf{n}=\frac{\mathbf{p}_0 \times \mathbf{q}_0}{\lVert\mathbf{p}_0 \times \mathbf{q}_0 \rVert_{\mathbf{g}}}=\mathbf{n}_0$, where $\mathbf{n}_0$ is a constant vector. The constancy of $\mathbf{n}$ is consistent with the fact that, for fixed $\Theta$ and $\Phi$, the deformed fiber is orthogonal to all the deformed surfaces. Here, we assume that the parallel deformed fibers are aligned with the $x$-axis. It is clear that all other cases can be obtained from this one by a rigid body motion. Thus, we take $\mathbf{n}_0=(1,0,0)$, $\mathbf{p}_0=(0,p_1,p_2)$ and $\mathbf{q}_0=(0,q_1,q_2)$, where $p_1$, $p_2$, $q_1$ and $q_2$ are constants. From \eqref{eq:Deformation-StoS-Radial-Sphere-1}, one can express the deformation as
\begin{equation} 
	x=R+x_0\,,\qquad
	y=p_1 \,\Theta +q_1 \,\Phi +y_0\,,\qquad
	z=p_2 \,\Theta+q_2 \,\Phi +z_0\,,
\end{equation}
and consequently the deformation gradient reads
\begin{equation} 
	\mathbf{F}=\begin{bmatrix}
	1& 0 & 0 \\
	0& p_1& q_1 \\
	0& p_2 & q_2 \\
\end{bmatrix} \,.
\end{equation}
The metric tensor of the reference configuration in spherical coordinates is written as $\mathbf{G}=\operatorname{diag}(1,R^2,R^2 \,\sin^2 \Theta)$. Thus, the Finger deformation tensor reads
\begin{equation}  \label{eq:Finger def-StoS-Radial-Sphere-Plane}
	\mathbf{b}=\begin{bmatrix}
	1& 0 & 0 \\
	0& \dfrac{p_1^2}{R^2}+\dfrac{q_1^2}{R^2 \,\sin^2 \Theta} & \dfrac{p_1 \,p_2}{R^2}
	+\dfrac{q_1 \,q_2}{R^2 \,\sin^2 \Theta} \\[2mm]
	0&\dfrac{p_1 \,p_2}{R^2}+\dfrac{q_1 \,q_2}{R^2 \,\sin^2 \Theta} & \dfrac{p_2^2}{R^2}
	+\dfrac{q_2^2}{R^2 \,\sin^2 \Theta}\\
\end{bmatrix}  \,.
\end{equation}
The first principal invariant of \eqref{eq:Finger def-StoS-Radial-Sphere-Plane} is calculated as
\begin{equation}  \label{eq:First invar-StoS-Radial-Sphere-Plane}
	I_1=1+\frac{p_1^2+p_2^2}{R^2}+\frac{q_1^2+q_2^2}{R^2 \,\sin^2 \Theta} \,.
\end{equation}
We showed that $I_i \,,i=1,2,3$, must be functions of $R$ only. According to \eqref{eq:First invar-StoS-Radial-Sphere-Plane}, the condition $I_1=I_1(R)$ requires that $q_1=q_2=0$, which is inadmissible as it results in $\det \mathbf{F}=0$. Therefore, there is no universal deformation corresponding to this case.

\paragraph{Deformed surfaces are cylinders.}
In this case, the spherical leaves are deformed into cylindrical surfaces, with $\mathbf{n}$ orthogonal to each of the deformed surfaces. This implies that all the cylindrical surfaces are parallel. Without loss of generality, we may assume that their axes are parallel to the $z$-axis. As $\lVert \mathbf{n} \rVert_{\mathbf{g}}=1$, it can be parametrized as follows
\begin{equation}  
	\mathbf{n}=\cos\theta(\Theta,\Phi) \,\mathbf{e}_x + \sin\theta(\Theta,\Phi) \,\mathbf{e}_y \,,
\end{equation}
for some function $\theta=\theta(\Theta,\Phi)$. The deformation \eqref{eq:Deformation-StoS-Radial-Sphere-1} is then written as 
\begin{equation} 
\begin{dcases}
	x=a_1(\Theta,\Phi)+R \,\cos\theta(\Theta,\Phi)\,,\\
	y =a_2(\Theta,\Phi)+R \,\sin\theta(\Theta,\Phi)\,,\\
	z=a_3 (\Theta,\Phi)\,.
\end{dcases}
\end{equation}
Using calculations similar to those in the previous section (\eqref{eq:r-StoS-Radial-Cylinder-Cylinder}--\eqref{eq:r.a-StoS-Radial-Cylinder-Cylinder}), one can show that the surfaces defined by $\mathbf{a}$ are coaxial cylinders and 
\begin{equation}  \label{eq:Deformation-StoS-Radial-Sphere-Cylinder-2}
	r=R+a_0\,, \qquad \theta=\theta(\Theta,\Phi) \,, \qquad z=z(\Theta,\Phi)\,,
\end{equation}
where $(r,\theta,z)$ are the cylindrical coordinates in the current space and $a_0$ is a constant. The deformation gradient then reads
\begin{equation} 
	\mathbf{F}= \begin{bmatrix}
	1& 0 & 0 \\
	0& \theta_{,\Theta} & \theta_{,\Phi} \\
	0& z_{,\Theta} & z_{,\Phi} \\
\end{bmatrix}  \,.
\end{equation}
Thus, knowing that $\mathbf{g}=\operatorname{diag}(1,r^2,1)$, one obtains $\mathbf{C}^\flat$ as
\begin{equation} \label{eq:Cauchy deformation-StoS-Radial-Sphere-Cylinder}
	\mathbf{C}^\flat=\begin{bmatrix}
	1& 0 & 0 \\
	0& r^2 \,\theta_{,\Theta}^2+z_{,\Theta}^2& r^2 \,\theta_{,\Theta} \,\theta_{,\Phi}+z_{,\Theta} \, z_{,\Phi} \\
	0&r^2 \,\theta_{,\Theta} \,\theta_{,\Phi}+z_{,\Theta} \, z_{,\Phi} & r^2 \,\theta_{,\Phi}^2+z_{,\Phi}^2 \\
\end{bmatrix} \,.
\end{equation}
We use \eqref{eq:Cauchy deformation-StoS-Radial-Sphere-Cylinder} and \eqref{eq:Deformation-StoS-Radial-Sphere-Cylinder-2} to determine the first principal invariant of the right Cauchy--Green tensor, which reads
\begin{equation} 
\begin{aligned}
	I_1 &=1+\frac{(R+a_0)^2}{R^2} \,\theta_{,\Theta}^2+\frac{z_{,\Theta}^2}{R^2}
	+ \frac{(R+a_0)^2}{R^2 \,\sin^2 \Theta} \,\theta_{,\Phi}^2+\frac{z_{,\Phi}^2}{R^2 \,\sin^2 \Theta}\\[2mm]
	&=\left(1+\theta_{,\Theta}^2+ \frac{\theta_{,\Phi}^2}{\sin^2 \Theta}\right)
	+\frac{2 \,a_0}{R} \,\left(\theta_{,\Theta}^2+\frac{\theta_{,\Phi}^2}{\sin^2 \Theta}\right)
	+\frac{a_0^2}{R^2} \,\left(\theta_{,\Theta}^2+ \frac{\theta_{,\Phi}^2}{\sin^2 \Theta}
	+z_{,\Theta}^2+ \frac{z_{,\Phi}^2}{\sin^2 \Theta} \right) \,.
\end{aligned}
\end{equation}
For $I_1$ to depend only on $R$, it is necessary and sufficient that the coefficients of the powers $R^0$, $R^{-1}$ and $R^{-2}$ be constant. This implies that
\begin{equation} \label{eq:Constant parameters-StoS-Radial-Sphere-Cylinder-1}
	\theta_{,\Theta}^2+ \frac{\theta_{,\Phi}^2}{\sin^2 \Theta}=a_1 \,, \qquad z_{,\Theta}^2
	+ \frac{z_{,\Phi}^2}{\sin^2 \Theta}=a_2\,,
\end{equation}
where $a_1$ and $a_2$ are constants. We also determine $I_3$ as follows
\begin{equation} 
	I_3=\frac{\left(\theta_{,\Theta} \,z_{,\Phi}
	-\theta_{,\Phi} \,z_{,\Theta}\right)^2}{\sin^2 \Theta} \, \frac{(R+a_0)^2}{R^4} \,.
\end{equation}
Similarly, $I_3$ is a function of $R$ if and only if
\begin{equation} \label{eq:Constant parameters-StoS-Radial-Sphere-Cylinder-2}
	\frac{\left(\theta_{,\Theta} \,z_{,\Phi}-\theta_{,\Phi} \,z_{,\Theta}\right)^2}{\sin^2 \Theta}= \bar{a}_1 \,,
\end{equation}
where $\bar{a}_1$ is a constant. Multiplying \eqref{eq:Constant parameters-StoS-Radial-Sphere-Cylinder-1}$_1$ by \eqref{eq:Constant parameters-StoS-Radial-Sphere-Cylinder-1}$_2$ and subtracting \eqref{eq:Constant parameters-StoS-Radial-Sphere-Cylinder-2} from the result gives us
\begin{equation}
	\left(\theta_{,\Theta} \,z_{,\Theta}+\frac{\theta_{,\Phi} \,z_{,\Phi}}{\sin^2 \Theta} \right)^2
	=a_1 \,a_2-\bar{a}_1 \,,
\end{equation}
which implies that
\begin{equation} \label{eq:Constant parameters-StoS-Radial-Sphere-Cylinder-4}
	\theta_{,\Theta} \,z_{,\Theta}+\frac{\theta_{,\Phi} \,z_{,\Phi}}{\sin^2 \Theta} =a_3 \,,
\end{equation}
where $a_3$ is a constant. 

We now calculate $\mathbf{b}^\sharp$ as
\begin{equation}  \label{eq:Finger def-StoS-Radial-Sphere-Cylinder-1}
	\mathbf{b}^\sharp= \begin{bmatrix}
	1& 0 & 0 \\
	0& \dfrac{\theta_{,\Theta}^2}{R^2}+\dfrac{\theta_{,\Phi}^2}{R^2 \,\sin^2 \Theta} 
	& \dfrac{\theta_{,\Theta} \,z_{,\Theta}}{R^2}+\dfrac{\theta_{,\Phi} \,z_{,\Phi}}{R^2 \,\sin^2 \Theta} \\[2mm]
	0&\dfrac{\theta_{,\Theta} \,z_{,\Theta}}{R^2}+\dfrac{\theta_{,\Phi} \,z_{,\Phi}}{R^2 \,\sin^2 \Theta} 
	& \dfrac{z_{,\Theta}^2}{R^2}+\dfrac{z_{,\Phi}^2}{R^2 \,\sin^2 \Theta}\\
\end{bmatrix} \,.
\end{equation}
From \eqref{eq:Constant parameters-StoS-Radial-Sphere-Cylinder-1} and \eqref{eq:Constant parameters-StoS-Radial-Sphere-Cylinder-4} we have $\theta_{,\Phi}^2=a_1 \,\sin^2 \Theta-\theta_{,\Theta}^2 \sin^2 \Theta$, $z_{,\Phi}^2=a_2 \,\sin^2 \Theta-z_{,\Theta}^2 \sin^2 \Theta$, and $\theta_{,\Phi} \,z_{,\Phi}=a_3 \,\sin^2 \Theta-\theta_{,\Theta} \,z_{,\Theta} \,\sin^2 \Theta$. Upon Substituting of these relations into \eqref{eq:Finger def-StoS-Radial-Sphere-Cylinder-1}, the Finger deformation tensor is further simplified to read
\begin{equation}  
	\mathbf{b}^\sharp= \begin{bmatrix}
	1& 0 & 0 \\
	0& \dfrac{a_1}{R^2} &\dfrac{a_3}{R^2}  \\
	0&\dfrac{a_3}{R^2} &\dfrac{a_2}{R^2}\\
\end{bmatrix}  \,.
\end{equation}
Note that $\mathbf{G}$ is flat, and thus $
\boldsymbol{\mathscr{R}}(\mathbf{G})=\mathbf{0}$,
where $\boldsymbol{\mathscr{R}}$ is the Riemann curvature tensor associated with the metric $\mathbf{G}$. Hence, push-forward of $\boldsymbol{\mathscr{R}}$ to $\mathcal{S}$, i.e., $\varphi_*\boldsymbol{\mathscr{R}}(\mathbf{G})$ vanishes. Recall that $\varphi_*\boldsymbol{\mathscr{R}}(\mathbf{G})=\boldsymbol{\mathscr{R}}(\varphi_* \mathbf{G})$, and therefore $
\boldsymbol{\mathscr{R}}(\mathbf{c^\flat})=\mathbf{0}$, where $\mathbf{c}^\flat=\varphi_* \mathbf{G}$ or $\mathbf{c}=\mathbf{b}^{-1}$. In other words, the compatibility condition  requires the Riemann curvature tensor induced by the metric $\mathbf{c}$ to vanish. 
In components, $c_{ab}=F^{-A}{}_a \,F^{-B}{}_b \,G_{AB}$, and hence 
\begin{equation}  \label{eq:Tensor c-StoS-Radial-Sphere-Cylinder}
\begin{split}
	& c_{11}=1 \,, \qquad c_{12}=c_{21}=c_{13}=c_{31}=0\,, \qquad c_{22}
	=\frac{a_2}{a_1 \,a_2-a_3^2} \,R^2\,,\\
	&c_{23}=c_{32}=-\frac{a_3}{a_1 \,a_2-a_3^2} \,R^2\,, \qquad c_{33}=\frac{a_1}{a_1 \,a_2-a_3^2} \,R^2\,,  
\end{split}
\end{equation}
where $a_1 \,a_2-a_3^2>0$. The components of $\boldsymbol{\mathscr{R}}(\mathbf{c^\flat})$ are given as
\begin{equation}  \label{eq:Riemann curvature-StoS-Radial-Sphere-Cylinder}
	\mathscr{R}^a{}_{bcd}=\frac{\partial \hat{\gamma}^a{}_{db}}{\partial x^c}
	-\frac{\partial \hat{\gamma}^a{}_{cb}}{\partial x^d}
	+\hat{\gamma}^a{}_{ce} \,\hat{\gamma}^e{}_{db}-\hat{\gamma}^a{}_{de} \,\hat{\gamma}^e{}_{cb} \,,
\end{equation}
where $\{x^a\}$ denotes the cylindrical coordinate chart $(r,\theta,z)$ in the deformed configuration, and $\hat{\gamma}^a{}_{bc}$ are the components of the Levi–Civita connection associated with the metric $\mathbf{c^\flat}$ defined as
\begin{equation}  \label{eq:Connection-StoS-Radial-Sphere-Cylinder}
	2 \,c_{ab} \, \hat{\gamma}^a{}_{dc}=\frac{\partial c_{cb}}{\partial x^d}
	+\frac{\partial c_{db}}{\partial x^c}-\frac{\partial c_{dc}}{\partial x^b} \,.
\end{equation}
From \eqref{eq:Riemann curvature-StoS-Radial-Sphere-Cylinder}, \eqref{eq:Connection-StoS-Radial-Sphere-Cylinder} and \eqref{eq:Tensor c-StoS-Radial-Sphere-Cylinder}, one obtains
\begin{equation}  
	\mathscr{R}^3{}_{332}=-\mathscr{R}^3{}_{323}=\mathscr{R}^2{}_{223}
	=-\mathscr{R}^2{}_{232}=\frac{a_3}{a_1 \,a_2-a_3^2} \,,
\end{equation}
which vanish only if $a_3=0$. The other non-zero components of $\boldsymbol{\mathscr{R}}$ then read 
\begin{equation}  
	\mathscr{R}^3{}_{223}=-\mathscr{R}^3{}_{232}=\frac{1}{a_1} \,, \qquad
	\mathscr{R}^2{}_{332}=-\mathscr{R}^2{}_{323}=\frac{1}{a_2} \,.
\end{equation}
Therefore, the Riemann curvature associated with the metric $\mathbf{c}^\flat$ does not vanish. In conclusion, there is no universal deformation that maps inextensible spherically radial fibers to cylindrically radial fibers.

\paragraph{Deformed surfaces are spheres.} 
Let us assume that the concentric spherical surfaces in the reference configuration are deformed into spherical surfaces, with the deformed fibers being straight lines normal to these surfaces. It then follows that the deformed spherical surfaces are concentric, and the unit normal vector $\mathbf{n}$ can be written as
\begin{equation}  
	\mathbf{n}= \cos \phi(\Theta,\Phi) \,\sin \theta(\Theta,\Phi) \,\mathbf{e}_x
	+\sin \phi(\Theta,\Phi) \,\sin \theta(\Theta,\Phi) \,\mathbf{e}_y+\cos \theta(\Theta,\Phi) \,\mathbf{e}_z \,,
\end{equation}
where $\theta(\Theta,\Phi)$ and $\phi(\Theta,\Phi)$ are angular functions that determine the direction of $\mathbf{n}$. In fact, $(r,\theta,\phi)$ are spherical coordinates in the deformed configuration. The deformation \eqref{eq:Deformation-StoS-Radial-Sphere-1} is now expressed as
\begin{equation}  
\begin{dcases}
	x=a_1(\Theta,\Phi)+R \, \cos \phi(\Theta,\Phi) \,\sin \theta(\Theta,\Phi)\,,\\
	y =a_2(\Theta,\Phi)+R \,\sin \phi(\Theta,\Phi) \,\sin \theta(\Theta,\Phi)\,,\\
	z=a_3 (\Theta,\Phi)+R \,\cos \theta(\Theta,\Phi)\,.
\end{dcases}
\end{equation}
From $r^2=x^2+y^2+z^2$, we have
\begin{equation}  \label{eq:r-StoS-Radial-Sphere-Sphere-1}
	r^2=a_1^2(\Theta,\Phi)+a_2^2(\Theta,\Phi)+a_3^2(\Theta,\Phi)
	+2 \, \left[a_1(\Theta,\Phi) \,\cos \phi \,\sin \theta+a_2(\Theta,\Phi) \,\sin \phi \,\sin \theta+a_3(\Theta,\Phi) \,\cos\theta \right] \,R+R^2\,.
\end{equation}
Knowing that $r=r(R)$, \eqref{eq:r-StoS-Radial-Sphere-Sphere-1} gives us
\begin{equation}  \label{eq:r result-StoS-Radial-Sphere-Sphere-1}
\begin{split}
	&a_1^2(\Theta,\Phi)+a_2^2(\Theta,\Phi)+a_3^2(\Theta,\Phi)=c_1^2\,, \\[2mm]
	&a_1(\Theta,\Phi) \,\cos \phi(\Theta,\Phi) \,\sin \theta(\Theta,\Phi)
	+a_2(\Theta,\Phi) \,\sin \phi(\Theta,\Phi) \,\sin \theta(\Theta,\Phi)
	+a_3(\Theta,\Phi) \,\cos\theta(\Theta,\Phi)=c_2\,,
\end{split}
\end{equation}
where $c_1$ and $c_2$ are constants. Considering \eqref{eq:r result-StoS-Radial-Sphere-Sphere-1} along with $\llangle\mathbf{a}_{\Theta} , \mathbf{n} \rrangle_{\mathbf{g}}=\llangle \mathbf{a}_{\Phi} , \mathbf{n} \rrangle_{\mathbf{g}}=0$, one can show that
\begin{equation}  
	a_1=c_1 \,\cos \phi(\Theta,\Phi) \,\sin \theta(\Theta,\Phi) \,, \qquad 
	a_2=c_1 \,\sin \phi(\Theta,\Phi) \,\sin \theta(\Theta,\Phi) \,, \qquad a_3=c_1 \,\cos \theta(\Theta,\Phi) \,,
\end{equation}
and hence $r^2=(R+R_0)^2$, where $R_0=c_1$. Consequently, one can use spherical coordinates in both the reference and current configurations to express the deformation as
\begin{equation}  
	r=R+R_0\,, \qquad \theta=\theta(\Theta,\Phi) \,, \qquad \phi=\phi(\Theta,\Phi)\,.
\end{equation}
The deformation gradient reads
\begin{equation} 
	\mathbf{F}=\begin{bmatrix}
	1 & 0 & 0 \\
	0& \theta_{,\Theta} & \theta_{,\Phi} \\
	0& \phi_{,\Theta} & \phi_{,\Phi} \\
\end{bmatrix}  \,,
\end{equation}
and the Finger deformation tensor is calculated as
\begin{equation}  \label{eq:Finger def-StoS-Radial-Sphere-Sphere-1}
	\mathbf{b}^\sharp=\begin{bmatrix}
	1& 0 & 0 \\
	0& \dfrac{\theta_{,\Theta}^2}{R^2}+\dfrac{\theta_{,\Phi}^2}{R^2 \,\sin^2 \Theta} 
	& \dfrac{\theta_{,\Theta} \,\phi_{,\Theta}}{R^2}
	+\dfrac{\theta_{,\Phi} \,\phi_{,\Phi}}{R^2 \,\sin^2 \Theta} \\[2mm]
	0&\dfrac{\theta_{,\Theta} \,\phi_{,\Theta}}{R^2}+\dfrac{\theta_{,\Phi} \,\phi_{,\Phi}}{R^2 \,\sin^2 \Theta} 
	& \dfrac{\phi_{,\Theta}^2}{R^2}+\dfrac{\phi_{,\Phi}^2}{R^2 \,\sin^2 \Theta} \\
\end{bmatrix} \,.
\end{equation}

It is evident that $\mathbf{e}_r=\dfrac{\partial}{\partial r}$ is an eigenvector of $\mathbf{b}$ with eigenvalue $1$. Using the spectral decomposition, $\mathbf{b}^\sharp$ is represented as
\begin{equation}  \label{eq:Specteral decomp-b-StoS-Radial-Sphere-Sphere}
	\mathbf{b}^\sharp=  \mathbf{e}_r \otimes \mathbf{e}_r+ \Lambda_1\, \n \otimes \n 
	+ \Lambda_2\, \nn \otimes \nn \,,
\end{equation}
where $\Lambda_1$ and $\Lambda_2$ are the other eigenvalues of $\mathbf{b}^\sharp$ corresponding to the orthonormal eigenvectors $\n$ and $\nn$, respectively. At each point on a deformed spherical surface, $\{\n,\nn\}$ forms an orthonormal basis for the tangent space of the sphere. Thus, $\n$ and $\nn$ can be expressed as 
\begin{equation}  
	\n=n_1^\theta (r,\theta,\phi) \,\mathbf{e}_\theta+n_1^\phi (r,\theta,\phi) \,\mathbf{e}_\phi\,, \qquad 	
	\nn=n_2^\theta (r,\theta,\phi) \,\mathbf{e}_\theta+n_2^\phi (r,\theta,\phi) \,\mathbf{e}_\phi\,.
\end{equation}
With $\mathbf{g}=\operatorname{diag}(1,r^2,r^2\sin^2\theta)$, the orthonormality conditions $(\n \cdot \nn)_{\mathbf{g}}=g_{ij} \,n_1^i \,n_2^j=0$, $(\n \cdot \n)_{\mathbf{g}}=g_{ij} \,n_1^i \,n_1^j=1$, and $(\nn \cdot \nn)_{\mathbf{g}}=g_{ij} \,n_2^i \,n_2^j=1$ give us
\begin{equation}  \label{eq:n1,n2-Orthonormal-StoS-Radial-Sphere-Sphere}
	(n_1^\theta)^2+(n_1^\phi)^2 \sin^2 \theta=\frac{1}{r^2}\,,\qquad 
	(n_2^\theta)^2+(n_2^\phi)^2 \sin^2 \theta=\frac{1}{r^2}\,, \qquad 
	n_1^\theta \,n_2^\theta +n_1^\phi \,n_2^\phi \sin^2 \theta=0 \,.
\end{equation}
The universality constraint \eqref{eq:Universality-Constraints-Straight to straight-1} implies that $\operatorname{div}\mathbf{b}^\sharp$ is parallel to $\mathbf{e}_r$. Upon imposing this constraint on \eqref{eq:Specteral decomp-b-StoS-Radial-Sphere-Sphere} and performing some algebraic manipulations, one can show that if $\Lambda_1 \ne \Lambda_2$, then $\operatorname{div} \n=0$ and $\nabla_\n \n \cdot \nn=0$ \citep{Yavari2025Fibers}. Since $\nabla_\n \n \cdot \n=0$, it follows that $\nabla_\n \n$ and $\mathbf{e}_r$ are parallel \citep{Yavari2025Fibers}. A similar calculation for $\mathbf{c}^\sharp$, together with the constraint \eqref{eq:Universality-Constraints-Straight to straight-2}, shows that $\operatorname{div}\nn=0$ and $\nabla_\nn\nn$ is parallel to $\mathbf{e}_r$ \citep{Yavari2025Fibers}.In components, $\operatorname{div} \n=0$ is written as $\frac{\partial n_1^a }{\partial x^a} +\gamma^a{}_{ab} \,n_1^b=0$, where $\{x^a\}$ is the spherical coordinate chart $(r,\theta,\phi)$, and $\gamma^a{}_{bc}$ are the components of the Levi–Civita connection associated with the ambient space metric $\mathbf{g}$. Thus,
\begin{equation}  \label{eq:div n1=0-StoS-Radial-Sphere-Sphere}
	\frac{\partial n_1^\theta}{\partial \theta}+\frac{\partial n_1^\phi}{\partial \phi}+n^\theta_1 \,\cot \theta=0\,,
\end{equation}
where we have used the following non-zero components of $\gamma^a{}_{bc}$:
\begin{equation}  
\begin{split}
	&\gamma^r{}_{\theta \theta}=-r\,, \qquad \qquad \qquad  \gamma^r{}_{\phi \phi}
	=-r \,\sin^2 \theta\,, \qquad \gamma^\theta{}_{r \theta}=\gamma^\theta{}_{\theta r}=\frac{1}{r} \,, \\
	&\gamma^\theta{}_{\phi \phi}=-\sin \theta \,\cos \theta\,, \qquad \gamma^\phi{}_{r \phi}
	=\gamma^\phi{}_{\phi r}=\frac{1}{r}\,, \qquad \gamma^\phi{}_{\theta \phi}
	=\gamma^\phi{}_{\phi \theta}=\cot \theta\,.
\end{split}
\end{equation}
Furthermore, since $\nabla_\n \n$ and $\mathbf{e}_r$ are parallel, it follows that $\nabla_\n \n \cdot \mathbf{e}_\theta=\nabla_\n \n \cdot \mathbf{e}_\phi=0$, which yields the following equations (note that $\nabla_\n \n=\frac{\partial n_1^a}{\partial x^b} \,n_1^b+\gamma^a{}_{bc} \,n_1^b \,n_1^c$)
\begin{equation}  \label{eq:n1 parallel to e_r-Relations-StoS-Radial-Sphere-Sphere}
	\frac{\partial n_1^\theta}{\partial \theta} \,n_1^\theta+\frac{\partial n_1^\theta}{\partial \phi} \,n_1^\phi
	-(n_1^\phi)^2 \,\sin\theta \,\cos \theta=0 \,, \qquad
	\frac{\partial n_1^\phi}{\partial \theta} \,n_1^\theta+\frac{\partial n_1^\phi}{\partial \phi} \,n_1^\phi
	+2 \,n_1^\theta \,n_1^\phi \,\cot \theta=0 \,.
\end{equation}
Let us also differentiate \eqref{eq:n1,n2-Orthonormal-StoS-Radial-Sphere-Sphere}$_1$ with respect to $\theta$ and $\phi$ to obtain the following relations:
\begin{equation}  \label{eq:Norm n1-Differentiate-StoS-Radial-Sphere-Sphere}
	\frac{\partial n_1^\theta}{\partial \theta} \,n_1^\theta 
	+\frac{\partial n_1^\phi}{\partial \theta} \,n_1^\phi \sin^2 \theta+(n_1^\phi)^2 \,\sin \theta \cos \theta
	=0\,,\qquad
	\frac{\partial n_1^\theta}{\partial \phi} \,n_1^\theta 
	+\frac{\partial n_1^\phi}{\partial \phi} \,n_1^\phi \sin^2 \theta=0\,.
\end{equation}
We seek a non-zero vector $\n$, satisfying \eqref{eq:n1,n2-Orthonormal-StoS-Radial-Sphere-Sphere}$_1$, \eqref{eq:div n1=0-StoS-Radial-Sphere-Sphere}, \eqref{eq:n1 parallel to e_r-Relations-StoS-Radial-Sphere-Sphere} and \eqref{eq:Norm n1-Differentiate-StoS-Radial-Sphere-Sphere}. If $n^\theta_1=0$, then \eqref{eq:n1 parallel to e_r-Relations-StoS-Radial-Sphere-Sphere}$_1$ implies that $n_1^\phi =0$ which is not acceptable. Conversely, if $n_1^\phi =0$, then \eqref{eq:n1 parallel to e_r-Relations-StoS-Radial-Sphere-Sphere}$_2$ and \eqref{eq:div n1=0-StoS-Radial-Sphere-Sphere} imply that $n^\theta_1=0$. Therefore, it is assumed that $n_1^\theta \ne 0$ and $n_1^\phi \ne 0$. 

By expressing $n^\theta_{1,\theta}$ and $n^\phi_{1,\phi}$ in terms of $n^\theta_{1,\phi}$ using \eqref{eq:n1 parallel to e_r-Relations-StoS-Radial-Sphere-Sphere}$_1$ and \eqref{eq:Norm n1-Differentiate-StoS-Radial-Sphere-Sphere}$_2$, respectively, and substituting the resulting expressions into \eqref{eq:div n1=0-StoS-Radial-Sphere-Sphere}, one obtains $n^\theta_{1,\phi}=n^\phi_1 \,\sin \theta \cos \theta$. Substituting this into \eqref{eq:n1 parallel to e_r-Relations-StoS-Radial-Sphere-Sphere}$_1$, we have $n^\theta_{1,\theta}=0$. Consequently, $n^\theta_1=f(r,\phi)$, where $f$ is a function of $r$ and $\phi$. Using this in \eqref{eq:Norm n1-Differentiate-StoS-Radial-Sphere-Sphere}$_1$, one obtains $n^\phi_{1,\theta}+n_1^\phi \,\cot \theta= 0$, which admits a solution of the form $n^\phi_1=\frac{h(r,\phi)}{\sin \theta}$, 
where $h$ is a function of $r$ and $\phi$. Thus, \eqref{eq:div n1=0-StoS-Radial-Sphere-Sphere} is simplified to read
\begin{equation}  \label{eq:div n1=0-StoS-Radial-Sphere-Sphere-2}
	\frac{\partial h(r,\phi)}{\partial \phi}+f(r,\phi) \,\cos \theta=0\,.
\end{equation}
When $f\ne 0$, \eqref{eq:div n1=0-StoS-Radial-Sphere-Sphere-2} has no solution because $f$ and $h$ are independent of $\theta$. This means that there is no zero-divergence unit vector field $\n$ tangent to a sphere for which $\nabla_\n \n$ is parallel to $\mathbf{e}_r$. A similar approach yields the same result for $\nn$. In conclusion, the case $\Lambda_1 \ne \Lambda_2$ admits no solution, and hence we examine the only remaining case, $\Lambda_1=\Lambda_2$.

Consider \eqref{eq:Finger def-StoS-Radial-Sphere-Sphere-1}. The other two eigenvalues of $\mathbf{b}$ are equal ($\Lambda_1=\Lambda_2$) if and only if the angular mapping $(\Theta,\Phi)\mapsto(\theta,\phi)$ is conformal with respect to the spherical metrics. This requires that the gradients of $\theta$ and $\phi$ be orthogonal with respect to the reference spherical metric and that their squared norms, after accounting for the metric coefficient $\sin^2\theta$ in the current configuration, be equal. Explicitly, these conditions read
\begin{equation}  
	\frac{\theta_{,\Theta} \,\phi_{,\Theta}}{R^2}+\frac{\theta_{,\Phi} \,\phi_{,\Phi}}{R^2 \,\sin^2 \Theta}
	=0 \,, \qquad
	\frac{\theta_{,\Theta}^2}{R^2}+\frac{\theta_{,\Phi}^2}{R^2 \,\sin^2 \Theta} 
	=\left( \frac{\phi_{,\Theta}^2}{R^2}+\frac{\phi_{,\Phi}^2}{R^2 \,\sin^2 \Theta} \right) \,\sin^2 \theta \,.
\end{equation}
Thus, $\mathbf{b}^\sharp$ is written as
\begin{equation}  
	\mathbf{b}^\sharp= \begin{bmatrix}
	1& 0 & 0 \\
	0& \dfrac{\theta_{,\Theta}^2}{R^2}+\dfrac{\theta_{,\Phi}^2}{R^2 \,\sin^2 \Theta} & 0 \\
	0& 0 & \dfrac{\theta_{,\Theta}^2}{R^2 \,\sin^2 \theta}
	+\dfrac{\theta_{,\Phi}^2}{R^2 \,\sin^2 \Theta \,\sin^2 \theta} \\
\end{bmatrix} \,.
\end{equation}
The first principal invariant of $\mathbf{b}$ reads
\begin{equation} 
	I_1 =1+ 2 \, \left(\theta_{,\Theta}^2 +\frac{\theta_{,\Phi}^2}{\sin^2 \Theta} \right) 
	\,\frac{(R+R_0)^2}{R^2} \,.
\end{equation}
Thus, $I_1$ depends only on $R$ if
\begin{equation}  
	\theta_{,\Theta}^2 +\frac{\theta_{,\Phi}^2}{\sin^2 \Theta}=a_1 \,,
\end{equation}
where $a_1$ is a constant. As a result, $\mathbf{b}^\sharp=\operatorname{diag}\left(1,\frac{a_1}{R^2}, \frac{a_1}{R^2 \,\sin^2 \theta}\right)$ and $\mathbf{c}^\flat=\operatorname{diag}(1,\bar{a}_1 \,R^2, \bar{a}_1 \,R^2 \,\sin^2 \theta)$, where $\bar{a}_1=\frac{1}{a_1}$. We regard $\mathbf{c}^\flat$ as a metric tensor and calculate the non-zero components of its Riemann curvature tensor $\boldsymbol{\mathscr{R}} (\mathbf{c})$ as follows
\begin{equation} 
	\mathscr{R}^3{}_{332}=-\mathscr{R}^3{}_{323}=(\bar{a}_1-1) \,\sin^2 \theta \,, \qquad
	\mathscr{R}^3{}_{223}=-\mathscr{R}^3{}_{232}= \bar{a}_1-1\,.
\end{equation}
Therefore, $\boldsymbol{\mathscr{R}}(\mathbf{c})$ vanishes if and only if $\bar{a}_1=a_1=1$. The Finger deformation tensor is written as $\mathbf{b}^\sharp=\operatorname{diag} \left(1,\frac{1}{R^2}, \frac{1}{R^2 \,\sin^2 \theta}\right)$. Now, consider the angular mapping $\psi : (\Theta,\Phi) \to (\theta,\phi)$, which is one-to-one and orientation-preserving. This mapping can be regarded as $\psi : (\mathcal{M},\bar{\mathbf{G}}) \to (\mathcal{N},\bar{\mathbf{g}})$ where $\mathcal{M}$ and $\mathcal{N}$ denote the unit spheres $\mathbb{S}^2$ in the reference and current configurations, respectively, equipped with the metrics $\bar{\mathbf{G}}=\operatorname{diag}(1,\sin^2 \Theta)$ and $\bar{\mathbf{g}}=\operatorname{diag}(1,\sin^2 \theta)$. Using these results, one can show that $\psi_{*}{\bar{\mathbf{G}}}=\bar{\mathbf{g}}$, or equivalently $\psi^{*}{\bar{\mathbf{g}}}=\bar{\mathbf{G}}$, and hence $\psi$ is an isometry between the two Riemannian manifolds $\mathcal{M}$ and $\mathcal{N}$. This implies that the angular coordinates $(\theta,\phi)$ and $(\Theta,\Phi)$ are related through a rigid body rotation of the unit sphere. Since $\theta$ and $\phi$ are independent of $R$, every deformed spherical surface has the same angular transformation. 
In conclusion, excluding rigid body motions, we define the \textit{Family $P_1$ universal deformations} by
\begin{equation} 
\begin{dcases}
	r=R+R_0\,, \\
	\theta=\Theta \,, \\
	\phi=\Phi \,,
\end{dcases}
\end{equation}
which describes a radial deformation of a spherical shell. This deformation is also completely different from the classical families, as it is not a subset of any of the known families of universal deformations of incompressible isotropic solids.

\subsubsection{All principal invariants are constant}

We consider \eqref{eq:Cauchy-Deformation-Components-StoS-Radial-Sphere} to obtain the first principal invariant of the right Cauchy--Green tensor as follows
\begin{equation} 
	I_1=\frac{1}{R^2} \,\left(\lVert \mathbf{a}_{,\Theta} \rVert^2_{\mathbf{g}} 
	+\frac{\lVert \mathbf{a}_{,\Phi} \rVert^2_{\mathbf{g}}}{\sin^2 \Theta}\right)
	+\frac{2}{R}\,\left[\, \llangle \mathbf{a}_{,\Theta} , \mathbf{n}_{,\Theta}\rrangle_{\mathbf{g}}
	+\frac{\llangle \mathbf{a}_{,\Phi} , \mathbf{n}_{,\Phi}\rrangle_{\mathbf{g}}}{\sin^2 \Theta} \right]
	+1+\lVert \mathbf{n}_{,\Theta} \rVert^2_{\mathbf{g}}
	+\frac{\lVert \mathbf{n}_{,\Phi} \rVert^2_{\mathbf{g}}}{\sin^2 \Theta} \,.
\end{equation}
$I_1$ is constant if and only if
\begin{equation}  \label{eq:First Invar-Constant-StoS-Radial-Sphere-Constant Invar}
	\mathbf{a}_{,\Theta}=\mathbf{a}_{,\Phi}=0 \,, \qquad
	\lVert \mathbf{n}_{,\Theta} \rVert^2_{\mathbf{g}}
	+\frac{\lVert \mathbf{n}_{,\Phi} \rVert^2_{\mathbf{g}}}{\sin^2 \Theta}=c_1 \,,
\end{equation}
where $c_1$ is a constant. Consider the spherical surface $R=R_0$, where $R_0$ is a constant, in the reference configuration. After deformation, the corresponding deformed surface is defined by the vector $\bar{\mathbf{a}} (\Theta,\Phi)$ in the current space as follows
\begin{equation}  
	\bar{a}(\Theta,\Phi)=R_0 \,\mathbf{n}(\Theta,\Phi) \,.
\end{equation}
Thus, $\bar{\mathbf{a}}_{,\Theta}=R_0 \,\mathbf{n}_{,\Theta}$ and $\bar{\mathbf{a}}_{,\Phi}=R_0 \,\mathbf{n}_{,\Phi}$. This implies that the tangent plane to a deformed surface at each point is spanned by $\mathbf{n}_{,\Theta}$ and $\mathbf{n}_{,\Phi}$. Since $\llangle \mathbf{n} , \mathbf{n}_{,\Theta}\rrangle_{\mathbf{g}}=\llangle \mathbf{n} , \mathbf{n}_{,\Phi}\rrangle_{\mathbf{g}}=0$, it follows that $\mathbf{n}$ is normal to each deformed surface at each point.
The Gaussian curvature and mean curvature of the surface are then calculated as
\begin{align} 
	& K = \frac{ \left( \mathbf{n}_{,\Theta} \times \mathbf{n}_{,\Phi} \right) \cdot \mathbf{n}}
	{\left(\bar{\mathbf{a}}_{,\Theta} \times \bar{\mathbf{a}}_{,\Phi} \right) \cdot \mathbf{n}}=\frac{1}{R_0^2} 
	\,, \\[6pt] 
	&H = -\frac{(\bar{\mathbf{a}}_{,\Theta} \, \times \,\bar{\mathbf{a}}_{,\Phi}) \cdot 
	\left(\bar{\mathbf{a}}_{,\Theta} \, \times \,\mathbf{n}_{,\Phi}
	+\mathbf{n}_{,\Theta} \, \times \,\bar{\mathbf{a}}_{,\Phi}\right)}{2\,(\bar{\mathbf{a}}_{,\Theta} 
	\, \times \,\bar{\mathbf{a}}_{,\Phi}) \cdot (\bar{\mathbf{a}}_{,\Theta} \, 
	\times \,\bar{\mathbf{a}}_{,\Phi})}=-\frac{1}{R_0} \,,
\end{align}
which implies that the deformed surface is necessarily a sphere of radius $R_0$. That is, a spherical surface in the undeformed body is deformed into a sphere with the same radius. Thus, using spherical coordinates $(r,\theta,\phi)$ in the ambient space, we have $r=R$.

We showed that when the deformed surfaces are spheres, $\Lambda_1$ and $\Lambda_2$ must be equal (note that $1$, $\Lambda_1$ and $\Lambda_2$ are eigenvalues of the right Cauchy--Green tensor). In view of \eqref{eq:Cauchy-Deformation-Components-StoS-Radial-Sphere} and \eqref{eq:First Invar-Constant-StoS-Radial-Sphere-Constant Invar}, this implies that
\begin{equation} 
	\lVert \mathbf{n}_{,\Theta} \rVert^2_{\mathbf{g}}
	=\frac{\lVert \mathbf{n}_{,\Phi} \rVert^2_{\mathbf{g}}}{\sin^2 \Theta}=C_1 \,, \qquad
	\llangle\mathbf{n}_{,\Theta} , \mathbf{n}_{,\Phi} \rrangle_{\mathbf{g}}=0\,,
\end{equation}
where $C_1$ is a constant. As a consequence, $\mathbf{C}^\flat=\operatorname{diag}(1,C_1 \,R^2,C_1 \,R^2 \,\sin^2 \Theta)$. It can be shown that the Riemann curvature tensor associated with $\mathbf{C}^\flat$, $\boldsymbol{\mathscr{R}} (\mathbf{C}^\flat)$, vanishes if and only if $C_1=1$. Hence, $\mathbf{C}^\flat=\operatorname{diag}(1,R^2,R^2 \,\sin^2 \Theta)$ and the deformation is written as $(r,\theta,\phi)=(R,\Theta,\Phi)$, which is the identity map. Therefore, apart from rigid body motions, there is no universal deformation that maps spherically radial fibers into straight lines for which all principal invariants of the right Cauchy--Green tensor are constant.

\begin{prop}
For a compressible isotropic Cauchy elastic solid reinforced by a single family of spherically radial inextensible straight fibers, if the fibers remain straight after deformation, then the only universal deformations are those of Family $P_1$, given by
\begin{equation}
\begin{dcases}
	r=R+R_0\,,\\
	\theta=\Theta\,,\\
	\phi=\Phi\,,
\end{dcases}
\end{equation}
where $R_0$ is constant.
\end{prop}

As shown by \citet{Yavari2025Fibers}, when the fibers remain straight after deformation, the universality constraints for compressible isotropic hyperelastic solids coincide with those given by \eqref{eq:Universality-Constraints-Straight to straight-1}--\eqref{eq:Universality-Constraints-Straight to straight-5}. Thus, the universal deformations obtained here for compressible Cauchy elastic solids are also universal for compressible hyperelastic solids.

\section{Straight Fibers Deformed into Planar Curves} \label{Sec:Straight fibers to Planar curves}

In this section, we study universal deformations that map straight fibers to curves with non-vanishing curvature under the assumption that the binormal vector of the deformed fibers in the Frenet frame remains constant, i.e.,
\begin{equation}  
	\frac{d \mathbf{b}(s)}{d s}= \nabla_{\mathbf{n}} \, \mathbf{b}(s)=0 \,,
\end{equation}
where $\mathbf{b}(s)=\frac{\mathbf{n}(s) \times \nabla_{\mathbf{n}(s)} \, \mathbf{n}(s)}{\lVert \nabla_{\mathbf{n}(s)}\mathbf{n}(s) \rVert_{\mathbf{g}}} $ is the binormal vector of the fiber in the deformed configuration and $\mathbf{n} (s)$ is the tangent vector to the deformed fiber. In addition, we assume that $\mathbf{b}(s)$ is a constant vector for all deformed fibers, i.e., $\mathbf{b}(x)=\operatorname{const}$.
In fact, we look for universal deformations that map straight fibers to planar curves of non-vanishing curvature lying in parallel planes.

Let us use \eqref{eq:Balance of linear momentum-Cauchy stress} and \eqref{eq:Cauchy stress-Fiber} to write the balance of linear momentum as follows
\begin{equation} \label{eq:Equilibrium-StoP}
	\langle d\,T,\mathbf{n} \rangle\,\mathbf{n}
	+T\, \nabla_{\mathbf{n}} \mathbf{n} 
	+T\,(\operatorname{div}\mathbf{n})\,\mathbf{n}
	+\operatorname{div} \bar{\boldsymbol{\sigma}}
	=\mathbf{0}\,,
\end{equation}  
or equivalently
\begin{equation} 
	\operatorname{div} \bar{\boldsymbol{\sigma}}=-\left[\langle d\,T,\mathbf{n} \rangle	
	+T\,(\operatorname{div}\mathbf{n}) \right] \,\mathbf{n}-T\, \nabla_{\mathbf{n}} \mathbf{n}\,. 
\end{equation}  
The orthogonality of $\mathbf{b}(s)$ to both $\mathbf{n}$ and $\nabla_{\mathbf{n}} \mathbf{n}$ implies that $\operatorname{div} \bar{\boldsymbol{\sigma}} \cdot \mathbf{b}(s)=0$. Considering \eqref{eq:div sigma-Fibers-to Straight lines}, one concludes that $\operatorname{div} \mathbf{b}^\sharp$, $\operatorname{div} \mathbf{c}^\sharp$, $\nabla I_i$, $\mathbf{b} \cdot \nabla I_{i}$ and $\mathbf{c} \cdot \nabla I_{i}$ lie in the plane spanned by $\mathbf{n}$ and $\nabla_{\mathbf{n}} \mathbf{n}$. This gives us the following universality constraints when at least one principal invariant is not constant \citep{Yavari2025Fibers}:
\begin{empheq}[left={\empheqlbrace }]{align} 
	&\operatorname{div} \mathbf{b}^\sharp=\beta_1 \, \mathbf{n} 
	+\beta_2 \, \nabla_{\mathbf{n}} \mathbf{n} \,,  \label{eq:Universality-Constraints-StoP-G-1} \\
	&\operatorname{div} \mathbf{c}^\sharp=\gamma_1\, \mathbf{n}
	+\gamma_2\, \nabla_{\mathbf{n}} \mathbf{n} \,, \label{eq:Universality-Constraints-StoP-G-2} \\ 
	&\nabla I_{i}= \lambda_{i} \,\mathbf{n}+ \kappa_{i} \,\nabla_{\mathbf{n}} \mathbf{n} \,, \quad\qquad 	
	i=1,2,3,\label{eq:Universality-Constraints-StoP-G-3}\\ 
	&\mathbf{b} \cdot \nabla I_{i}= \xi_{i} \,\mathbf{n}+\nu_{i} \,\nabla_{\mathbf{n}} \mathbf{n}\,, \qquad 
	i=1,2,3, \label{eq:Universality-Constraints-StoP-G-4}\\ 
	&\mathbf{c} \cdot \nabla I_{i}= \eta_{i} \,\mathbf{n}+\chi_{i} \,\nabla_{\mathbf{n}} \mathbf{n} \,, 
	\qquad i=1,2,3, \label{eq:Universality-Constraints-StoP-G-5}
\end{empheq}
where $\beta_1 $, $\beta_2$, $\gamma_1$, $\gamma_2$, $\lambda_{i}$, $\kappa_{i} $, $\xi_{i}$, $\nu_{i}$, $\eta_{i} $ and $\chi_{i} $ are scalar functions. 

This section is organized as follows. We first assume that at least one of the principal invariants of the right Cauchy--Green strain tensor is not constant. Since the deformed fibers lie in a family of parallel planes, $\mathbf{n}$ and $\nabla_{\mathbf{n}} \mathbf{n}$ of a deformed fiber are coplanar. Combining this with \eqref{eq:Universality-Constraints-StoP-G-3}, one concludes that $\nabla I_i, \, i=1,2,3$, are not linearly independent, or equivalently, the three principal invariants are not functionally independent. This leads to two distinct cases: (i) two principal invariants are functionally independent, and (ii) the gradients of the principal invariants are mutually parallel. We study the first case in \S\ref{sec:Plannar curves-Fibers parallel to X} and \S\ref{sec:Plannar curves-Cylindrically radial fibers}, considering undeformed fibers that are straight lines parallel to the $X$-axis and straight cylindrically radial lines, respectively. The second case is investigated in \S\ref{sec:Plannar curves-One independent I} for both fiber distributions. Finally, in \S\ref{sec:Plannar curves-Constant Invariants}, we investigate the possible universal deformations for which all principal invariants are constant.

\subsection{Fibers parallel to the $X$-axis in the reference configuration}
\label{sec:Plannar curves-Fibers parallel to X}

Let us introduce Cartesian coordinate systems $\{X,Y,Z\}$ and $\{x,y,z\}$ for the reference and deformed configurations, respectively. Thus, the corresponding metrics $\mathbf{G}$ and $\mathbf{g}$ are both identity tensors. It is assumed that the family of inextensible fibers are straight lines parallel to the $X$-axis, i.e., $  
\mathbf{N}(X)=\frac{\partial{}}{\partial{X}}$, 
where $\mathbf{N}(X)$ is the unit tangent vector to the fibers in the undeformed body. Without loss of generality, we further assume that the deformed fibers lie in planes parallel to the $xy$-plane. Thus, the $z$-component of the fiber direction vector $\mathbf{n} (x)$ in the current configuration vanishes. It then follows from $\mathbf{n}=\mathbf{F} \mathbf{N}$ that $\frac{\partial{z}}{\partial{X}}=0$, and hence $z=z\,(Y,Z)$. We know that $\mathbf{n}$ is a unit vector parametrized by $X$. This implies that $\mathbf{n}_{,X}=\nabla_{\mathbf{n}} \mathbf{n}$, and hence the universality constraints \eqref{eq:Universality-Constraints-StoP-G-1}--\eqref{eq:Universality-Constraints-StoP-G-5} become
\begin{empheq}[left={\empheqlbrace }]{align} 
	&\operatorname{div} \mathbf{b}^\sharp=\beta_1 \, \mathbf{n} +\beta_2 \, \mathbf{n}_{,X} \,,  	
	\label{eq:Universality-Constraints-StoP-1} \\
	&\operatorname{div} \mathbf{c}^\sharp=\gamma_1\, \mathbf{n}+\gamma_2\, \mathbf{n}_{,X} \,, 
	\label{eq:Universality-Constraints-StoP-2} \\ 
	&\nabla I_{i}= \lambda_{i} \,\mathbf{n}+ \kappa_{i} \,\mathbf{n}_{,X} \,, \quad\qquad i=1,2,3\,,
	\label{eq:Universality-Constraints-StoP-3}\\ 
	&\mathbf{b} \cdot \nabla I_{i}= \xi_{i} \,\mathbf{n}+\nu_{i} \,\mathbf{n}_{,X}\,, \qquad i=1,2,3\,, 
	\label{eq:Universality-Constraints-StoP-4}\\ 
	&\mathbf{c} \cdot \nabla I_{i}= \eta_{i} \,\mathbf{n}+\chi_{i} \,\mathbf{n}_{,X} \,, \qquad i=1,2,3\,. 
	\label{eq:Universality-Constraints-StoP-5}
\end{empheq}
Since $\mathbf{n}$ is assumed to lie in a plane parallel to the $xy$-plane, the normal vector of a deformed fiber $\nabla_{\mathbf{n}}\,\mathbf{n}=\mathbf{n}_{,X}$ also remains in those planes. Therefore, \eqref{eq:Universality-Constraints-StoP-3}--\eqref{eq:Universality-Constraints-StoP-5} imply that  $\operatorname{div} \mathbf{b}^\sharp$, $\operatorname{div} \mathbf{c}^\sharp$, $\nabla I_i$, $\mathbf{b} \cdot \nabla I_{i}$ and $\mathbf{c} \cdot \nabla I_{i}$ lie in $z=\operatorname{constant}$ planes. Let us assume that two principal invariants of the right Cauchy--Green strain tensor are functionally independent. The constraint \eqref{eq:Universality-Constraints-StoP-4} then implies that $\mathbf{b}=\mathbf{F}\, \mathbf{F}^{\mathsf{T}}$ takes a block-diagonal form in the coordinate basis of the current space $\{\partial_x,\partial_y,\partial_z \}$:
\begin{equation} \label{eq:Finger def-General form-StoP}
	\mathbf{b}= \begin{bmatrix}
	b_{xx} & b_{xy} & 0\\
	b_{yx}  & b_{yy} & 0 \\
	0 & 0 & b_{zz}   \\
\end{bmatrix}  \,.
\end{equation}

Now consider the planes in the undeformed body that are normal to the tangent vectors of the fibers, i.e., the $X=\operatorname{constant}$ planes. These planes define a two-dimensional foliation of the undeformed configuration. Under the deformation, this foliation is mapped to a family of non-overlapping surfaces, which form a smooth two-dimensional foliation of the deformed configuration and fill the entire deformed body. The deformation maps each $X=\operatorname{constant}$ plane to a surface whose position vector $\mathbf{r}$ is parametrized by $\left(Y,Z\right)$ as follows
\begin{equation}  
	\mathbf{r}(Y,Z)=\left(x(Y,Z),y(Y,Z),z(Y,Z) \right) \,.
\end{equation}
Thus, $\mathbf{r}_{,Y}=\left(x_{,Y},y_{,Y},z_{,Y} \right)$ and $\mathbf{r}_{,Z}=\left(x_{,Z},y_{,Z},z_{,Z} \right)$ span the tangent plane of the deformed surface at each point. In the current coordinate basis, the unit normal vector to the deformed surface $\bar{\mathbf{n}}$ is given as
\begin{equation}  
	\bar{\mathbf{n}}=\frac{\mathbf{r}_{,Y} \times \mathbf{r}_{,Z}}{\lVert \mathbf{r}_{,Y} \times 
	\mathbf{r}_{,Z}  \rVert_{\mathbf{g}}}= \left( \bar{n}_x , \bar{n}_y, \bar{n}_z\right) \,,
\end{equation}
where
\begin{equation}  
	\bar{n}_x=\frac{y_{,Y} \,z_{,Z}-z_{,Y} \,y_{,Z}}{\lVert \mathbf{r}_{,Y} \times 
	\mathbf{r}_{,Z}  \rVert_{\mathbf{g}}}\,, \qquad
	\bar{n}_y= \frac{z_{,Y} \,x_{,Z}-x_{,Y} \,z_{,Z}}{\lVert \mathbf{r}_{,Y} \times 
	\mathbf{r}_{,Z}  \rVert_{\mathbf{g}}}\,, \qquad 
	\bar{n}_z= \frac{x_{,Y} \,y_{,Z}-y_{,Y} \,x_{,Z}}{\lVert \mathbf{r}_{,Y} \times 
	\mathbf{r}_{,Z}  \rVert_{\mathbf{g}}}\,.
\end{equation}
Taking $z_{,X}=0$ into consideration, the conditions $b^{13}=F^1{}_A \,F^3{}_B \, G^{AB}=0$ and $b^{23}=F^2{}_A \,F^3{}_B \,G^{AB}=0$ yield the following constraints
\begin{equation} \label{eq:Blockdiagonal-Cond-StoP-Straight fibers}
	x_{,Y} \,z_{,Y}+x_{,Z} \,z_{,Z}=0 \,, \qquad
	y_{,Y} \,z_{,Y}+y_{,Z} \,z_{,Z}=0 \,.
\end{equation}
We investigate the possible universal deformations by considering two cases: $x_{,Y} \ne 0$ and $x_{,Y} =0$. The latter case will be examined later in the paper, and we now turn our attention to the former.

Assume that $x_{,Y} \ne 0$. Then \eqref{eq:Blockdiagonal-Cond-StoP-Straight fibers}$_1$ gives us
\begin{equation}  \label{eq:z,Y-StoP-Straight fibers}
	z_{,Y}=-\frac{x_{,Z}\, z_{,Z}}{x_{,Y}} \,.
\end{equation}
Substituting \eqref{eq:z,Y-StoP-Straight fibers} into \eqref{eq:Blockdiagonal-Cond-StoP-Straight fibers}$_2$, one obtains
\begin{equation}  \label{eq:Blockdiagonal-Cond-Result-StoP-Straight fibers-1}
	z_{,Z} \,(x_{,Y} \,y_{,Z}-x_{,Z} \,y_{,Y})=0 \,,
\end{equation}
which implies either $z_{,Z}=0$ or $x_{,Y} \,y_{,Z}-x_{,Z} \,y_{,Y}=0$. According to \eqref{eq:Blockdiagonal-Cond-StoP-Straight fibers}$_1$, if $z_{,Z}=0$ then $z_{,Y}=0$, which is not admissible because $\det \mathbf{F}=0$. Thus, the only solution in this case is
\begin{equation}  \label{eq:Blockdiagonal-Cond-Result-StoP-Straight fibers-1-1}
	x_{,Y} \,y_{,Z}-x_{,Z} \,y_{,Y}=0 \,,
\end{equation}
or equivalently $\bar{n}_z=0$. In fact, the two-dimensional foliation of the deformed configuration is a collection of surfaces whose normal vectors lie in planes of constant $z$, i.e., $\bar{\mathbf{n}}=\left( \bar{n}_x , \bar{n}_y, 0 \right)$. Consequently, $\bar{\mathbf{n}}_{,Y}=\left( \bar{n}_{x,Y} , \bar{n}_{y,Y}, 0 \right)$ and $\bar{\mathbf{n}}_{,Z}=\left( \bar{n}_{x,Z} , \bar{n}_{y,Z}, 0 \right)$ likewise lie in these planes, implying that
\begin{equation}  
	\left(\bar{\mathbf{n}}_{,Y} \times \bar{\mathbf{n}}_{,Z}\right) \cdot \bar{\mathbf{n}}=0 \,.
\end{equation}
One concludes that the Gaussian curvature of the deformed surfaces vanishs:
\begin{equation}  
	K=\frac{\left(\bar{\mathbf{n}}_{,Y} \times \bar{\mathbf{n}}_{,Z}\right) \cdot 
	\bar{\mathbf{n}}}{\left(\mathbf{r}_{,Y} \times \mathbf{r}_{,Z}\right)\cdot \bar{\mathbf{n}}}=0\,.
\end{equation}
Therefore, the deformed surfaces are connected surfaces in $ \mathbb{R}^3$ with zero Gaussian curvature ($K=0$), and with normal vectors lying in the planes of constant $z$. In other words, the deformed body is foliated by developable surfaces ruled by lines parallel to the $z$-axis. Since the vector field $\partial_z$ is tangent to each leaf of the foliation at every point, each leaf is a generalized cylinder over a planar curve. As a result, each deformed surface $S$ is described by
\begin{equation}  
	S=\left\{(x,y,z)\in\mathbb{R}^3 : F(x,y)=0\right\}\,,
\end{equation}
for some smooth function $F$. This implies that $x$ and $y$ are functionally dependent and therefore can be parameterized by a single independent parameter, denoted by $R$. Now consider \eqref{eq:Blockdiagonal-Cond-Result-StoP-Straight fibers-1-1} and recall that $x_{,Y} \ne 0$. There are three possibilities: $y_{,Y}=y_{,Z}=0$; $x_{,Z}=y_{,Z}=0$; and finally
\begin{equation} \label{eq:Blockdiagonal-Cond-Result-StoP-Straight fibers-3}
	x_{,Y}= \lambda (Y,Z) \, x_{,Z} \,, \qquad
	y_{,Y}= \lambda (Y,Z) \, y_{,Z}  \,,
\end{equation}
where $x_{,Y}\ne 0$, $y_{,Y} \ne 0$, and $\lambda (Y,Z) \ne 0 $ is a scalar function. To exhaust all possibilities, we divide the analysis into two cases. Case 1 is devoted to the third possibility, i.e., \eqref{eq:Blockdiagonal-Cond-Result-StoP-Straight fibers-3}, whereas Case $2$ addresses all the remaining cases, including the first two possibilities and the case $x_{,Y}=0$.\footnote{The solutions of \eqref{eq:Blockdiagonal-Cond-Result-StoP-Straight fibers-1-1} can be classified into five cases: (1) $x_{,Y}=x_{,Z}=0$; (2) $x_{,Y}=y_{,Y}=0$; (3) $x_{,Z}=y_{,Z}=0$; (4) $y_{,Y}=y_{,Z}=0$; and (5) $x_{,Y}=\lambda(Y,Z)\,x_{,Z}$ and $y_{,Y}=\lambda(Y,Z)\,y_{,Z}$, where $\lambda\ne 0$. The first four cases are treated in \S\ref{sec:Plannar curves-Fibers parallel to X-Case 2}, while case (5) is investigated in \S\ref{sec:Plannar curves-Fibers parallel to X-Case 1}.}

\subsubsection{Universal deformations associated with Case 1}
\label{sec:Plannar curves-Fibers parallel to X-Case 1}

Recall that $x$ and $y$ may be expressed in terms of the independent parameter $R$. Thus, the deformation admits the following general representation
\begin{equation}  
	x=x \left(X,R \right) \,, \qquad y=y \left(X,R \right)  \,, \qquad z=z \left(Y,Z \right) \,.
\end{equation}
Considering \eqref{eq:Blockdiagonal-Cond-Result-StoP-Straight fibers-3}, we have
\begin{equation} \label{eq:Relation-StoP-Straight fibers-Case 1-1} 
	x_{,R} \,R_{,Y}= \lambda (X,Y,Z) \, x_{,R} \,R_{,Z} \,,  \qquad
	y_{,R} \,R_{,Y}= \lambda (X,Y,Z) \, y_{,R} \,R_{,Z}\,,
\end{equation}
where $x_{,R} \ne 0$ and $y_{,R} \ne 0$. Moreover, $\mathbf{n}=\left(x_{,X}, y_{,X},0 \right)$, and $\lVert \mathbf{n} \rVert_{\mathbf{g}}=1$ gives us
\begin{equation}  \label{eq:Inextensible-Constr-StoP-Straight fibers-Case 1}
	\left(x_{,X} \right)^2 +\left(y_{,X} \right)^2=1 \,.
\end{equation}
From \eqref{eq:Relation-StoP-Straight fibers-Case 1-1}, it follows that
\begin{equation} \label{eq:R,y and R,z-Relation-StoP-Straight fibers-Case 1}
	R_{,Y}= \lambda \,R_{,Z} \,.
\end{equation}
Substituting $x_{,Y}=x_{,R} \,R_{,Y}$ and $x_{,Z}=x_{,R} \,R_{,Z}$ into \eqref{eq:Blockdiagonal-Cond-StoP-Straight fibers}$_1$, one obtains $x_{,R} \,\left(R_{,Y} \,z_{,Y}+R_{,Z} \,z_{,Z}\right)=0$. Since $x_{,R} \ne 0$, we get
\begin{equation} \label{eq:Relation-StoP-Straight fibers-Case 1-3}
	R_{,Y} \,z_{,Y}+R_{,Z} \,z_{,Z} =0\,.
\end{equation}
Substituting \eqref{eq:R,y and R,z-Relation-StoP-Straight fibers-Case 1} into \eqref{eq:Relation-StoP-Straight fibers-Case 1-3}, one finds
\begin{equation} \label{eq:Relation-StoP-Straight fibers-Case 1-4}
	R_{,Z} \,\left(\lambda  \,z_{,Y}+z_{,Z} \right)=0\,.
\end{equation}
Because $R_{,Z} \ne 0$ (note that $x_{,Z}\ne 0$, $y_{,Z}\ne 0$), \eqref{eq:Relation-StoP-Straight fibers-Case 1-4} gives us
\begin{equation} \label{eq:z,Z and z,Y-Relation-StoP-Straight fibers-Case 1}
	z_{,Z}=-\lambda (Y,Z)  \,z_{,Y} \,,
\end{equation}
where $z_{,Y} \ne 0$ (note that since $z_{,Y}$ and $z_{,Z}$ are functions of $Y$ and $Z$ only, $\lambda$ must also depend only on $Y$ and $Z$). Using \eqref{eq:R,y and R,z-Relation-StoP-Straight fibers-Case 1} and \eqref{eq:z,Z and z,Y-Relation-StoP-Straight fibers-Case 1}, the deformation gradient simplifies to read
\begin{equation} \label{eq:Deformation grad-StoP-Stright fibers-Case 1-1}
\mathbf{F}=\begin{bmatrix}
	x_{,X} & \lambda \,x_{,R} \,R_{,Z} & x_{,R} \,R_{,Z}   \\
	y_{,X} & \lambda \, y_{,R} \,R_{,Z}& y_{,R} \,R_{,Z} \\
	0 &z_{,Y}&-\lambda \,z_{,Y}  \\
\end{bmatrix} \,,
\end{equation}
and consequently the Finger deformation tensor reads
\begin{equation} 
	\mathbf{b}=\begin{bmatrix}
	\left(x_{,X} \right)^2+\left(x_{,R} \,R_{,Z} \right)^2 \,\left(1+\lambda^2 \right)  
	&x_{,X} \,y_{,X}+ x_{,R} \,y_{,R}\left(R_{,Z} \right)^2 \,\left(1+\lambda^2 \right) & 0   \\
	x_{,X} \,y_{,X} +x_{,R} \,y_{,R}\left(R_{,Z} \right)^2 \,\left(1+\lambda^2 \right) & \left(y_{,X} \right)^2
	+\left(y_{,R} \,R_{,Z} \right)^2 \,\left(1+\lambda^2 \right)  & 0 \\
	0 &0&\left(z_{,Y}\right)^2\,\left(1+\lambda^2 \right)   \\
\end{bmatrix} \,.
\end{equation}
Hence, one obtains the first principal invariant of $\mathbf{b}$ to be
\begin{equation} \label{eq:First invar-StoP-Straight fibers-Case 1}
	I_1=1+\left[\left(x_{,R}\right)^2+\left(y_{,R}\right)^2 \right] \, \left(1+\lambda^2 \right) \, 
	\left(R_{,Z} \right)^2 +\left(z_{,Y}\right)^2\,\left(1+\lambda^2 \right)  \,, 
\end{equation}
in which we have used \eqref{eq:Inextensible-Constr-StoP-Straight fibers-Case 1}. Here, the universality constraint \eqref{eq:Universality-Constraints-StoP-1} is imposed. Since $\mathbf{n}$ and $\mathbf{n}_{,X}$ lie in the planes of constant $z$, this constraint is equivalent to $\frac{\partial{b_{zz}}}{\partial{z}}=0$ which is simplified to read
\begin{equation} \label{eq:bzz=0-StoP-Straight fibers-Case 1-1}
	\frac{\partial{b_{zz}}}{\partial{X}} \,\frac{\partial{X}}{\partial{z}}+\frac{\partial{b_{zz}}}{\partial{Y}} \,	
	\frac{\partial{Y}}{\partial{z}}+\frac{\partial{b_{zz}}}{\partial{Z}} \,\frac{\partial{Z}}{\partial{z}}=0\,.
\end{equation}
Using \eqref{eq:Deformation grad-StoP-Stright fibers-Case 1-1}, we find that $\left( F^{-1}\right)^1{}_{3}=\frac{\lambda \,x_{,R} \,y_{,R} \,R_{,Z}^2-\lambda \,x_{,R} \,y_{,R} \,R_{,Z}^2 }{J}=0$, where in Cartesian coordinates $J=\det \mathbf{F}$ is the Jacobian of the deformation. Thus,
\begin{equation} \label{eq:X,z=0-StoP-Straight fibers-Case 1}
	\frac{\partial{X}}{\partial{z}}=0\,.
\end{equation}
Similarly, one can show that
\begin{equation} 
	\frac{\partial{Y}}{\partial{z}}=-\frac{\left(x_{,X} \,y_{,R} -y_{,X}  \,x_{,R}\right) \,R_{,Z} }{J} \,, \qquad  
	\frac{\partial{Z}}{\partial{z}}=\frac{\left(x_{,X} \,y_{,R} -y_{,X}  \,x_{,R}\right) \,R_{,Z} }{J} \,\lambda \,,
\end{equation}
which results in the following relation
\begin{equation} \label{eq:Z,z and Y,z-Relation-StoP-Straight fibers-Case 1}
	\frac{\partial{Z}}{\partial{z}}=-\lambda \,\frac{\partial{Y}}{\partial{z}} \,.
\end{equation}
Therefore, \eqref{eq:bzz=0-StoP-Straight fibers-Case 1-1} can be rewritten as
\begin{equation} \label{eq:bzz=0-StoP-Straight fibers-Case 1-2}
	\left(\frac{\partial{b_{zz}}}{\partial{Y}} - \lambda \,\frac{\partial{b_{zz}}}{\partial{Z}} \right)\,
	\frac{\partial{Y}}{\partial{z}}=0\,.
\end{equation}
Omitting the inadmissible solution $\frac{\partial{Y}}{\partial{z}}=0$, \eqref{eq:bzz=0-StoP-Straight fibers-Case 1-2} is expanded as
\begin{equation} \label{eq:bzz=0-StoP-Straight fibers-Case 1-3}
	2 \,z_{,Y} \,z_{,YY} \, \left(1+\lambda^2 \right)+2 \,\lambda \,\lambda_{,Y}  
	\,\left(z_{,Y}\right)^2- 2 \,z_{,Y} \,z_{,YZ} \, \lambda \,\left(1+\lambda^2 \right)-2 \,\lambda^2 \,
	\lambda_{,Z}  \,\left(z_{,Y}\right)^2=0 \,.
\end{equation}
Given that $z_{Y} \ne 0$, \eqref{eq:bzz=0-StoP-Straight fibers-Case 1-3} can be further simplified to read
\begin{equation} \label{eq:bzz=0-StoP-Straight fibers-Case 1-4}
	\left(1+\lambda^2 \right) \, \left( z_{,YY}-\lambda \,z_{,YZ}\right) +\lambda \,z_{,Y} 
	\,\left( \lambda_{,Y} -\lambda \,\lambda_{,Z} \right)=0 \,.
\end{equation}
Taking derivatives of both sides of \eqref{eq:z,Z and z,Y-Relation-StoP-Straight fibers-Case 1} with respect to $Y$ gives us
\begin{equation} \label{eq:z,YZ-StoP-Straight fibers-Case 1-1}
	z_{,ZY}=-\lambda_{,Y} \,z_{,Y}-\lambda \,z_{,YY} \,.
\end{equation} 
Upon substituting \eqref{eq:z,YZ-StoP-Straight fibers-Case 1-1} into \eqref{eq:bzz=0-StoP-Straight fibers-Case 1-4}, one obtains
\begin{equation} \label{eq:bzz=0-StoP-Straight fibers-Case 1-5}
	\left(1+\lambda^2 \right)^2 \, z_{,YY}+ \lambda \,z_{,Y} \,\left( \lambda^2 \,\lambda_{,Y} 
	+2 \,\lambda_{,Y}-\lambda \,\lambda_{,Z} \right)=0 \,.
\end{equation}

We proceed by enforcing the universality constraint \eqref{eq:Universality-Constraints-StoP-3}. As with the previous constraint, this implies that $\frac{\partial{I_{i}}}{\partial{z}}=0, \,i=1,2,3$. Since \eqref{eq:First invar-StoP-Straight fibers-Case 1} can be rewritten as
\begin{equation} 
	I_1=1+\left(1+\lambda^2 \right) \,\left[\left(x_{,R} \,R_{,Z} \right)^2
	+\left(y_{,R} \,R_{,Z} \right)^2 \right] +b_{zz} \,,
\end{equation}
and $\frac{\partial{b_{zz}}}{\partial{z}}=0$, the constraint $\frac{\partial{I_1}}{\partial{z}}=0$ reduces to read
\begin{equation} \label{eq:I1,z=0-case 1-straight fibers-1}
	\frac{\partial{}}{\partial{z}} \,\left\{\left(1+\lambda^2 \right) \,\left[\left(x_{,R} \,R_{,Z} \right)^2
	+\left(y_{,R} \,R_{,Z} \right)^2 \right] \right\}=0 \,.
\end{equation}
Using \eqref{eq:Z,z and Y,z-Relation-StoP-Straight fibers-Case 1} and \eqref{eq:X,z=0-StoP-Straight fibers-Case 1}, \eqref{eq:I1,z=0-case 1-straight fibers-1} is simplified as
\begin{equation} 
	\frac{\partial}{\partial{Y}} \,\left\{\left(1+\lambda^2 \right) \,\left[\left(x_{,R} \,R_{,Z} \right)^2
	+\left(y_{,R} \,R_{,Z} \right)^2 \right] \right\} -\lambda \,\frac{\partial{}}{\partial{Z}} 
	\,\left\{\left(1+\lambda^2 \right) \,\left[\left(x_{,R} \,R_{,Z} \right)^2
	+\left(y_{,R} \,R_{,Z} \right)^2 \right]\right\} =0 \,,
\end{equation}
which in view of $R_{,Y}=\lambda \,R_{,Z}$ can be expanded as
\begin{equation} \label{eq:I1,z=0-case 1-straight fibers-3}
\begin{split}
	&2 \,\lambda \,\lambda_{,Y} \,\left[\left(x_{,R} \,R_{,Z} \right)^2+\left(y_{,R} \,R_{,Z} \right)^2 \right]
	+2 \,\left(1+\lambda^2 \right) \,\left[\left(x_{,R} \right)^2+\left(y_{,R} \right)^2 \right] 
	\, R_{,ZY} \, R_{,Z} \\[2mm]
	&- 2 \,\lambda^2 \,\lambda_{,Z} \,\left[\left(x_{,R} \,R_{,Z} \right)^2+\left(y_{,R} \,R_{,Z} \right)^2 \right]
	-2 \,\lambda \,\left(1+\lambda^2 \right) \,\left[\left(x_{,R} \right)^2+\left(y_{,R} \right)^2 \right]  
	\, R_{,ZZ} \, R_{,Z}=0 \,. 
\end{split}
\end{equation}
After substituting $R_{,YZ}=\lambda_{,Z} \,R_{,Z}+\lambda \,R_{,ZZ}$ (which is derived from differentiating both sides of \eqref{eq:R,y and R,z-Relation-StoP-Straight fibers-Case 1} with respect to $Y$) into \eqref{eq:I1,z=0-case 1-straight fibers-3}, the condition \eqref{eq:Universality-Constraints-StoP-3} further simplifies to read
\begin{equation} 
	 \left(\lambda \,\lambda_{,Y} +\lambda_{,Z}\right) \,\left[\left(x_{,R} \,R_{,Z} \right)^2
	 +\left(y_{,R} \,R_{,Z} \right)^2 \right]=0 \,,
\end{equation}
which results in the following relation (note that  $x_{,R} \ne 0$, $y_{,R} \ne 0$ and $R_{Z} \ne 0$)
\begin{equation} \label{eq:lambda,Y and lambda,Z-Relation-StoP-Straight fibers-Case 1}
	\lambda \,\lambda_{,Y} +\lambda_{,Z}=0 \,.
\end{equation}
After substitution of \eqref{eq:lambda,Y and lambda,Z-Relation-StoP-Straight fibers-Case 1} into \eqref{eq:bzz=0-StoP-Straight fibers-Case 1-5} and some simplifications, one gets
\begin{equation} \label{eq:z,Y-Principal cond-StoP-Straight fibers-Case 1}
	\frac{\partial {}}{\partial{Y}} \,\left[\left(\lambda^2+1 \right) \,z_{,Y}\right]=0 \,.
\end{equation}
Since both $\lambda$ and $z$ depend on $Y$ and $Z$, the derivative $z_{,Y}$ can be expressed as follows:
\begin{equation} \label{eq:z,Y-StoP-Straight fibers-Case 1-2}
	z_{,Y}=\frac{f_1 (Z)}{\lambda^2+1} \,,
\end{equation}
where $f_1 \ne 0$ is a function of $Z$ to be determined. Taking the derivative of \eqref{eq:z,Y-StoP-Straight fibers-Case 1-2} with respect to $Z$, one obtains
\begin{equation} 
	z_{,YZ}=\frac{f'_1 (Z)}{\lambda^2+1}
	-\frac{2 \,f_1(Z) \,\lambda \,\lambda_{,Z}}{\left( \lambda^2 +1\right)^2} \,,
\end{equation}
or equivalently
\begin{equation} 
	z_{,YZ}=\frac{f'_1 (Z)}{\lambda^2+1}
	+\frac{2 \,f_1(Z) \,\lambda^2 \,\lambda_{,Y}}{\left( \lambda^2 +1\right)^2} \,,
\end{equation}
where $f'_1=\frac{d f_1}{d Z}$. On the other hand, upon applying \eqref{eq:z,Y-StoP-Straight fibers-Case 1-2}, \eqref{eq:z,YZ-StoP-Straight fibers-Case 1-1} is written as
\begin{equation} 
	z_{,ZY}=- \frac{\lambda_{,Y} \,f_1 (Z)}{\lambda^2+1}
	+\frac{2 \,f_1(Z) \,\lambda^2 \,\lambda_{,Y}}{\left( \lambda^2 +1\right)^2} \,.
\end{equation}
Assuming that the deformation is sufficiently smooth, we have $z_{,YZ}=z_{,ZY}$ which leads to
\begin{equation} \label{eq:lambda-Obtaining-StoP-Straight fibers-Case 1-1}
	\lambda_{,Y}=-\frac{f'_1 (Z)}{f_1 (Z)}\,.
\end{equation}
Therefore,
\begin{equation} \label{eq:lambda-Obtaining-StoP-Straight fibers-Case 1-2}
	\lambda=g(Z) \,Y+f_2(Z)\,,
\end{equation}
where $f_2 (Z)$ is another function to be determined and $g(Z)=-\frac{f'_1 (Z)}{f_1 (Z)}$. Taking the derivatives of \eqref{eq:lambda-Obtaining-StoP-Straight fibers-Case 1-2} with respect to $Y$ and $Z$ gives us
\begin{equation} \label{eq:lambda-Obtaining-StoP-Straight fibers-Case 1-3} 
 	\lambda_{,Y}=g(Z)\,,  \qquad  \lambda_{,Z}=g'(Z) \,Y+f'_2(Z) \,. 
\end{equation}
Substituting \eqref{eq:lambda-Obtaining-StoP-Straight fibers-Case 1-3} into \eqref{eq:lambda,Y and lambda,Z-Relation-StoP-Straight fibers-Case 1}, one obtains the following constraint
\begin{equation} 
	\left[g'(Z)+g^2(Z) \right] \,Y+f_2(Z) \,g(Z)+f'_2(Z)=0 \,,
\end{equation}
which is satisfied if the following conditions hold
\begin{equation} \label{eq:lambda-Obtaining-StoP-Straight fibers-Case 1-6} 
	g'(Z)+g^2(Z)=0 \,,  \qquad  f'_2(Z)+f_2(Z) \,g(Z)=0 \,. 
\end{equation}
When $g(Z) \ne 0$, it is straightforward to show that the differential equations \eqref{eq:lambda-Obtaining-StoP-Straight fibers-Case 1-6} admit the following explicit solutions
\begin{equation}
 	g(Z)=\frac{1}{Z+C_1} \,,  \qquad f_2(Z)=\frac{C_2}{Z+C_1}\,, 
\end{equation}
where $C_1$ and $C_2$ are constants. Thus,
\begin{equation}
	\lambda=\frac{Y+C_2}{Z+C_1} \,.
\end{equation}
However, if $g(Z)=0$ then $f_2(Z)$ is constant and \eqref{eq:lambda-Obtaining-StoP-Straight fibers-Case 1-3} implies that $
\lambda=C$, where $C$ is a constant. The two cases are examined separately in what follows.

\paragraph{Universal deformations when $\lambda=\dfrac{Y+C_2}{Z+C_1}$.}
In this case, \eqref{eq:lambda-Obtaining-StoP-Straight fibers-Case 1-1} gives us
\begin{equation} 
	f_1(Z)=\frac{C_3}{Z+C_1}\,,
\end{equation}
where $C_3$ is a constant. Thus, \eqref{eq:z,Y-StoP-Straight fibers-Case 1-2} is simplified to read
\begin{equation} 
	z_{,Y}=\frac{C_3 \,(Z+C_1)}{(Y+C_2)^2+(Z+C_1)^2} \,,
\end{equation}
whose solution is given as
\begin{equation}
	z=C_3 \,\arctan\left(\frac{Y+C_2}{Z+C_1} \right)+f_3(Z)\,,
\end{equation}
where $f_3(Z)$ is an unknown function to be determined. Taking \eqref{eq:z,Z and z,Y-Relation-StoP-Straight fibers-Case 1} into consideration, one can show that $f_3(Z)=C_4$, where $C_4$ is a constant. Thus, $z$ is fully described as follows
\begin{equation} 
	z=C_3 \,\arctan\left(\frac{Y+C_2}{Z+C_1} \right)+C_4\,.
\end{equation}
Moreover, from \eqref{eq:R,y and R,z-Relation-StoP-Straight fibers-Case 1} we have
\begin{equation} 
	R_{,Y}= \frac{Y+C_2}{Z+C_1}\,R_{,Z} \,.
\end{equation}
Applying the method of characteristics shows that $R$ is constant along the characteristic curves $(Y+C_2)^2+(Z+C_1)^2=\mathrm{constant}$. Accordingly, the general representation of $R$ may be expressed as an arbitrary function of $(Y+C_2)^2+(Z+C_1)^2$. Since $R$ is introduced as a parametrization variable, the particular choice $\sqrt{(Y+C_2)^2+(Z+C_1)^2}$ is adopted for convenience. In addition, according to the inextensibility constraint \eqref{eq:Inextensible-Constr-StoP-Straight fibers-Case 1}, we can express $x_{,X}$ and $y_{,X}$ in terms of a sufficiently smooth function $\Phi$ as follows
\begin{equation} 
	x_{,X} =\cos \Phi (X,R) \,,  \qquad y_{,X} =\sin \Phi (X,R)\,.
\end{equation}
Note that $\Phi_{,X} \ne0$, since the deformed fibers are not straight lines. 

In conclusion, we define the \textit{Family $X_1$ Universal Deformations} by
\begin{equation} \label{eq:Deformation-StoP-Straight fibers-Case 1-lambda 1}
\begin{dcases}
	x=\int^{X}_{X_0} {\cos \Phi (\xi,R) } \,d \xi +G(R) \,,  \\[2mm]
	y =\int^{X}_{X_0} {\sin \Phi (\xi,R) } \,d \xi +H(R) \,, \\[2mm]
	z=C_3 \,\Theta +C_4 \,,  
\end{dcases}
\end{equation}
where
\begin{equation} \label{eq:Theta and R-StoP-Straight fibers-Case 1-lambda 1}
	R= \sqrt{(Y+C_2)^2+(Z+C_1)^2}\,, \qquad
	\Theta =\arctan\left(\dfrac{Y+C_2}{Z+C_1} \right) \,.
\end{equation}
Note that $X_0$ is a constant and $G(R)$, $H(R)$ and $\Phi$ are some sufficiently smooth functions such that $\Phi_{,X} \ne 0$ and $J>0$. With the introduced parameters, we have $Z+C_1=R \,\cos \Theta$ and $Y+C_2=R \,\sin \Theta$. In fact, $R$ and $\Theta$ are the parameters introduced in the $X=\operatorname{constant}$ planes. The deformation gradient can be written in the following form
\begin{equation} \label{eq:Deformation grad-StoP-Straight fibers-Case 1-lambda 1}
	\mathbf{F}=\begin{bmatrix}
	\cos \Phi & x_{,R} \,\sin \Theta & x_{,R} \,\cos \Theta   \\
	\sin \Phi  & y_{,R} \, \sin \Theta& y_{,R} \,\cos \Theta \\
	0 &\dfrac{C_3 \, \cos \Theta}{R}&-\dfrac{C_3 \, \sin \Theta}{R}  \\
\end{bmatrix}  \,.
\end{equation}
It should be noted that the remaining universality constraints are now satisfied.

\begin{figure}[t!]
\centering
\includegraphics[width=0.85\textwidth]{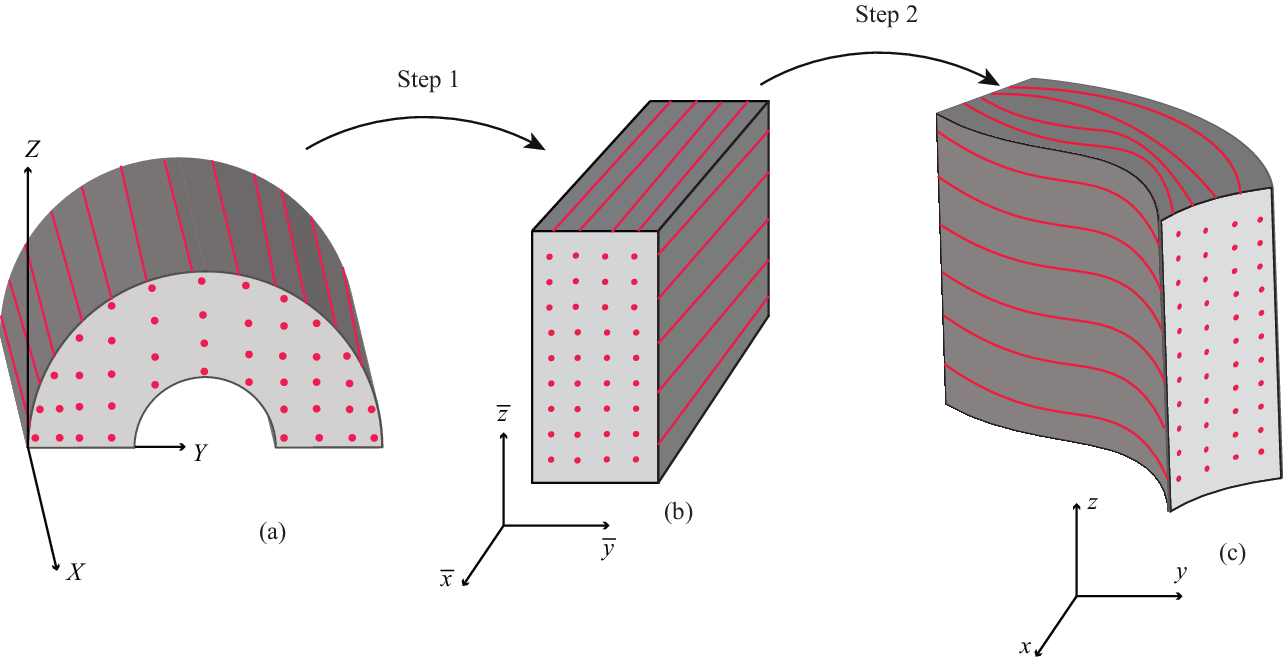}
\vspace*{0.20in}
\caption{A schematic of the Family $X_1$ universal deformations interpreted as the composition of two successive maps.
(a) Undeformed configuration: a cylindrical sector with inextensible fibers parallel to the $X$-axis.  
(b) The cylindrical sector is straightened into a rectangular block (Step 1) such that each plane of constant $\Theta$ is mapped to a horizontal plane of constant $\bar{z}$.
(c) Deformed configuration: the resulting rectangular block is subjected to an in-plane deformation within the horizontal planes $z=\operatorname{constant}$ (Step 2), mapping the straight fibers into planar curves that lie in these planes.}
\label{Fig:X-straightening–plane-strain}
\end{figure}

The \textit{Family $X_1$ Universal Deformations} may be interpreted as the composition of two successive maps. In the first map, a cylindrical sector with circular sections in the $X=\operatorname{constant}$ planes, reinforced by a family of inextensible fibers in the $X$-direction, is straightened into a rectangular block. In order to define this map, consider a circular cylindrical sector with inner radius $R_i$, outer radius $R_o$, length $L$, and angular range $0\leq \Theta \leq \pi$ as the undeformed configuration $\mathcal{B}$, i.e.,
\begin{equation} 
	\mathcal{B}=\Big\{R_i \leq R \leq R_o,\ 0 \leq \Theta \leq \pi,\ 	0 \leq Z \leq L \Big\} \,.
\end{equation}
The resulting block $\bar{\mathcal{B}}$ is then defined as (see Fig.~\ref{Fig:X-straightening–plane-strain})
\begin{equation}
	\bar{\mathcal{B}}=\Big\{0 \leq \bar{x} \leq L,\ R_i \leq \bar{y} \leq R_o,\ 	
	C_4 \leq \bar{z} \leq C_4+C_3 \,\pi \Big\} \,,
\end{equation}
where $(\bar{x},\bar{y},\bar{z})$ are Cartesian coordinates on $\bar{\mathcal{B}}$. In this map, the planes $\Theta=\operatorname{constant}$ in the reference body are mapped to parallel horizontal planes $\bar{z}=\operatorname{constant}$ (note that the fibers in the resulting block are straight lines parallel to the $\bar{x}$ axis). In the second map, each of these planes undergoes a planar deformation described by 
\begin{equation}
	x=x(\bar{x},\bar{y})\,, \qquad
	y=y(\bar{x},\bar{y}) \,, \qquad
	z=\bar{z}\,.
\end{equation}
Since $x$ and $y$ are independent of $\bar{z}$, the same planar deformation acts on every horizontal plane of the rectangular block in the second step. Fig.~\ref{Fig:X-straightening–plane-strain} provides a schematic representation of this physical interpretation.

\paragraph{Universal deformations in the case of constant $\lambda$.}
When $\lambda$ is constant ($\lambda$=C), \eqref{eq:z,Y-Principal cond-StoP-Straight fibers-Case 1} implies that $z_{,YY}=0$. Thus
 \begin{equation} 
	z=\bar{f}_1(Z) \,Y+\bar{f}_2(Z) \,,
\end{equation}
where $\bar{f}_1(Z)$ and $\bar{f}_2(Z)$ are unknown functions. Imposing \eqref{eq:z,Z and z,Y-Relation-StoP-Straight fibers-Case 1} leads to the following differential equation
\begin{equation} 
	\bar{f}'_1(Z) \,Y+\bar{f}'_2(Z)=-C \,\bar{f}_1(Z)\,,
\end{equation}
which implies that $\bar{f}_1(Z)=\bar{C}_1$ and $\bar{f}_2(Z)=-C \,\bar{C}_1 \,Z +\bar{C}_2$, where $\bar{C}_1$ and $\bar{C}_2$ are constants. Therefore, $z$ is expressed as
\begin{equation} 
	z=\bar{C}_1 \,Y-C \,\bar{C}_1 \,Z +\bar{C}_2 \,.
\end{equation}
In this case, we have $R_{,Y}=C \,R_{,Z}$. It can be shown that $R$ remains constant along the curves $Z+C \,Y=\mathrm{constant}$. 
Choosing $Z+C\,Y$ as the parameter, we obtain the following universal deformation:
\begin{equation} 
	x=\int^{X}_{X_0} {\cos \Phi (\xi,R) } \,d \xi +G(R) \,, \qquad
	y =\int^{X}_{X_0} {\sin \Phi (\xi,R) } \,d \xi+H(R)\,, \qquad
	z=\bar{C}_1 \,Y-C \,\bar{C}_1 \,Z +\bar{C}_2 \,,  
\end{equation}
where $R=Z+C \,Y$, and $\Phi$ is a sufficiently smooth function such that $\Phi_{,X} \ne 0$. The deformation gradient is represented as
\begin{equation} 
	\mathbf{F}= \begin{bmatrix}
	x_{,X} & C \,x_{,R} & x_{,R}   \\
	y_{,X} & C \,y_{,R} & y_{,R} \\
	0 &\bar{C}_1&-C \, \bar{C}_1  \\
\end{bmatrix}  \,.
\end{equation}
Let us define new coordinates $(\bar{X},\bar{Y},\bar{Z})$ in the reference configuration as follows
\begin{equation} 
	\bar{X}=X\,, \qquad \bar{Y}=\frac{C \,Y}{\sqrt{C^2+1}}
	+\frac{Z}{\sqrt{C^2+1}}\,, \qquad \bar{Z}=\frac{-Y}{\sqrt{C^2+1}}+\frac{C \,Z}{\sqrt{C^2+1}} \,.
\end{equation}
It is evident that the two coordinate systems are related by a rigid body rotation about the $X$-axis.

\begin{figure}[t!]
\centering
\includegraphics[width=0.75\textwidth]{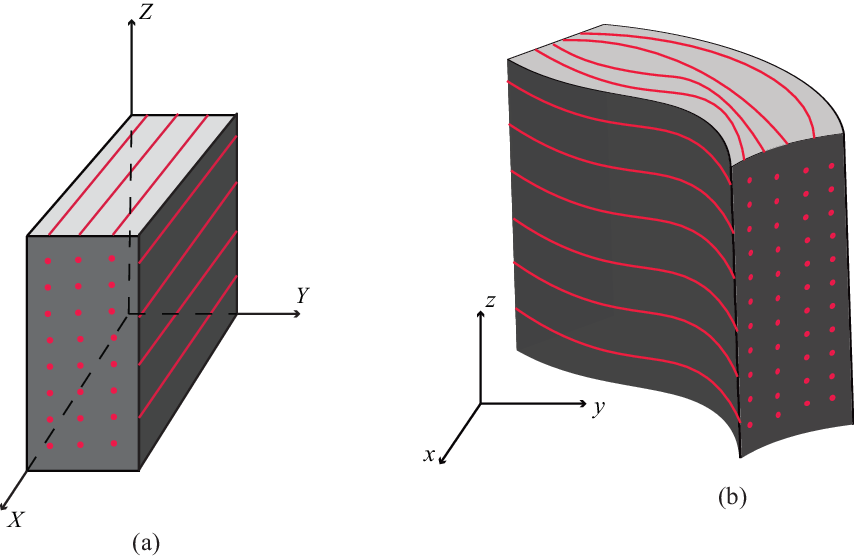}
\vspace*{0.20in}
\caption{A schematic of the Family $X_2$ universal deformations. 
(a) Undeformed configuration: a rectangular block with inextensible fibers parallel to the $X$-axis.  
(b) Deformed configuration: the block undergoes a generalized plane deformation consisting of an in-plane deformation in horizontal $Z=\operatorname{constant}$ planes and a uniform uniaxial stretch in the $Z$-direction. The in-plane deformation maps the straight fibers into planar curves that lie in planes of constant $z$.}
\label{Fig:X-plane-deformation}
\end{figure}

Ignoring the rigid body rotation, we can define the \textit{Family $X_2$ Universal Deformations} by  
\begin{equation} \label{eq:Deformation-StoP-Straight fibers-Case 1-lambda 2-2}
\begin{dcases}
	x=\int^{X}_{X_0} {\cos \Phi (\xi,Y) } \,d \xi +G(Y) \,,  \\[2mm] 
	y =\int^{X}_{X_0} {\sin \Phi (\xi,Y) } \,d \xi+H(Y)\,, \\[2mm]
	z=\bar{C} \, Z+\bar{C}_2 \,,
\end{dcases}
\end{equation}
where $\bar{C}=-\bar{C}_1 \sqrt{C^2+1}$ and $\bar{C}_2$ are constants and $\Phi_{,X} \ne 0$. The deformation gradient is written as
\begin{equation} \label{eq:Deformation grad-StoP-Straight fibers-Case 1-lambda 2-2}
	\mathbf{F}= \begin{bmatrix}
	\cos \Phi &x_{,Y} &0  \\
	\sin \Phi & y_{,Y} & 0\\
	0 &0&\bar{C} \\
\end{bmatrix} \,.
\end{equation}
The \textit{Family $X_2$ universal deformations} consist of in-plane deformations in the horizontal planes $Z=\operatorname{constant}$ combined with a uniform stretch along the $Z$-axis. Under these deformations, the initially straight fibers are mapped into planar curves, as illustrated in Fig.~\ref{Fig:X-plane-deformation}. Given the block-diagonal structure of the Finger deformation tensor, the existence of solutions with a block-diagonal deformation gradient is not surprising.

\subsubsection{Universal deformations associated with Case 2}
\label{sec:Plannar curves-Fibers parallel to X-Case 2}

In this section, we study the remaining cases satisfying \eqref{eq:Blockdiagonal-Cond-StoP-Straight fibers}$_1$ and \eqref{eq:Blockdiagonal-Cond-StoP-Straight fibers}$_2$. As discussed earlier, these comprise the case $x_{,Y}=0$, as well as the cases $y_{,Y}=y_{,Z}=0$ and $x_{,Z}=y_{,Z}=0$. When $x_{,Y}=0$, \eqref{eq:Blockdiagonal-Cond-StoP-Straight fibers}$_1$ holds either if $x_{,Z}=0$ or if $z_{,Z}=0$, and hence the corresponding cases are $x_{,Y}=x_{,Z}=0$ and $x_{,Y}=z_{,Z}=0$.

\paragraph{Universal deformations when $x_{,Y}=x_{,Z}=0$.} 
In this case, $x$ is a function of $X$ only. The inextensibility constraint then implies that $y_{,X}=\sin \Phi (X)$, and thus
\begin{equation} 
	x(X)=\int^{X}_{X_0} {\cos \Phi (\xi) } \,d \xi \,,  \qquad 
	y(X,Y,Z)=\int^{X}_{X_0}  {\sin \Phi (\xi) } \,d \xi +h(Y,Z)\,,
\end{equation}
where $\Phi$ and $h$ are sufficiently smooth functions. Thus, the condition \eqref{eq:Blockdiagonal-Cond-StoP-Straight fibers}$_2$ reduces to
\begin{equation} \label{eq:h-StoP-Straight fibers-Case 2-Sub 1-1}
	h_{,Y} \,z_{,Y}+h_{,Z} \,z_{,Z}=0 \,. 
\end{equation}
It is first assumed that $h_{,Y} \ne 0$ and $h_{,Z} \ne 0$. Eq. \eqref{eq:h-StoP-Straight fibers-Case 2-Sub 1-1} indicates that $\nabla h(Y,Z) \perp z(Y,Z)$. Thus, there exist functions $\mu (Y,Z)$, $\nu (Y,Z)$ and $\Theta (Y,Z)$ such that
\begin{equation} 
	h_{,Y}=\nu \, \sin \Theta \,, \qquad h_{,Z}=\nu \, \cos \Theta \,, \qquad 
	z_{,Y}=-\mu \, \cos \Theta \,, \qquad z_{,Z}=\mu \, \sin \Theta   \,,
\end{equation}
where $\nu \ne 0$ and $\mu \ne 0$. The deformation gradient and the corresponding Finger deformation tensor then read
\begin{equation} 
	\mathbf{F}=\begin{bmatrix}
	\cos \Phi (X)& 0 & 0  \\
	\sin \Phi (X) &\nu \, \sin \Theta&\nu \, \cos \Theta\\
	0 &-\mu \, \cos \Theta&\mu \, \sin \Theta \\
\end{bmatrix} \,,\qquad
	\mathbf{b}=\begin{bmatrix}
	\cos^2 \Phi&  \cos \Phi \, \sin \Phi& 0  \\
	\cos \Phi \, \sin \Phi&  \sin^2 \Phi+\nu^2&0\\
	0 &0&\mu^2\\
\end{bmatrix} \,.
\end{equation}
Therefore, we have
\begin{equation} 
	I_1=\nu^2+ \mu^2 +1 \,, \qquad
	I_2=\mu^2+ \mu^2 \,\nu^2 +\nu^2 \, \cos^2 \Phi\,,  \qquad
	I_3=\mu^2 \,\nu^2 \, \cos^2 \Phi \,.  
\end{equation}
It can be shown that the necessary and sufficient conditions for the constraints \eqref{eq:Universality-Constraints-StoP-3} to hold are $\frac{\partial{\mu}}{\partial{z}}=0$ and $\frac{\partial{\nu}}{\partial{z}}=0$. Moreover, it follows from a direct calculation of $\mathbf{F}^{-1}$ that $\frac{\partial{Y}}{\partial{z}}=-\frac{\cos \Theta}{\mu}$ and $\frac{\partial{Z}}{\partial{z}}=\frac{\sin \Theta}{\mu}$. As a result, the constraints \eqref{eq:Universality-Constraints-StoP-3} are satisfied if
\begin{equation} \label{eq:mu & nu-StoP-Straight fibers-Case 2-Sub 1-1} 
	-\mu_{,Y} \,\cos \Theta+\mu_{,Z} \,\sin \Theta =0\,, \qquad
	-\nu_{,Y} \,\cos \Theta+\nu_{,Z} \,\sin \Theta =0\,.
\end{equation}
Imposing $h_{,YZ}=h_{,ZY}$ together with \eqref{eq:mu & nu-StoP-Straight fibers-Case 2-Sub 1-1}$_2$ yields
\begin{equation} \label{eq:Theta-Relation-StoP-Straight fibers-Case 2-Sub 1-1}
	\Theta_{,Y} \,\sin \Theta+\Theta_{,Z} \,\cos \Theta=0\,.
\end{equation}
Similarly, employing \eqref{eq:mu & nu-StoP-Straight fibers-Case 2-Sub 1-1}$_1$ and \eqref{eq:Theta-Relation-StoP-Straight fibers-Case 2-Sub 1-1}, the compatibility condition $z_{,YZ}=z_{,ZY}$ gives us
\begin{equation} 
	\frac{\mu_{,Y}}{\mu}=-\frac{\sin \Theta}{\cos \Theta} \,\Theta_{,Y} \,, \qquad
	\frac{\mu_{,Z}}{\mu}=\frac{\cos \Theta}{\sin \Theta} \,\Theta_{,Z} \,,
\end{equation}
or equivalently
\begin{equation} \label{eq:mu-Relation-StoP-Straight fibers-Case 2-Sub 1-2}
	\left( \ln \mu\right)_{,Y}=\left( \ln \cos \Theta\right)_{,Y} \,,  \qquad 
	\left( \ln \mu\right)_{,Z}=\left( \ln \sin \Theta\right)_{,Z} \,. 
\end{equation}
The solutions of \eqref{eq:mu-Relation-StoP-Straight fibers-Case 2-Sub 1-2}$_1$ and \eqref{eq:mu-Relation-StoP-Straight fibers-Case 2-Sub 1-2}$_2$ are, respectively, $\mu (Y,Z)=f(Z) \, \cos \Theta$ and $\mu (Y,Z)=g(Y) \, \sin \Theta$ where $f(Z)$ and $g(Y)$ are functions to be determined. It follows that $\tan \Theta=\frac{f(Z)}{g(Y)}$ or $\Theta=\arctan \left( \frac{f}{g} \right)$. Substituting these expressions into \eqref{eq:Theta-Relation-StoP-Straight fibers-Case 2-Sub 1-1} yields
\begin{equation}
	\frac{f'}{f^2}=\frac{g'}{g^2} \,,
\end{equation}
where $f'=\frac{d f(Z)}{d Z}$ and $g'=\frac{d g(Y)}{d Y}$. Therefore, $\frac{f'}{f^2}=\frac{g'}{g^2}=k$, where $k$ is an arbitrary constant, from which one obtains
\begin{equation} 
	f(Z)=-\frac{1}{k \,Z+C_1}\,,  \qquad
	g(Y)=-\frac{1}{k \,Y+C_2}\,, 
\end{equation}
where $C_1$ and $C_2$ are arbitrary constants. Consequently, we have 
\begin{equation} \label{eq:Theta and mu-StoP-Straight fibers-Case 2-Sub 1}  
	\tan \Theta=\frac{k \,Y+C_2}{k \,Z+C_1}\,, \qquad
	\mu=-\frac{1}{k \,Z+C_1}\, \cos \Theta \,. 
\end{equation}
Substituting \eqref{eq:Theta and mu-StoP-Straight fibers-Case 2-Sub 1}$_1$ into \eqref{eq:mu & nu-StoP-Straight fibers-Case 2-Sub 1-1}$_2$ gives us $(k \,Z+C_1) \,\nu_{,Y}-(k \,Y+C_2) \,\nu_{,Z}=0$, from which it is readily verified that $\nu$ is constant along the curves $(Y+\bar{C}_2)^2+(Z+\bar{C}_1)^2=\mathrm{constant}$, where $\bar{C}_1=\frac{C_1}{k}$ and $\bar{C}_2=\frac{C_2}{k}$. Thus, we can consider $\nu=\nu (R)$, where $R=\sqrt{(Y+\bar{C}_2)^2+(Z+\bar{C}_1)^2}$, and
\begin{equation} 
	Z+\bar{C}_1= R \, \cos \Theta\,,  \qquad
	Y+\bar{C}_2= R \, \sin \Theta\,. 
\end{equation}
Therefore, $\mathbf{F}$ is expressed as
\begin{equation}
	\mathbf{F}= \begin{bmatrix}
	\cos \Phi & 0 & 0   \\
	\sin \Phi & h_{,R} \, \sin \Theta& h_{,R} \,\cos \Theta \\
	0 &z_{,Y}&-\tan \Theta \,z_{,Y}  \\
\end{bmatrix} \,,
\end{equation}
which is a special form of \eqref{eq:Deformation grad-StoP-Straight fibers-Case 1-lambda 1}. We can also write the corresponding deformation as
\begin{equation} 
	x(X)=\int^{X}_{X_0} {\cos \Phi (\xi) } \,d \xi +C_3\,,  \qquad 
	y(X,R)=\int^{X}_{X_0} {\sin \Phi (\xi) } \,d \xi +h(R)\,, \qquad
	z(Y,Z)=C_4 \, \Theta +C_5\,,
\end{equation}
where $C_3$, $C_4$ and $C_5$ are constants.
For $k\neq 0$, the resulting universal deformations belong to Family $X_1$. When $k=0$, the angle $\Theta$ is constant, and the resulting universal deformations belong to Family $X_2$. Thus, neither case yields new universal deformations.

So far, it has been assumed that neither $h_{,Y}$ nor $h_{,Z}$ is zero. However, based on \eqref{eq:h-StoP-Straight fibers-Case 2-Sub 1-1}, if $h_{,Y}=0$, then $z_{,Z}=0$ (note that $h_{,Y}=h_{,Z}=0$ is inadmissible because $\det \mathbf{F}=0$) and we get
\begin{equation} \label{eq:Deformation grad-StoP-Straight fibers-Case 2-Sub 1-3}
	\mathbf{F}=\begin{bmatrix}
	\cos \Phi & 0 & 0  \\
	\sin \Phi &  0& h_{,Z}\\
	0 &z_{,Y}& 0\\
\end{bmatrix} \,.
\end{equation}
Similarly, if $h_{,Z}=0$, then $z_{,Y}=0$ and the deformation gradient is expressed as
\begin{equation} \label{eq:Deformation grad-StoP-Straight fibers-Case 2-Sub 1-4}
	\mathbf{F}=\begin{bmatrix}
	\cos \Phi & 0 & 0  \\
	\sin \Phi &  h_{,Y}& 0\\
	0 &0&z_{,Z}\\
\end{bmatrix} \,.
\end{equation}
It is clear that both \eqref{eq:Deformation grad-StoP-Straight fibers-Case 2-Sub 1-3} and \eqref{eq:Deformation grad-StoP-Straight fibers-Case 2-Sub 1-4} are special cases of \eqref{eq:Deformation grad-StoP-Straight fibers-Case 1-lambda 2-2}, and thus are not new universal deformations.

We have established that there are no new universal deformations associated with the case  $x_{,Y}=x_{,Z}=0$. Following an almost identical approach, one can readily prove that the deformations corresponding to the case $y_{,Y}=y_{,Z}=0$ are analogously subsets of \textit{Family $X_1$} or \textit{Family $X_2$} deformations.

\paragraph{Universal deformations when $x_{,Y}=z_{,Z}=0$ and $x_{,Z}=y_{,Z}=0$.}
In the case $x_{,Y}=z_{,Z}=0$, \eqref{eq:Blockdiagonal-Cond-StoP-Straight fibers}$_2$ implies that $y_{,Y}=0$ and hence
\begin{equation} \label{eq:Deformation grad-StoP-Straight fibers-Case 2-Sub 2-1}
\mathbf{F}=\begin{bmatrix}
	x_{,X} & 0 & x_{,Z}  \\
	y_{,X} & 0& y_{,Z}\\
	0 &z_{,Y}& 0\\
\end{bmatrix} \,.
\end{equation}
The universality constraint \eqref{eq:Universality-Constraints-StoP-1} is satisfied if and only if $\frac{\partial{z_{,Y}}}{\partial{z}}=z_{,YY} \, \frac{\partial{Y}}{\partial{z}}=0$, which ultimately yields $z=C_1 \,Y+C_2$, where $C_1$ and $C_2$ are constants. 

Now let us assume that $x_{,Z}=y_{,Z}=0$. 
In this case, \eqref{eq:Blockdiagonal-Cond-StoP-Straight fibers}$_1$ and \eqref{eq:Blockdiagonal-Cond-StoP-Straight fibers}$_2$ give us
\begin{equation} \label{eq:Auxillary Eq-StoP-Straight fibers-Case 2-Sub 2-1-1}
	x_{,Y} \,z_{,Y}=0 \,, \qquad y_{,Y} \,z_{,Y}=0\,.
\end{equation}
When $z_{,Y}\ne0$, \eqref{eq:Auxillary Eq-StoP-Straight fibers-Case 2-Sub 2-1-1}$_1$ and \eqref{eq:Auxillary Eq-StoP-Straight fibers-Case 2-Sub 2-1-1}$_2$ are satisfied only if $x_{,Y}=y_{,Y}=0$. Then, the deformation gradient is written as
\begin{equation}
	\mathbf{F}=\begin{bmatrix}
	x_{,X} & 0&0 \\
	y_{,X} & 0& 0\\
	0 &z_{,Y} & z_{,Z}
\end{bmatrix}\,,
\end{equation}
which is inadmissible because $\det \mathbf{F}=0$. Thus, in this case, the only admissible solution satisfying \eqref{eq:Blockdiagonal-Cond-StoP-Straight fibers}$_1$ and \eqref{eq:Blockdiagonal-Cond-StoP-Straight fibers}$_2$ is $z_{,Y}=0$. The deformation gradient is represented by
\begin{equation} \label{eq:Deformation grad-StoP-Straight fibers-Case 2-Sub 2-2}
\mathbf{F}=\begin{bmatrix}
	x_{,X} & x_{,Y} & 0  \\
	y_{,X} &  y_{,Y}& 0\\
	0 &0& z_{,Z}\\
\end{bmatrix} \,.
\end{equation}
The constraint \eqref{eq:Universality-Constraints-StoP-1} holds if and only if $\frac{\partial{z_{,Z}}}{\partial{z}}=z_{,ZZ} \,\frac{\partial{Z}}{\partial{z}}=0$, which gives $z_{,ZZ}=0$. Thus, $z=C_1 \,Z+C_2$, where $C_1$ and $C_2$ are constants. It can be seen that both \eqref{eq:Deformation grad-StoP-Straight fibers-Case 2-Sub 2-1} and \eqref{eq:Deformation grad-StoP-Straight fibers-Case 2-Sub 2-2} are equivalent to \eqref{eq:Deformation grad-StoP-Straight fibers-Case 1-lambda 2-2}.

In summary, we have shown that 
\begin{equation} 
\textit{Family}~X_1:\quad
\begin{dcases}
x=\displaystyle\int_{X_0}^{X}\cos\Phi(\xi,R)\,d\xi+G(R)\,,\\[2mm]
y=\displaystyle\int_{X_0}^{X}\sin\Phi(\xi,R)\,d\xi+H(R)\,,\\[2mm]
z=C_3\,\Theta+C_4\,,
\end{dcases}
\end{equation}
and 
\begin{equation} 
	\textit{Family}~X_2:\quad
	\begin{dcases}
	x=\displaystyle\int_{X_0}^{X}\cos\Phi(\xi,Y)\,d\xi+G(Y)\,,\\[2mm]
	y=\displaystyle\int_{X_0}^{X}\sin\Phi(\xi,Y)\,d\xi+H(Y)\,,\\[2mm]
	z=\bar C\,Z+\bar C_2\,,
	\end{dcases}
\end{equation}
are the only families of universal deformations that map straight inextensible fibers in the undeformed configuration, parallel to the $X$-axis, to planar curves of nonzero curvature, when two principal invariants are functionally independent. Note that $\Phi$, $G$ and $H$ are some smooth functions, $\Phi_{,X}\ne0$, and $C_3$, $C_4$, $\bar{C}$ and $\bar{C}_2$ are constants. In addition, $R=\sqrt{(Y+C_2)^2+(Z+C_1)^2}$ and $\Theta=\arctan\left(\frac{Y+C_2}{Z+C_1}\right)$.

\subsection{Cylindrically radial fibers in the reference configuration}
\label{sec:Plannar curves-Cylindrically radial fibers}

Let us consider cylindrical coordinates $\left(R,\Theta,Z\right)$ in the reference configuration and Cartesian coordinates $\left(x,y,z\right)$ in the current configuration. Following the same approach as in the previous section, this section investigates universal deformations that map inextensible straight fibers, lying in planes orthogonal to the cylinder axis and oriented radially in each cross-section, into planar curves with non-vanishing curvature.

The unit tangent vector to the fibers in the undeformed body is described by $\mathbf{N}=\frac{\partial}{\partial{R}}$. Similar to the previous section, we assume that the deformed fibers lie in planes of constant $z$. This leads to $\frac{\partial{z}}{\partial{R}}=0$, and thus $z=z(\Theta,Z)$. The universality constraints read
\begin{empheq}[left={\empheqlbrace }]{align} 
	&\operatorname{div} \mathbf{b}^\sharp=\beta_1 \, \mathbf{n} +\beta_2 \, \mathbf{n}_{,R} \,,  
	\label{eq:Universality-Constraints-StoP-Radial-1} \\
	&\operatorname{div} \mathbf{c}^\sharp=\gamma_1\, \mathbf{n}+\gamma_2\, \mathbf{n}_{,R} \,, 
	\label{eq:Universality-Constraints-StoP-Radial-2} \\ 
	&\nabla I_{i}= \lambda_{i} \,\mathbf{n}+ \kappa_{i} \,\mathbf{n}_{,R} \,, \quad\qquad i=1,2,3\,,
	\label{eq:Universality-Constraints-StoP-Radial-3}\\ 
	&\mathbf{b} \cdot \nabla I_{i}= \xi_{i} \,\mathbf{n}+\nu_{i} \,\mathbf{n}_{,R}\,, \qquad i=1,2,3\,, 
	\label{eq:Universality-Constraints-StoP-Radial-4}\\ 
	&\mathbf{c} \cdot \nabla I_{i}= \eta_{i} \,\mathbf{n}+\chi_{i} \,\mathbf{n}_{,R} \,, \qquad i=1,2,3\,, 
	\label{eq:Universality-Constraints-StoP-Radial-5}
\end{empheq}
where $\beta_1 $, $\beta_2$, $\gamma_1$, $\gamma_2$, $\lambda_{i}$, $\kappa_{i} $, $\xi_{i}$, $\nu_{i}$, $\eta_{i} $ and $\chi_{i} $ are scalar functions and $\mathbf{n}=\mathbf{F} \mathbf{N}$. We assume that two principal invariants of the right Cauchy--Green tensor are functionally independent. Since $\mathbf{n}_{,R}=\nabla_{\mathbf{n}} \mathbf{n}$ lies in planes of constant $z$, the universality constraints imply that $\mathbf{b}$ has a block-diagonal form. Similar to the approach discussed in the previous section, we consider the cylindrical surfaces $R=\operatorname{constant}$ as a two-dimensional foliation of the reference configuration. The deformation then maps this foliation to another foliation covering the deformed body. Assume that each cylinderical surface $R=\operatorname{constant}$ is mapped to a smooth surface parametrized by the vector $\mathbf{r} (\Theta,Z)$. The unit normal vector to the deformed surface is then determined as
\begin{equation}  \label{eq:Normal to surfce-StoP-Radial}
	\bar{\mathbf{n}}=\frac{\mathbf{r}_{,\Theta} \times \mathbf{r}_{,Z}}{\lVert \mathbf{r}_{,\Theta} 
	\times \mathbf{r}_{,Z}  \rVert_{\mathbf{g}}}= \left( \bar{n}_x , \bar{n}_y, \bar{n}_z\right) \,.
\end{equation}
The Finger deformation tensor in components reads $b^{ij}=F^i{}_A \,F^j{}_B \,G^{AB}$, where $\mathbf{G}=\operatorname{diag}(1,R^2,1)$ is the metric tensor of the reference configuration. Thus, the conditions $b^{13}=b^{23}=0$ yield
\begin{equation} \label{eq:Blockdiagonal-Cond-StoP-Radial}
	\frac{x_{,\Theta} \,z_{,\Theta}}{R^2}+x_{,Z} \,z_{,Z}=0 \,, \qquad
	\frac{y_{,\Theta} \,z_{,\Theta}}{R^2}+y_{,Z} \,z_{,Z}=0 \,.
\end{equation}
First, assume that $x_{\Theta} \ne 0$. We may calculate $z_{,\Theta}$ from \eqref{eq:Blockdiagonal-Cond-StoP-Radial}$_1$ as
\begin{equation}  \label{eq:z,Theta-StoP-Radial}
	z_{,\Theta}=-\frac{x_{,Z} \,z_{,Z}}{x_{,\Theta}} \,R^2\,,
\end{equation}
and then substitute it into \eqref{eq:Blockdiagonal-Cond-StoP-Radial}$_2$ to obtain
\begin{equation}  \label{eq:Blockdiagonal-Result-StoP-Radial-1}
	z_{,Z} \,(x_{,\Theta} \,y_{,Z}-x_{,Z} \,y_{,\Theta})=0 \,.
\end{equation}
Note that when $x_{,\Theta} \ne 0$, if $z_{,Z}=0$, then \eqref{eq:Blockdiagonal-Cond-StoP-Radial}$_1$ implies that $z_{,\Theta}=0$. This results in $\det \mathbf{F}=0$ which is inadmissible. Thus, it follows from \eqref{eq:Blockdiagonal-Result-StoP-Radial-1} that $x_{,\Theta} \,y_{,Z}-x_{,Z} \,y_{,\Theta}=0$. In addition, from \eqref{eq:Normal to surfce-StoP-Radial}, $\bar{n}_z$ is obtained to be $x_{,\Theta} \,y_{,Z}-x_{,Z} \,y_{,\Theta}$. This means that $\bar{n}_z=0$, and consequently $\bar{\mathbf{n}}$, $\bar{\mathbf{n}}_{,\Theta}$ and $\bar{\mathbf{n}}_{,Z}$ all lie in $z=\operatorname{constant}$ planes. In fact, each deformed surface has zero Gaussian curvature, and hence the deformed body can be viewed as a family of generalized cylindrical surfaces whose generating lines are parallel to the $z$-axis. This implies that for each $R=\operatorname{constant}$ surface, there is a nontrivial function $F$ such that $F\left(x(\Theta,Z),y(\Theta,Z)\right)=0$, and thus
\begin{equation}  \label{eq:Blockdiagonal-Result-StoP-Radial-2}
	\begin{vmatrix}
	x_{,\Theta} & y_{,\Theta} \\
	x_{,Z} & y_{,Z} \\
 \end{vmatrix} =0 \,.
\end{equation}
Furthermore, $x$ and $y$ are parameterized by an independent function $\alpha (R,\Theta,Z)$. As in the previous section, the analysis is divided into two cases. Case 1 deals with the following solution satisfying \eqref{eq:Blockdiagonal-Result-StoP-Radial-2}: 
\begin{equation} \label{eq:Blockdiagonal-Result-StoP-Radial-3}
	x_{,\Theta}= \lambda (R,\Theta,Z) \, x_{,Z} \,,  \qquad
	y_{,\Theta}= \lambda (R,\Theta,Z) \, y_{,Z}  \,,
\end{equation}
where $x_{,\Theta}\ne 0$, $y_{,\Theta} \ne 0$, and $\lambda (R,\Theta,Z) \ne 0 $ is a scalar function. The cases $x_{,Z}=y_{,Z}=0$ and $y_{,\Theta}=y_{,Z}=0$ together with $x_{,\Theta}=0$ are investigated in Case 2.

\subsubsection{Universal deformations associated with Case 1}

Consider the general form of the deformation in this case:
\begin{equation}  \label{eq:Deformation-StoP-Radial-Case 1-1}
	x=x \left(R,\alpha \right) \,, \qquad y=y \left(R,\alpha  \right)  \,, \qquad z=z \left(\Theta,Z \right) \,,
\end{equation}
where $\alpha (R,\Theta,Z)$ is a parameter. Inserting \eqref{eq:Deformation-StoP-Radial-Case 1-1} into \eqref{eq:Blockdiagonal-Result-StoP-Radial-3} gives us
\begin{equation} \label{eq:alpha-Relation-StoP-Radial-Case 1}
	\alpha _{,\Theta}= \lambda (R,\Theta,Z) \,\alpha _{,Z} \,.
\end{equation}
If one substitutes $x_{,\Theta}=x_{,\alpha} \,\alpha_{,\Theta}$ and $x_{,Z}=x_{,\alpha} \,\alpha_{,Z}$ into \eqref{eq:Blockdiagonal-Cond-StoP-Radial}$_1$, and then uses \eqref{eq:alpha-Relation-StoP-Radial-Case 1}, the following relation is derived
\begin{equation} \label{eq:z-Relation-StoP-Radial-Case 1}
	z_{,Z}=-\frac{\lambda}{R^2} \,z_{,\Theta}\,.
\end{equation}
Since $z$ is a function of $\Theta$ and $Z$ only, it follows from \eqref{eq:z-Relation-StoP-Radial-Case 1} that there exists a function $\bar{\lambda} (\Theta,Z)$ such that
\begin{equation} \label{eq:lambda and barlambda-Relation-StoP-Radial-Case 1}
	\lambda(R,\Theta,Z)=R^2 \,\bar{\lambda} (\Theta,Z)\,.
\end{equation}
Using the above relations, one obtains
\begin{equation}
	\mathbf{F}=\begin{bmatrix}
	x_{,R} & \bar{\lambda} \,R^2 \, \,x_{,\alpha} \,\alpha_{,Z} & x_{,\alpha} \,\alpha_{,Z}   \\
	y_{,R} & \bar{\lambda} \,R^2 \, \,y_{,\alpha} \,\alpha_{,Z} & y_{,\alpha} \,\alpha_{,Z}\\
	0 &z_{,\Theta}&-\bar{\lambda} \,z_{,\Theta}  \\
\end{bmatrix} \,,
\end{equation}
and
\begin{equation} 
	\mathbf{b}^\sharp= \begin{bmatrix}
	\left(x_{,R} \right)^2+\left(x_{,\alpha} \,\alpha_{,Z} \right)^2 \,\left(1+R^2 \,\bar{\lambda}^2 \right)  
	&x_{,R} \,y_{,R}+x_{,\alpha} \,y_{,\alpha}\left(\alpha_{,Z} \right)^2 \,\left(1+R^2 \,\bar{\lambda}^2 \right) 
	& 0   \\
	x_{,R} \,y_{,R} +x_{,\alpha} \,y_{,\alpha}\left(\alpha_{,Z} \right)^2 \,\left(1+R^2 \,\bar{\lambda}^2 \right) 
	&   \left(y_{,R} \right)^2+\left(y_{,\alpha} \,\alpha_{,Z} \right)^2 \,\left(1+R^2 \,\bar{\lambda}^2 \right)   
	& 0 \\
	0 & 0& \left(z_{,\Theta}\right)^2\,\left(\dfrac{1}{R^2}+\bar{\lambda}^2 \right)   \\
\end{bmatrix} \,.
\end{equation}
In addition, we have
\begin{equation} 
	\frac{\partial{R}}{\partial{z}}=0 \,, \qquad \frac{\partial{Z}}{\partial{z}}
	=-\bar{\lambda} \,R^2 \,\frac{\partial{\Theta}}{\partial{z}} \,.
\end{equation}
The universality constraint \eqref{eq:Universality-Constraints-StoP-Radial-1}, which is equivalent to $\frac{\partial{b^{zz}}}{\partial{z}}=0$, then reduces to
 \begin{equation} 
	\frac{\partial{}}{\partial {\Theta}} \,\left[\left(z_{,\Theta}\right)^2\,\left(\frac{1}{R^2}
	+\bar{\lambda}^2 \right)\right]-\bar{\lambda} \,R^2 \,\frac{\partial{}}{\partial {Z}} 
	\,\left[\left(z_{,\Theta}\right)^2\,\left(\frac{1}{R^2}+\bar{\lambda}^2 \right)\right]=0 \,,
\end{equation}
which can be further simplified to read
 \begin{equation} \label{eq:Blockdiagonal-Result-StoP-Radial-6}
	\frac{z_{,\Theta \Theta}}{R^2}-\bar{\lambda}^2 \, \left( \bar{\lambda} \,z_{,\Theta Z} 
	+\bar{\lambda}_{,Z} \, z_{,\Theta}\right) \,R^2 +\bar{\lambda} 
	\, \left(\bar{\lambda} \,z_{,\Theta \Theta}+\bar{\lambda}_{,\Theta}  \,z_{,\Theta}-z_{,\Theta Z} \right)=0\,.
\end{equation}
Eq. \eqref{eq:Blockdiagonal-Result-StoP-Radial-6} holds if and only if the coefficient of each power of $R$ vanishes, i.e., 
\begin{equation} 
	z_{,\Theta \Theta}=0\,, \qquad \bar{\lambda}^2 \, \left( \bar{\lambda} \,z_{,\Theta Z} 
	+\bar{\lambda}_{,Z} \, z_{,\Theta}\right)=0 \,, \qquad 
	\bar{\lambda} \, \left(\bar{\lambda} \,z_{,\Theta \Theta}
	+\bar{\lambda}_{,\Theta}  \,z_{,\Theta}-z_{,\Theta Z} \right)=0\,.
\end{equation}
Upon some simplifications, one obtains the following constraints
\begin{equation} \label{eq:z,Theta-StoP-Radial-Case 1}  
	z_{,\Theta \Theta}=0 \,,  \qquad
	\left(\bar{\lambda} \,z_{,\Theta} \right)_{,Z}=0 \,, \qquad
	\bar{\lambda}_{,\Theta}  \,z_{,\Theta}-z_{,\Theta Z}=0\,. 
\end{equation}
From \eqref{eq:z,Theta-StoP-Radial-Case 1}$_1$, it follows that $z_{,\Theta}=f(Z)$, where $f$ is a function of $Z$. Substituting this into \eqref{eq:z,Theta-StoP-Radial-Case 1}$_2$ yields
\begin{equation} \label{eq:lambdabar-StoP-Radial-Case 1-1}
	\bar{\lambda}=\frac{g(\Theta)}{f(Z)} \,,
\end{equation} 
where $g$ is a function of $\Theta$. Upon substitution of \eqref{eq:lambdabar-StoP-Radial-Case 1-1} into \eqref{eq:z,Theta-StoP-Radial-Case 1}$_3$, one obtains $\frac{d g(\Theta)}{d \Theta}=\frac{d f(Z)}{d Z}$ which implies that $\frac{d g(\Theta)}{d \Theta}=C$ and $\frac{d f(Z)}{d Z}=C$, where $C$ is a constant. Therefore,
\begin{equation} \label{eq:lambdabar-StoP-Radial-Case 1-2}
	g(\Theta)=C \,\Theta +C_1\,, \qquad f(Z)=C \,Z +C_2\,, \qquad
	\bar{\lambda}=\frac{C \,\Theta +C_1}{C \,Z +C_2}\,,
\end{equation} 
where $C_1$ and $C_2$ are constants. It then follows that
\begin{equation} \label{eq:z-StoP-Radial-Case 1-1}
	z=C \,\Theta \,Z+C_2 \,\Theta+h(Z)\,,
\end{equation}
where $h$ is a function of $Z$ to be determined. Substituting \eqref{eq:z-StoP-Radial-Case 1-1}, \eqref{eq:lambdabar-StoP-Radial-Case 1-2}$_3$ and \eqref{eq:lambda and barlambda-Relation-StoP-Radial-Case 1} into \eqref{eq:z-Relation-StoP-Radial-Case 1} gives us 
\begin{equation} 
	C \,\Theta +\frac{d h(Z)}{d Z}=-C \,\Theta -C_1\,, 
\end{equation}
which results in
\begin{equation}
	C=0\,, \qquad h(Z)=-C_1 \,Z+C_3\,, 
\end{equation}
where $C_3$ is a constant. Therefore,
\begin{equation} \label{eq:lambda and lambdabar-StoP-Radial-Case 1}
	z=-C_1 \,Z+C_2 \,\Theta+C_3\,, \qquad
	\bar{\lambda}=\bar{C}\,,  \qquad \lambda=\bar{C} \,R^2\,,
\end{equation} 
where $\bar{C}=\frac{C_1}{C_2}$ .

Now consider \eqref{eq:alpha-Relation-StoP-Radial-Case 1}, \eqref{eq:lambda and lambdabar-StoP-Radial-Case 1}$_2$ and \eqref{eq:lambda and lambdabar-StoP-Radial-Case 1}$_3$. One can see that $\alpha_{,\Theta}=\bar{C}\,R^2 \,\alpha_{,Z}$. It is straightforward to show that on each deformed surface corresponding to the reference surface $R=\operatorname{constant}$, $\alpha$ is constant along the curve $\bar{C} \,R^2 \,\Theta+Z=\operatorname{constant}$. Thus, $\alpha (R,\Theta,Z)$ is a function of $\bar{C} \,R^2 \,\Theta+Z^2$ and hence, without loss of generality, we choose
\begin{equation} \label{eq:alpha-StoP-Radial-Case 1}
	\alpha (R,\Theta,Z)=\bar{C} \,R^2 \,\Theta+Z\,.
\end{equation} 
Thus,
\begin{equation}  
	x_{,R}=\left(\frac{\partial{x}}{\partial{R}} \right)_\alpha+2 \,R \,\bar{C} \,\Theta \,x_\alpha \,,  \qquad
	y_{,R}=\left(\frac{\partial{y}}{\partial{R}} \right)_\alpha+2 \,R \,\bar{C} \,\Theta \,y_\alpha \,, 
\end{equation}
where $\left(\frac{\partial{x}}{\partial{R}} \right)_\alpha$ and $\left(\frac{\partial{y}}{\partial{R}} \right)_\alpha$ are the partial derivatives of $x$ and $y$ with respect to $R$, respectively, with $\alpha$ held constant. From the inextensibility condition $
\left(x_{,R} \right)^2 +\left(y_{,R} \right)^2=1$,
and using \eqref{eq:alpha-StoP-Radial-Case 1}, one obtains
\begin{equation}  \label{eq:M relation-StoP-Radial-Case 1}
	F^2+G^2-\frac{4}{R} \,(F \,x_\alpha+G \,y_\alpha) \,Z+\frac{4}{R^2} \, 
	\left[(x_{,\alpha})^2+(y_{,\alpha})^2 \right] \,Z^2=1 \,,
\end{equation} 
where
\begin{equation}  
	F(\alpha,R)=\left(\dfrac{\partial{x}}{\partial{R}} \right)_\alpha+\dfrac{2 \,\alpha \,x_{,\alpha}}{R} \,, \qquad
	G(\alpha,R)=\left(\dfrac{\partial{y}}{\partial{R}} \right)_\alpha+\dfrac{2 \,\alpha \,y_{,\alpha}}{R}\,.
\end{equation} 

The triple $(R,\alpha,Z)$ may be regarded as independent coordinates because the mapping $(R,\Theta,Z) \mapsto (R,\alpha,Z)$ is invertible whenever $\bar{C} \ne 0$. Therefore, \eqref{eq:M relation-StoP-Radial-Case 1} holds if $x_{,\alpha}=y_{,\alpha}=0$, which means that $x=x(R)$ and $y=y(R)$. As a result, there is no admissible universal deformation associated with this case.

\subsubsection{Universal deformations associated with Case 2}

In this section, the universal deformations associated with the cases $x_{,Z}=y_{,Z}=0$, $y_{,\Theta}=y_{,Z}=0$, and $x_{,\Theta}=0$ are investigated.

\paragraph{Universal deformations when $x_{,Z}=y_{,Z}=0$.} In this case, the only admissible solution satisfying \eqref{eq:Blockdiagonal-Cond-StoP-Radial}$_1$ and \eqref{eq:Blockdiagonal-Cond-StoP-Radial}$_2$ is $z_{,\Theta}=0$. Thus, the deformation is described by
\begin{equation}
	x=x(R,\Theta) \,,  \qquad 
	y =y(R,\Theta)\,, \qquad z=z(Z) \,.
\end{equation}
The constraint \eqref{eq:Universality-Constraints-StoP-Radial-1}, which is equivalent to $\frac{\partial{b^{zz}}}{\partial{z}}=0$, yields $z_{,ZZ}=0$. Hence, $z=C_1 \,Z +C_2$, where $C_1$ and $C_2$ are constants.

We take the inextensibility condition into account to define the \textit{Family $S_4$ Universal Deformations} by
\begin{equation} \label{eq:Deformation-StoP-Radial-Case 2-Sub 1-2}
\begin{dcases}
	x=\int^{R}_{R_0} {\cos \Phi (\xi,\Theta) } \,d \xi +G(\Theta) \,,  \\[2mm]
	y =\int^{R}_{R_0} {\sin \Phi (\xi,\Theta) } \,d \xi+H(\Theta)\,, \\[2mm]
	z=C_1 \,Z +C_2 \,, 
\end{dcases}
\end{equation}
where $\Phi$, $G$, and $H$ are sufficiently smooth functions such that $\Phi_{,R} \ne 0$ and $J>0$ (recall that $(R,\Theta,Z)$ are cylindrical coordinates in the reference configuration). The deformation gradient then reads
\begin{equation} \label{eq:Deformation grad-StoP-Radial-Case 2-Sub 1}
	\mathbf{F}= \begin{bmatrix}
	\cos \Phi &x_{,\Theta}& 0  \\[2mm]
	\sin \Phi& y_{,\Theta}& 0\\
	0 &0&C_1 \\
\end{bmatrix}  \,.
\end{equation}
It can be verified that the other constraints are satisfied. Using cylindrical coordinates $(r,\theta,z)$ in the current configuration, the \textit{Family $S_4$ Universal Deformations} can be rewritten as
\begin{equation} 
	r=r(R,\Theta) \,, \qquad
	\theta=\theta(R,\Theta) \,, \qquad
	z=C_1 \,Z+C_2 \,,
\end{equation}
subject to the inextensibility condition $r_{,R}^2+r^2 \,\theta_{,R}^2=1$.

\begin{figure}[t!]
\centering
\includegraphics[width=0.75\textwidth]{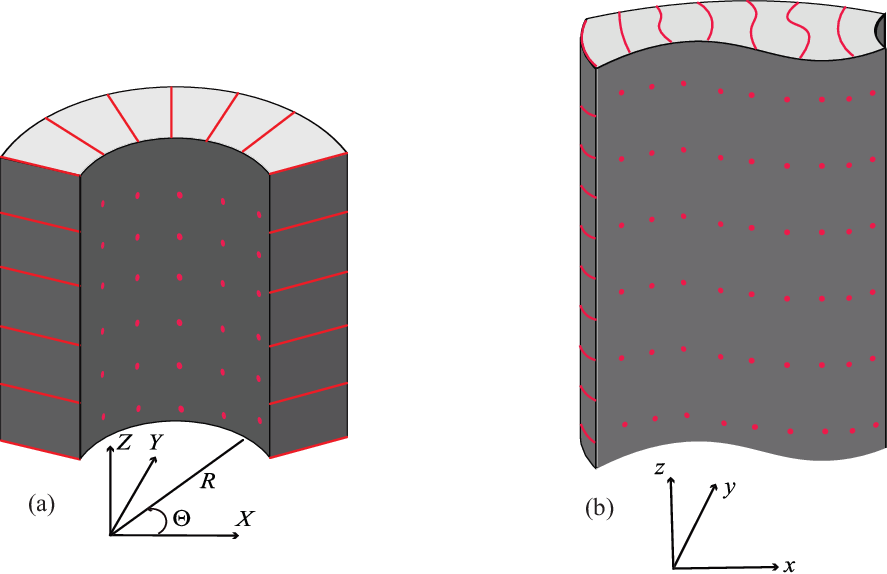}
\vspace*{0.20in}
\caption{A schematic of the Family $S_4$ universal deformations. (a) Undeformed configuration: a cylindrical sector reinforced by a family of inextensible fibers distributed in the radial direction. (b) Deformed configuration: the cylindrical sector undergoes a generalized plane deformation consisting of an in-plane deformation in horizontal $Z=\operatorname{constant}$ planes and a uniform uniaxial stretch in the $Z$-direction. The in-plane deformation maps the straight fibers into planar curves that lie in planes of constant $z$.}
\label{Fig:R-plane-deformation}
\end{figure}

Similar to Family $X_2$, Family $S_4$ of universal deformations is an in-plane deformation in the horizontal $Z=\operatorname{constant}$ planes accompanied by a uniform stretch along the $Z$-axis. As illustrated in Fig.~\ref{Fig:R-plane-deformation}, the deformation bends the straight radial fibers in $Z=\operatorname{constant}$ planes into planar curves.

\paragraph{Universal deformations when $y_{,\Theta}=y_{,Z}=0$.} In this case $y=y(R)$. The inextensibility condition then results in
\begin{equation} 
	x=\int^{R}_{R_0} {\cos \Phi (\xi) } \,d \xi +G(\Theta,Z)\,,  \qquad y =\int^{R}_{R_0} {\sin \Phi (\xi) } \,d \xi\,,
\end{equation}
where $G$ is a sufficiently smooth function. It can be shown that \eqref{eq:Blockdiagonal-Cond-StoP-Radial}$_1$ holds either when $G_{,Z}=z_{,\Theta}=0$ or when $G_{,\Theta}=z_{,Z}=0$. In the former, we have 
\begin{equation}
	\mathbf{F}= \begin{bmatrix}
	\cos \Phi (R)& G_{,\Theta}&0 \\
	\sin \Phi(R)&  0& 0\\
	0 &0&z_{,Z}\\
\end{bmatrix} \,,
\end{equation}
which after applying the constraint \eqref{eq:Universality-Constraints-StoP-Radial-1}, becomes a special form of \eqref{eq:Deformation grad-StoP-Radial-Case 2-Sub 1}. For the latter case, the deformation gradient takes the following form
\begin{equation} \label{eq:Deformation grad-StoP-Radial-Case 2-Sub 2-2}
	\mathbf{F}= \begin{bmatrix}
	\cos \Phi (R)& 0&G_{,Z}\\
	\sin \Phi(R)&  0& 0\\
	0 &z_{,\Theta}&0\\
\end{bmatrix} \,,
\end{equation}
which will be shown to be a special case of \eqref{eq:Deformation grad-StoP-Radial-Case 2- Sub 3}.

\paragraph{Universal deformations when $x_{,\Theta}=0$.} In this case, \eqref{eq:Blockdiagonal-Cond-StoP-Radial}$_1$ and \eqref{eq:Blockdiagonal-Cond-StoP-Radial}$_2$ admit only two possibilities: (1) $x_{,\Theta}=x_{,Z}=0$, and (2) $x_{,\Theta}=y_{,\Theta}=z_{,Z}=0$. The first case is equivalent to the previous one, where $y_{,\Theta}=y_{,Z}=0$. Thus, we only investigate the second possibility. Let us consider the inextensibility constraint and write the deformation as follows
\begin{equation} 
	x=\int^{R}_{R_0} {\cos \Phi (\xi,Z) } \,d \xi +G(Z) \,,  \qquad 
	y =\int^{R}_{R_0} {\sin \Phi (\xi,Z) } \,d \xi+H(Z)\,, \qquad z=z(\Theta) \,,
\end{equation}
where $\Phi$, $G$ and $H$ are sufficiently smooth functions and $\Phi_{,R} \ne 0$. The constraint \eqref{eq:Universality-Constraints-StoP-Radial-1} requires that $\frac{\partial{b^{zz}}}{\partial{z}}=0$ which leads to $z_{,\Theta \Theta}=0$. Thus, $z=C_1 \,\Theta+C_2$, where $C_1$ and $C_2$ are constants. 

In conclusion, we define the \textit{Family $S_3$ Universal Deformations} as follows
\begin{equation} \label{eq:Deformation-StoP-Radial-Case 2- Sub 3-2}
\begin{dcases}
	x=\int^{R}_{R_0} {\cos \Phi (\xi,Z) } \,d \xi +G(Z) \,, \\[2mm]
	y =\int^{R}_{R_0} {\sin \Phi (\xi,Z) } \,d \xi+H(Z)\,, \\[2mm]
	z=C_1 \,\Theta+C_2 \,,  
\end{dcases}
\end{equation}
where $C_1$ and $C_2$ are constants, and $\Phi$, $G$ and $H$ are sufficiently smooth functions such that $\Phi_{,R} \ne 0$ and $J>0$. The deformation gradient is then expressed as
\begin{equation} \label{eq:Deformation grad-StoP-Radial-Case 2- Sub 3}
	\mathbf{F}= \begin{bmatrix}
	\cos \Phi & 0&x_{,Z}\\
	\sin \Phi&  0& y_{,Z}\\
	0 &C_1&0\\
\end{bmatrix}\,.
\end{equation}
We can also see that the deformation gradient \eqref{eq:Deformation grad-StoP-Radial-Case 2-Sub 2-2} is obtained from \eqref{eq:Deformation grad-StoP-Radial-Case 2- Sub 3} by taking $\Phi=\Phi(R)$ and $H=\operatorname{constant}$. Hence, the associated deformation is a subset of \textit{Family $S_3$} universal deformations.

\begin{figure}[t!]
\centering
\includegraphics[width=0.85\textwidth]{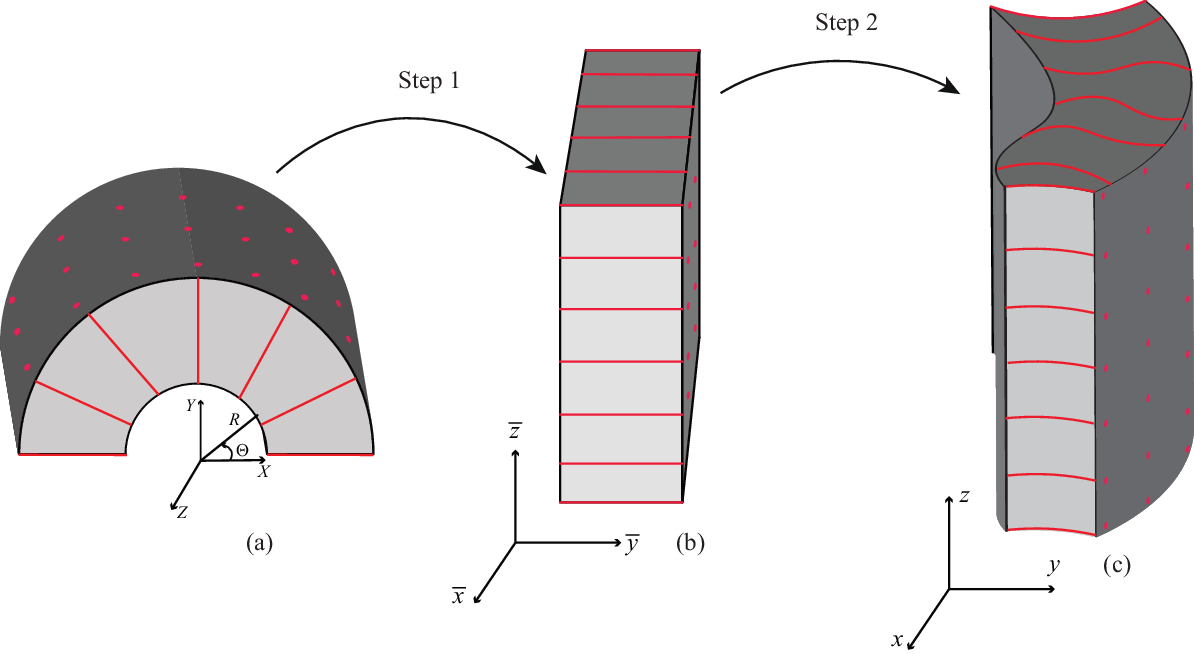}
\vspace*{0.20in}
\caption{A schematic of the Family $S_3$ universal deformations interpreted as the composition of two successive maps.
(a) Undeformed configuration: a cylindrical sector with inextensible fibers oriented in the radial direction in the $Z=\operatorname{constant}$ planes. 
(b) The cylindrical sector is straightened into a rectangular block (Step 1) such that each plane of constant $\Theta$ is mapped to a horizontal plane of constant $\bar{z}$.
(c) Deformed configuration: the resulting rectangular block is subjected to an in-plane deformation within the horizontal planes $z=\operatorname{constant}$ (Step 2), mapping the straight fibers into planar curves that lie in these planes.}
\label{Fig:R-straightening–plane-strain}
\end{figure}

The physical interpretation of the \textit{Family $S_3$ universal deformations} is the same as that used for \textit{Family $X_1$}. First, let us assume that a cylindrical sector with circular sections in the $Z=\operatorname{constant}$ planes, reinforced by a family of inextensible fibers in the radial direction, is straightened into a rectangular block. For instance, if we consider the following configuration as the undeformed body
\begin{equation} 
	\mathcal{B}=\Big\{R_i \leq R \leq R_o,\ 0 \leq \Theta \leq \pi,\ 	0 \leq Z \leq L \Big\} \,,
\end{equation}
where $R_i$, $R_o$, and $L$ are the inner radius, outer radius, and length of the sector, respectively, then the resulting rectangular block is given by 
\begin{equation} 
	\bar{\mathcal{B}}=\Big\{0 \leq \bar{x} \leq L,\ R_i \leq \bar{y} \leq R_o,\ 	
	C_4 \leq \bar{z} \leq C_4+C_3 \,\pi \Big\} \,,
\end{equation}
where $(\bar{x},\bar{y},\bar{z})$ are the coordinates on $\bar{\mathcal{B}}$. In the second step, an in-plane deformation is applied to the rectangular block in the $\bar{z}=\operatorname{constant}$ planes, mapping the straight radial fibers into planar curves. This interpretation is illustrated schematically in Fig.~\ref{Fig:R-straightening–plane-strain}.

In summary, we have shown that 
\begin{equation} 
	\textit{Family}~S_3:\quad
	\begin{dcases}
	x=\displaystyle\int_{R_0}^{R}\cos\Phi(\xi,Z)\,d\xi+G(Z)\,,\\[2mm]
	y=\displaystyle\int_{R_0}^{R}\sin\Phi(\xi,Z)\,d\xi+H(Z)\,,\\[2mm]
	z=C_1\,\Theta+C_2\,,
\end{dcases}
\end{equation}
and 
\begin{equation} 
	\textit{Family}~S_4:\quad
	\begin{dcases}
	x=\displaystyle\int_{R_0}^{R}\cos\Phi(\xi,\Theta)\,d\xi+G(\Theta)\,,\\[2mm]
	y=\displaystyle\int_{R_0}^{R}\sin\Phi(\xi,\Theta)\,d\xi+H(\Theta)\,,\\[2mm]
	z=C_1\,Z+C_2\,,
\end{dcases}
\end{equation}
are the only families of universal deformations that map straight inextensible fibers, which are cylindrically radial in each cross-section in the undeformed configuration, to planar curves of nonzero curvature, when two principal invariants are functionally independent. Note that $(R,\Theta,Z)$ are cylindrical coordinates in the reference configuration, $\Phi$, $G$ and $H$ are some smooth functions, $\Phi_{,R}\ne0$, and $C_1$ and $C_2$ are constants.

\subsection{The gradients of the principal invariants are mutually parallel}
\label{sec:Plannar curves-One independent I}

In this section, we investigate universal deformations for straight fibers parallel to the $X$-axis and straight cylindrically radial fibers in the undeformed body, assuming that $\nabla I_i, \,i=1,2,3$, are mutually parallel. As a result, the principal invariants can be expressed in terms of a single parameter, $\xi=\xi(x,y)$:
\begin{equation} 
	I_i= I_i (\xi) \,, \qquad  i=1,2,3 \,.
\end{equation}
Note that since $\mathbf{n}$ and $\nabla_{\mathbf{n}} \mathbf{n}$ lie in $z=\operatorname{constant}$ planes, the parameter $\xi$ is a function of $x$ and $y$. Let us introduce the orthonormal frame $\{\mathbf{e}_\xi,\mathbf{e}_\eta,\mathbf{e}_z\}$, where $\mathbf{e}_\xi=\mathbf{e}_\xi(\xi)$ is a unit vector parallel to $\nabla I_i (\xi)$:
\begin{equation} 
	\mathbf{e}_\xi(\xi)=\frac{\nabla I_i({\xi})}{\lVert \nabla I_i({\xi}) \rVert_{\mathbf{g}}}\,,
\end{equation}
and $\mathbf{e}_\eta$ is a unit vector that lies in the planes $z=\operatorname{constant}$ and is orthogonal to $\mathbf{e}_\xi$ at each point in the current configuration. The constraint \eqref{eq:Universality-Constraints-StoP-G-3} implies that $\mathbf{e}_z \cdot \mathbf{b} \cdot \nabla I_i=0$. From $\nabla I_i=I_{i,\xi} \,\mathbf{e}_\xi$, one concludes that $b^{z \xi}=0$ in the frame $\{\mathbf{e}_\xi,\mathbf{e}_\eta,\mathbf{e}_z\}$. By a similar argument, $\mathbf{e}_z \cdot \mathbf{c} \cdot \nabla I_i=0$ gives us $c_{z \xi}=0$, which implies that either $b^{\eta \xi}=0$ or $b^{z \eta}=0$. Thus, we consider two cases: (i) $b^{\eta \xi}=b^{z \xi}=0$, and (ii) $b^{z \eta}=b^{z \xi}=0$. When $b^{z \eta}=b^{z \xi}=0$, $\mathbf{b}^\sharp$ is written in the following block-diagonal form
\begin{equation} 
	\mathbf{b}^\sharp= \begin{bmatrix}
	b^{\xi \xi}&b^{\xi \eta}&0\\
	b^{\xi \eta}& b^{\eta \eta}& 0\\
	0 &0&b^{zz}\\
	\end{bmatrix}  \,,
\end{equation}
which implies that $\mathbf{e}_z$ is an eigenvector of $\mathbf{b}^\sharp$. It then clearly follows that $\mathbf{b}^\sharp$ is also block-diagonal in the frame $\{\mathbf{e}_x,\mathbf{e}_y,\mathbf{e}_z\}$, i.e., $b^{xz}=b^{yz}=0$. The universal deformations corresponding to this case were obtained in the previous sections. Therefore, we need only consider the case $b^{\eta \xi}=b^{z \xi}=0$.

Let us assume that $b^{\eta \xi}=0$. Thus, the Finger deformation tensor takes the following block-diagonal form
\begin{equation} 
	\mathbf{b}^\sharp=\begin{bmatrix}
	b^{\xi \xi}&0&0\\
	0& b^{\eta \eta}& b^{\eta z}\\
	0 & b^{\eta z}&b^{zz}\\
\end{bmatrix}\,.
\end{equation}
As a result, $\nabla I_i\,, i=1,2,3$, are eigenvectors of $\mathbf{b}$, and $\mathbf{b}^\sharp$ admits the following spectral decomposition
\begin{equation} \label{eq:b-Spectral decopm-StoP-Parallel I_i}
	\mathbf{b}^\sharp= \Lambda_1 \,\mathbf{e}_\xi \otimes \mathbf{e}_\xi
	+\Lambda_2 \,\n \otimes \n+\Lambda_3 \,\nn \otimes \nn \,,
\end{equation}
where $\Lambda_1=\Lambda_1(\xi)$, $\Lambda_2=\Lambda_2(\xi)$ and $\Lambda_3=\Lambda_3(\xi)$ are the eigenvalues of $\mathbf{b}$, and $\n$ and $\nn$ are two other orthonormal eigenvectors lying in the plane spanned by $\{\mathbf{e}_\eta,\mathbf{e}_z\}$. Knowing that $\mathbf{e}_\xi \otimes \mathbf{e}_\xi+\n \otimes \n+\nn \otimes \nn=\mathbf{g}^\sharp$, we can write \eqref{eq:b-Spectral decopm-StoP-Parallel I_i} as
\begin{equation} 
	\mathbf{b}^\sharp= \left(\Lambda_1-\Lambda_3\right) \,\mathbf{e}_\xi \otimes \mathbf{e}_\xi
	+\left(\Lambda_2-\Lambda_3\right) \,\n \otimes \n+\Lambda_3 \,\bar{\mathbf{g}}^\sharp\,,
\end{equation}
where $\bar{\mathbf{g}}$ is the flat metric tensor expressed in the frame $\{\mathbf{e}_\xi,\mathbf{e}_\eta,\mathbf{e}_z\}$. Consequently, we have
\begin{equation} 
	\mathbf{c}^\sharp= \frac{1}{\Lambda_1-\Lambda_3}\,\mathbf{e}_\xi \otimes \mathbf{e}_\xi
	+\frac{1}{\Lambda_2-\Lambda_3} \,\n \otimes \n+\frac{1}{\Lambda_3} \,\bar{\mathbf{g}}^\sharp\,.
\end{equation}
The divergence of $\mathbf{b}^\sharp$ then reads
\begin{equation} \label{eq:div b-Spectral decopm-StoP-Parallel I_i} 
\begin{split}
	\operatorname{div}\mathbf{b}^\sharp= &\left[\nabla \left(\Lambda_1-\Lambda_3\right) \cdot 
	\mathbf{e}_\xi+\left(\Lambda_1-\Lambda_3\right) \,\operatorname{div} \mathbf{e}_\xi\right] 
	\,\mathbf{e}_\xi +\left(\Lambda_1-\Lambda_3\right) \,\nabla_{\mathbf{e}_\xi} \mathbf{e}_\xi \\[2mm]
	&+\left[\nabla \left(\Lambda_2-\Lambda_3\right) \cdot\n+\left(\Lambda_2-\Lambda_3\right) \,
	\operatorname{div} \n \right] \,\n +\left(\Lambda_2-\Lambda_3\right) \, \nabla_{\n} \n
	+ \nabla \Lambda_3\,.
 \end{split}
\end{equation}
Since $\Lambda_i$ depend only on $\xi$, we have $\nabla \Lambda_i =\Lambda_{i,\xi} \,\mathbf{e}_\xi$, and hence $\nabla \Lambda_i \cdot \n=0$. Accordingly, \eqref{eq:div b-Spectral decopm-StoP-Parallel I_i} is further simplified to read
\begin{equation} \label{eq:div b-Spectral decopm-StoP-Parallel I_i-Simplified} 
\begin{split}
	\operatorname{div}\mathbf{b}^\sharp= &\left[\nabla \left(\Lambda_1-\Lambda_3\right) 
	\cdot \mathbf{e}_\xi+\left(\Lambda_1-\Lambda_3\right) \,\operatorname{div} \mathbf{e}_\xi\right] 
	\,\mathbf{e}_\xi +\left(\Lambda_1-\Lambda_3\right) \,\nabla_{\mathbf{e}_\xi} \mathbf{e}_\xi \\[2mm]
	 &+\left[\left(\Lambda_2-\Lambda_3\right) \,\operatorname{div} \n \right] \,\n +\left(\Lambda_2
	 -\Lambda_3\right) \, \nabla_{\n} \n+ \nabla \Lambda_3\,.
 \end{split}
\end{equation}
The constraint \eqref{eq:Universality-Constraints-StoP-G-1} implies that $\operatorname{div}\mathbf{b}^\sharp \cdot \mathbf{e}_z=0$. Applying this constraint to \eqref{eq:div b-Spectral decopm-StoP-Parallel I_i-Simplified}, and noting that $\mathbf{e}_\xi \cdot \mathbf{e}_z=0$ and $\nabla_{\mathbf{e}_\xi}\mathbf{e}_\xi \cdot \mathbf{e}_z=0$ (since $\mathbf{e}_\xi$ lies in planes of constant $z$, $\nabla_{\mathbf{e}_\xi} \mathbf{e}_\xi$ also lies in these planes and hence $\nabla_{\mathbf{e}_\xi} \mathbf{e}_\xi \perp \mathbf{e}_z$), one obtains
\begin{equation} \label{eq:div b.ez=0-Spectral decopm-StoP-Parallel I_i} 
	\left(\Lambda_2-\Lambda_3\right) \,\left[\operatorname{div} \n \,(\n \cdot \mathbf{e}_z)
	+\nabla_{\n} \n \cdot \mathbf{e}_z\right]=0 \,.
  \end{equation}
If we substitute $\n \otimes \n=\mathbf{g}^\sharp -\mathbf{e}_\xi \otimes \mathbf{e}_\xi-\nn \otimes \nn$ into \eqref{eq:b-Spectral decopm-StoP-Parallel I_i} and then apply $\operatorname{div} \mathbf{b}^\sharp \cdot \mathbf{e}_z=0$, we similarly have
\begin{equation} \label{eq:div b.ez=0-Spectral decopm-StoP-Parallel I_i-2} 
	\left(\Lambda_3-\Lambda_2\right) \,\left[\operatorname{div} \nn 
	\,(\nn \cdot \mathbf{e}_z)+\nabla_{\nn} \nn \cdot \mathbf{e}_z\right]=0 \,.
\end{equation}
Eqs. \eqref{eq:div b.ez=0-Spectral decopm-StoP-Parallel I_i} and \eqref{eq:div b.ez=0-Spectral decopm-StoP-Parallel I_i-2}  are satisfied if either $\Lambda_2=\Lambda_3$ or
\begin{equation} \label{eq:div b.ez=0-Spectral decopm-StoP-Parallel I_i-Simplified} 
	\operatorname{div} \n \,(\n \cdot \mathbf{e}_z)+\nabla_{\n} \n \cdot \mathbf{e}_z=0 \,, \qquad
	\operatorname{div} \nn \,(\nn \cdot \mathbf{e}_z)+\nabla_{\nn} \nn \cdot \mathbf{e}_z=0 \,.
\end{equation}
It can be shown that when $\Lambda_2 \ne \Lambda_3$, the constraint $\operatorname{div}\mathbf{c}^\sharp \cdot \mathbf{e}_z=0$ also leads to \eqref{eq:div b.ez=0-Spectral decopm-StoP-Parallel I_i-Simplified}.

If $\Lambda_2=\Lambda_3$, then every vector in the plane spanned by $\{\n,\nn\}$, including $\mathbf{e}_z$, is an eigenvector of $\mathbf{b}$. In general, whenever $\mathbf{e}_z$ is an eigenvector of $\mathbf{b}$, the Finger deformation tensor can be expressed in the block-diagonal form \eqref{eq:Finger def-General form-StoP}. Since the universal deformations corresponding to this case have already been determined, no new universal deformations arise.

Now consider that $\Lambda_2 \ne \Lambda_3$. We express $\mathbf{e}_\xi$, $\n$ and $\nn$ in the Cartesian coordinate basis $\{\mathbf{e}_x,\mathbf{e}_y,\mathbf{e}_z\}$ as follows
\begin{equation} \label{eq:Eigenvectors-Cartesian-StoP-Parallel I_i}
\begin{split}
	&\mathbf{e}_\xi (\xi)=\cos \theta \,\mathbf{e}_x+\sin \theta \,\mathbf{e}_y \,, \\[1mm]
	&\n(\xi,\eta,z)=-\cos \phi \,\sin \theta \,\mathbf{e}_x+\cos \phi \,\cos \theta \,\mathbf{e}_y
	+\sin \phi \,\mathbf{e}_z \,, \\[1mm]
	&\nn(\xi,\eta,z)=\sin \phi \,\sin \theta \,\mathbf{e}_x-\sin \phi \,\cos \theta \,\mathbf{e}_y
	+\cos \phi \,\mathbf{e}_z \,,
\end{split}
\end{equation}
where $\theta=\theta(\xi)$ is the angle between $\mathbf{e}_\xi (\xi)$ and $\mathbf{e}_x$, and $\phi=\phi(\xi,\eta,z)$ is the angle between $\n$ and $\mathbf{e}_\eta$ (note that $\n$, $\nn$, $\mathbf{e}_\eta$ and $\mathbf{e}_z$ lie in the plane orthogonal to $\mathbf{e}_\xi$). Substituting \eqref{eq:Eigenvectors-Cartesian-StoP-Parallel I_i} into \eqref{eq:div b.ez=0-Spectral decopm-StoP-Parallel I_i-Simplified}$_1$ and \eqref{eq:div b.ez=0-Spectral decopm-StoP-Parallel I_i-Simplified}$_2$ results in the following relation
\begin{equation} \label{eq:Main relation-StoP-Parallel I_i-1} 
	-\phi_{,x} \, \cos 2\phi \,\sin \theta+\phi_{,y} \, \cos 2\phi \,\cos \theta+\phi_{,z} \,\sin 2\phi 
	-\frac{\sin 2\phi}{2} \,\left(\theta_{,x} \,\cos \theta+\theta_{,y} \, \sin \theta \right)=0\,.
  \end{equation}
We know that $\theta_{,x} \,\cos \theta+\theta_{,y} \, \sin \theta=\nabla \theta \cdot \mathbf{e}_\xi$. Since $\nabla \theta=\lVert \nabla \theta \rVert_{\mathbf{g}} \,\mathbf{e}_\xi$, it follows that $\theta_{,x} \,\cos \theta+\theta_{,y} \, \sin \theta=\lVert \nabla \theta \rVert_{\mathbf{g}}$. We further define the unit vector $\mathbf{u}$ as $\mathbf{u}=-\cos 2\phi \,\sin \theta \,\mathbf{e}_x+\cos 2\phi \,\cos \theta \,\mathbf{e}_y+\sin 2\phi \,\mathbf{e}_z$. A comparison of $\mathbf{u}$ with \eqref{eq:Eigenvectors-Cartesian-StoP-Parallel I_i}$_2$ reveals that $\mathbf{u}$ lies in the plane spanned by $\n$ and $\nn$ and forms an angle $\phi$ with $\n$. Therefore, \eqref{eq:Main relation-StoP-Parallel I_i-1} is written as
\begin{equation} \label{eq:Main relation-StoP-Parallel I_i-2} 
	\lVert \nabla \phi \rVert_{\mathbf{g}} \,\cos \psi-\frac{\sin 2\phi}{2} 
	\,\lVert \nabla \theta \rVert_{\mathbf{g}}=0\,,
\end{equation}
where $\psi=\psi(\xi,\eta,z)$ denotes the angle between $\mathbf{u}$ and $\nabla \phi$. In what follows, we investigate possible universal deformations for some specific forms of $\phi$ and $\theta$.

\paragraph{$\mathbf{e}_z$ is eigenvector of $\mathbf{b}$.}
When $\sin 2\phi=0$, it follows that $\mathbf{e}_z$ is an eigenvector of the Finger deformation tensor. Consequently, $\mathbf{b}$ has the block-diagonal form \eqref{eq:Finger def-General form-StoP} with respect to the Cartesian basis $\{\mathbf{e}_x,\mathbf{e}_y,\mathbf{e}_z\}$. Therefore, no new universal deformations exist in this case.

\paragraph{$\phi$ is constant.}
In this case $\nabla \phi=\mathbf{0}$, or $\phi=\phi_0$ ($\phi_0$ is a constant), and hence \eqref{eq:Main relation-StoP-Parallel I_i-2} holds if either $\sin 2\phi=0$ or $\nabla \theta=0$. Since the former case has already been investigated, we assume that $\nabla \theta=\mathbf{0}$, or equivalently, $\theta=\theta_0$, where $\theta_0$ is constant. Thus, $\{\mathbf{e}_\xi,\n,\nn\}$ forms a constant orthonormal triad, and the components of $\mathbf{c}$ in this basis are given as
\begin{equation} \label{eq:c-StoP-Parallel I_i-Constat theta and phi}
	\mathbf{c}=  \begin{bmatrix}
	\dfrac{1}{\Lambda_1(\xi)}&0&0\\
	0& \dfrac{1}{\Lambda_2(\xi)}& 0\\
	0 & 0&\dfrac{1}{\Lambda_3(\xi)}\\
\end{bmatrix} \,.
\end{equation}
For the Euclidean metric $\mathbf{g}=\operatorname{diag} (1,1,1)$, the compatibility condition $\boldsymbol{\mathscr{R}} (\mathbf{c})=\mathbf{0}$ yields 
\begin{equation} 
	\mathscr{R}^2{}_{323}=-\dfrac{\Lambda_1 \, \Lambda_{2,\xi} 
	\,\Lambda_{3,\xi}}{4 \,\Lambda_2^2 \,\Lambda_3^2}=0\,.
\end{equation}
Thus
\begin{equation} \label{eq:Compatibility cond-StoP-Parallel I_i-Constat theta and phi}
	\Lambda_{2,\xi} \,\Lambda_{3,\xi}=0\,.
\end{equation}
In addition, when $\theta$ and $\phi$ are constant, $\{\mathbf{e}_\xi,\mathbf{e}_\eta,\mathbf{e}_z\}$ is a fixed orthonormal coordinate basis, which is related to $\{\mathbf{e}_\xi,\n,\nn\}$ by a rigid body rotation. Therefore, the components of $\mathbf{c}$ in the basis $\{\mathbf{e}_\xi,\mathbf{e}_\eta,\mathbf{e}_z\}$ are obtained as
\begin{equation} \label{eq:c-StoP-Parallel I_i-Constat theta and phi-2}
	\mathbf{c}= \begin{bmatrix}
	1&0&0\\
	0& \cos \phi_0& -\sin \phi_0\\
	0 &\sin \phi_0& \cos \phi_0\\
	\end{bmatrix}  \,
	\begin{bmatrix}
	\bar{\Lambda}_1(\xi)&0&0\\
	0& \bar{\Lambda}_2(\xi)& 0\\
	0 & 0&\bar{\Lambda}_3(\xi)\\
	\end{bmatrix}  \,
	\begin{bmatrix}
	1&0&0\\
	0& \cos \phi_0& \sin \phi_0\\
	0 &-\sin \phi_0& \cos \phi_0\\
	\end{bmatrix}  \,,
\end{equation}
where $\bar{\Lambda}_i=\dfrac{1}{\Lambda_i}, \,i=1,2,3$. Proceeding analogously, we obtain the following representation of $\mathbf{b}$ with respect to the frame $\{\mathbf{e}_\xi,\mathbf{e}_\eta,\mathbf{e}_z\}$:
\begin{equation} 
	\mathbf{b}=\begin{bmatrix}
	\Lambda_1(\xi)&0&0\\
	0& \Lambda_2(\xi) \,\cos^2 \phi_0+\Lambda_3(\xi) \,\sin^2 \phi_0 
	& [\Lambda_2 (\xi)-\Lambda_3 (\xi)] \,\sin \phi_0 \,\cos \phi_0  \\
	0 & [\Lambda_2 (\xi)-\Lambda_3 (\xi)] \,\sin \phi_0 \,\cos \phi_0 
	&\Lambda_2(\xi) \,\sin^2 \phi_0+\Lambda_3(\xi) \,\cos^2 \phi_0\\
\end{bmatrix} \,.
\end{equation}
As stated in \S\ref{sec:Plannar curves-Fibers parallel to X}, for straight fibers in the undeformed body, assuming that the deformed fibers lie in the planes $z=\operatorname{constant}$, leads to $z_{,X}=0$, or equivalently, $z=z(Y,Z)$. Knowing that $b^{zz}=(z_{,Y})^2+(z_{,Z})^2$, we have $\frac{\partial b^{zz}}{\partial {X}}=0$, which implies that $(\Lambda_{2,\xi} \,\sin^2 \phi_0+\Lambda_{3,\xi} \,\cos^2 \phi_0) \,\xi_{,X}=0$. Since $\mathbf{n}=\xi_{,X} \,\mathbf{e}_\xi+\eta_{,X} \,\mathbf{e}_\eta$, if $\xi_{,X}=0$ then $\mathbf{n}=\mathbf{e}_\eta$. This implies that the deformed fibers are straight lines which is not acceptable. Therefore
\begin{equation} \label{eq:b33 independent of X-StoP-Parallel I_i-Constat theta and phi}
	\Lambda_{2,\xi} \,\sin^2 \phi_0+\Lambda_{3,\xi} \,\cos^2 \phi_0=0\,.
\end{equation}
From \eqref{eq:b33 independent of X-StoP-Parallel I_i-Constat theta and phi} and \eqref{eq:Compatibility cond-StoP-Parallel I_i-Constat theta and phi}, one concludes that $\Lambda_2$ and $\Lambda_3$ are both constant. For straight, cylindrically radial fibers in the reference configuration, we showed in \S\ref{sec:Plannar curves-Cylindrically radial fibers} that $z_{,R}=0$. Following the same approach, we can show that this constraint also leads to \eqref{eq:b33 independent of X-StoP-Parallel I_i-Constat theta and phi}. Therefore, $\Lambda_2$ and $\Lambda_3$ are constant for both fiber distributions. It is worth noting that when $\Lambda_2$ and $\Lambda_3$ are constant, all components of $\boldsymbol{\mathscr{R}} (\mathbf{c})$ vanish.

We may now use \eqref{eq:c-StoP-Parallel I_i-Constat theta and phi-2} to express the components of $\mathbf{c}$ in the constant orthonormal basis $\{\mathbf{e}_\xi,\mathbf{e}_\eta,\mathbf{e}_z\}$ as follows
\begin{equation} \label{eq:c-StoP-Parallel I_i-Constat theta and phi-3}
	\mathbf{c}= \begin{bmatrix}
	\bar{\Lambda}_1 (\xi)&0&0\\
	0& c_1& c_3\\
	0 &c_3& c_2\\
	\end{bmatrix}  \,,
\end{equation}
where $c_1$, $c_2$ and $c_3$ are constant. Using Cartesian coordinates $(X,Y,Z)$ and $(\xi,\eta,z)$ in the reference and current configurations, respectively, we write $\mathbf{F}^{-1}$ as
\begin{equation} \label{eq:Deformation grad inverse-StoP-Parallel I_i-Constat theta and phi}
	\mathbf{F}^{-1}= \begin{bmatrix}
	X_{,\xi}&X_{,\eta}&X_{,z}\\
	Y_{,\xi}&Y_{,\eta}&Y_{,z}\\
	Z_{,\xi}&Z_{,\eta}&Z_{,z}\\
\end{bmatrix} \,.
\end{equation}
Let us define the vector $\mathbf{R}=X \,\mathbf{E}_X+Y \,\mathbf{E}_Y+Z \,\mathbf{E}_Z$, where $\{\mathbf{E}_X,\mathbf{E}_Y,\mathbf{E}_Z \}$ is the Cartesian basis in the reference configuration, and write $\mathbf{F}^{-1}$ as $\mathbf{F}^{-1}=[\mathbf{R}_{,\xi} \quad\mathbf{R}_{,\eta} \quad \mathbf{R}_{,z}]$. Calculating $\mathbf{c}=\mathbf{F}^{-\star} \,\mathbf{F}^{-1}$ and comparing the result with \eqref{eq:c-StoP-Parallel I_i-Constat theta and phi-3}, we have
\begin{equation} \label{eq:Equations of R-StoP-Parallel I_i-Constat theta and phi-1}
	\llangle \mathbf{R}_{,\xi} , \mathbf{R}_{,\xi}\rrangle_{\mathbf{g}}= \bar{\Lambda}_1 (\xi) \,, \qquad
	\llangle \mathbf{R}_{,\eta} , \mathbf{R}_{,\eta} \rrangle_{\mathbf{g}}=c_1 \,, \qquad 
	\llangle \mathbf{R}_{,z} , \mathbf{R}_{,z} \rrangle_{\mathbf{g}}=c_2 \,, 
\end{equation}
and
\begin{equation} \label{eq:Equations of R-StoP-Parallel I_i-Constat theta and phi-2}
	\llangle \mathbf{R}_{,\xi} , \mathbf{R}_{,\eta} \rrangle_{\mathbf{g}}=0 \,, \qquad 
	\llangle \mathbf{R}_{,\xi} , \mathbf{R}_{,z} \rrangle_{\mathbf{g}}=0 \,, \qquad 
	\llangle \mathbf{R}_{,\eta} , \mathbf{R}_{,z} \rrangle_{\mathbf{g}}=c_3\,. 
\end{equation}
Taking the partial derivatives of \eqref{eq:Equations of R-StoP-Parallel I_i-Constat theta and phi-1}$_1$--\eqref{eq:Equations of R-StoP-Parallel I_i-Constat theta and phi-1}$_3$ and \eqref{eq:Equations of R-StoP-Parallel I_i-Constat theta and phi-2}$_1$--\eqref{eq:Equations of R-StoP-Parallel I_i-Constat theta and phi-2}$_3$ with respect to $\xi$, $\eta$ and $z$, we ultimately obtain
\begin{equation} \label{eq:Equations of R-StoP-Parallel I_i-Constat theta and phi-3}
	\llangle \mathbf{R}_{,x^i x^j} , \mathbf{R}_{,x^k} \rrangle_{\mathbf{g}}=0 \,, \qquad 
	i,j,k\in\{1,2,3\}\,, \qquad (i,j,k) \ne(1,1,1) \,,
\end{equation}
where $x^1=\xi$, $x^2=\eta$ and $x^3=z$. We also have $2 \,\llangle \mathbf{R}_{,\xi \xi} , \mathbf{R}_{,\xi} \rrangle_{\mathbf{g}}=\bar{\Lambda}_{1,\xi}$. In view of \eqref{eq:Equations of R-StoP-Parallel I_i-Constat theta and phi-3} and the linear independence of $\mathbf{R}_{,\xi}$, $\mathbf{R}_{,\eta}$ and $\mathbf{R}_{,z}$, we must have
$\mathbf{R}_{x^i x^j}=\mathbf{0}\,, (i,j)\ne(1,1)$. This implies that $\mathbf{R}_{,\eta}$ and $\mathbf{R}_{,z}$ are constant and $\mathbf{R}_{,\xi}$ depends only on $\xi$. Therefore,
\begin{equation} \label{eq:Deformation grad inverse-StoP-Parallel I_i-Constat theta and phi-2}
	\mathbf{F}^{-1}=\begin{bmatrix}
	f_1(\xi)&a_1&b_1\\
	f_2(\xi)&a_2&b_2\\
	f_3(\xi)&a_3&b_3\\
\end{bmatrix} \,,
\end{equation}
where $f_1$, $f_2$ and $f_3$ are functions of $\xi$, and $a_i$ and $b_i$, $i=1,2,3$, are constants. It also follows from \eqref{eq:Equations of R-StoP-Parallel I_i-Constat theta and phi-1}$_1$ and \eqref{eq:Equations of R-StoP-Parallel I_i-Constat theta and phi-2} that $\mathbf{R}_{,\xi}$ is orthogonal to the constant linearly independent vectors $\mathbf{R}_{,\eta}$ and $\mathbf{R}_{,z}$, and that $\lVert \mathbf{R}_{,\xi} \rVert_{\mathbf{g}}=\sqrt{\bar{\Lambda}_1 (\xi)}$. Thus $f_1 (\xi)=d_1 \,\sqrt{\bar{\Lambda}_1 (\xi)}$, $f_2 (\xi)=d_2 \,\sqrt{\bar{\Lambda}_1 (\xi)}$ and $f_3 (\xi)=d_3 \,\sqrt{\bar{\Lambda}_1 (\xi)}$, where $d_1$, $d_2$ and $d_3$ are constants satisfying that $d_1^2+d_2^2+d_3^2=1$. In addition, $\mathbf{N} =\mathbf{F}^{-1} \mathbf{n}$, and hence $N^A=F^{-A}{}_{a} \,n^a$. Substituting this expression into the normalization condition $N^A \,N^B \,G_{AB}=1$, we have $F^{-A}{}_{a} \,F^{-B}{}_{b} \,G_{AB} \,n^a \,n^b=1$, and therefore
\begin{equation} \label{eq:Normal cond-StoP-Parallel I_i-Constat theta and phi}
	\llangle \mathbf{n} , \mathbf{n} \rrangle_{\mathbf{c}^\flat}=1\,.
\end{equation}
We also know that $\mathbf{n}=n_1 \,\mathbf{e}_\xi+n_2 \,\mathbf{e}_\eta$, and $n_1^2+n_2^2=1$. Taking \eqref{eq:c-StoP-Parallel I_i-Constat theta and phi-3} into account, \eqref{eq:Normal cond-StoP-Parallel I_i-Constat theta and phi} gives $(\bar{\Lambda}_1-1)\,n_1^2+(c_1-1) \,n_2^2=0$, which implies that $\mathbf{n}$ depends only on $\xi$. Thus, we can parametrize the components of $\mathbf{n}$ as $n_1(\xi)=\cos \gamma(\xi)$ and $n_2(\xi)=\sin \gamma(\xi)$, where $\gamma$ is a function of $\xi$.  

We first assume that the fibers are straight lines parallel to the $X$-axis in the reference configuration, so that $\mathbf{N}=\mathbf{E}_X$. Now we use \eqref{eq:Deformation grad inverse-StoP-Parallel I_i-Constat theta and phi-2} and $\mathbf{N}= \mathbf{F}^{-1} \,\mathbf{n}$ to obtain the following relations
\begin{equation} \label{eq:Final Eq-StoP-Parallel I_i-Constat theta and phi-Straight fibers-1}
	f_1(\xi) \,\cos \gamma+a_1 \,\sin \gamma=1 \,, \qquad
	f_2(\xi) \,\cos \gamma+a_2 \,\sin \gamma=0 \,, \qquad
	f_3(\xi) \,\cos \gamma+a_3 \,\sin \gamma=0 \,.
\end{equation}
From \eqref{eq:Equations of R-StoP-Parallel I_i-Constat theta and phi-2}, it follows that
\begin{equation} \label{eq:Final Eq-StoP-Parallel I_i-Constat theta and phi-Straight fibers-2}
	a_1 \,f_1(\xi)+a_2 \,f_2(\xi)+a_3 \,f_3(\xi)=0 \,.
\end{equation}
Solving \eqref{eq:Final Eq-StoP-Parallel I_i-Constat theta and phi-Straight fibers-1} for $f_1$, $f_2$, and $f_3$ and substituting the resulting expressions into \eqref{eq:Final Eq-StoP-Parallel I_i-Constat theta and phi-Straight fibers-2}, we obtain
\begin{equation} \label{eq:Final Eq-StoP-Parallel I_i-Constat theta and phi-Straight fibers-3}
	(a_1^2+a_2^2+a_3^2) \,\sin \gamma(\xi)-a_1=0 \,.
\end{equation}
Eq. \eqref{eq:Final Eq-StoP-Parallel I_i-Constat theta and phi-Straight fibers-3} implies that $\gamma$ is constant, which is not admissible. Thus, this case admits no universal deformation for straight fibers.

Now assume that the undeformed fibers are cylindrically radial lines. Thus, $\mathbf{N}=\frac{\partial}{\partial R}$, or in the Cartesian basis
\begin{equation} 
	\mathbf{N}=\cos \Theta \,\mathbf{E}_X +\sin \Theta \,\mathbf{E}_Y \,, 
\end{equation}
where $\Theta (X,Y,Z)$ is the angle between the fibers and the $X$-axis. Imposing $\mathbf{N}=\mathbf{F}^{-1} \mathbf{n}$ gives us
\begin{equation} \label{eq:Equations-StoP-Parallel I_i-Constat theta and phi-Radial fibers-1}
\begin{split}
	&d_1 \sqrt{\bar{\Lambda (\xi)}} \,\cos \gamma(\xi) +a_1 \,\sin \gamma(\xi)=\cos \Theta\,, \\[1mm]
	&d_2 \sqrt{\bar{\Lambda (\xi)}} \,\cos \gamma(\xi) +a_2 \,\sin \gamma(\xi)=\sin \Theta\,, \\[1mm]
	&d_3 \sqrt{\bar{\Lambda (\xi)}} \,\cos \gamma(\xi) +a_3 \,\sin \gamma(\xi)=0\,.
\end{split}
\end{equation}
Squaring \eqref{eq:Equations-StoP-Parallel I_i-Constat theta and phi-Radial fibers-1}$_1$--\eqref{eq:Equations-StoP-Parallel I_i-Constat theta and phi-Radial fibers-1}$_3$ and then adding the results, one obtains
\begin{equation} \label{eq:Equations-StoP-Parallel I_i-Constat theta and phi-Radial fibers-2}
	\bar{\Lambda}(\xi) \, \cos^2 \gamma(\xi)+\left(a_1^2+a_2^2+a_3^2\right) \,\sin^2 \gamma(\xi)=1\,.
\end{equation}
Consider \eqref{eq:Equations-StoP-Parallel I_i-Constat theta and phi-Radial fibers-1}$_3$. Since $a_3=0$ and $d_3=0$ both lead to inadmissible solutions, it follows that $\bar{\Lambda}(\xi)=\frac{a_3^2}{d_3^2} \,\tan^2 \gamma$. Substituting this into \eqref{eq:Equations-StoP-Parallel I_i-Constat theta and phi-Radial fibers-2} yields $\left(\frac{a_3^2}{d_3^2}+a_1^2+a_2^2+a_3^2 \right) \sin^2 \gamma(\xi)=1$, which is inadmissible because $\gamma(\xi)$ must not be constant. Therefore, this case also admits no universal deformation.

In this section, we have investigated several cases in which $\nabla I_i, \,i=1,2,3$, are mutually parallel and have shown that they do not yield new classes of universal deformations. However, the existence of universal deformations when $\phi$ is not constant remains an open problem and is left for future work. 
Recall that for any such universal deformation, the Finger deformation tensor must have a block-diagonal structure, with a $2\times 2$ block corresponding to the $\{\mathbf{e}_\eta,\mathbf{e}_z\}$ subspace.
This implies that $\nabla I_i, \,i=1,2,3$, must be eigenvectors of the Finger deformation tensor.

\subsection{All principal invariants are constant}
\label{sec:Plannar curves-Constant Invariants}

We now examine possible universal deformations for which all principal invariants of the right Cauchy--Green strain tensor are constant, considering straight fibers parallel to the $X$-axis and cylindrically radial fibers in the reference configuration. We restrict our attention to the only two classes of such deformations identified so far: (i) homogeneous deformations, and (ii) Family $5$ universal deformations of incompressible isotropic solids. It is evident that for both fiber distributions, homogeneous deformations map the undeformed fibers to straight lines. Thus, we focus on Family $5$ universal deformations.

The only known inhomogeneous family of deformations with constant principal invariants is Family $5$ universal deformations, which describes inflation, bending, extension, and azimuthal shearing of an annular wedge. Using cylindrical coordinates $(R,\Theta,Z)$ and $(r,\theta,z)$ for the reference and
current configurations, respectively, the deformation can be expressed as follows \citep{SinghPipkin1965,KlingbeilShield1966}
\begin{equation} 
	r=C_1 \,R \,, \qquad
	\theta=C_2 \,\log R+C_3 \,\Theta +C_4\,, \qquad
	z=C_5 \,Z+C_6 \,,
\end{equation}
where $C_1, \cdots ,C_6$ are constants. Since the deformation is isochoric, $C_1^2=\frac{1}{C_3 \,C_5}$. The deformation gradient reads
\begin{equation} 
	\mathbf{F}= \begin{bmatrix}
	C_1& 0 &0\\
	\dfrac{C_2}{R}&C_3&0\\
	0& 0& C_5\\
\end{bmatrix}  \,.
\end{equation}
When the undeformed fibers are cylindrically radial straight lines, it can be shown that $\mathbf{n}=\mathbf{F} \mathbf{N}=C_1 \,\mathbf{e}_r+\frac{C_2}{R} \,\mathbf{e}_\Theta$ (note that $\{\mathbf{E}_R,\mathbf{E}_\Theta,\mathbf{E}_Z\}$ and $\{\mathbf{e}_r,\mathbf{e}_\theta,\mathbf{e}_z\}$ are basis vectors in the reference and current configurations, respectively). The inextensibility constraint gives us $C_1^2(1+C_2^2)=1$. Thus, if $C_2\neq 0$, the deformed fibers are planar logarithmic spirals. The Finger deformation tensor reads
\begin{equation} 
	\mathbf{b}^\sharp= \begin{bmatrix}
	C_1^2& \dfrac{C_1 \,C_2}{R} &0\\
	\dfrac{C_1 \,C_2}{R}&\dfrac{C_2^2+C_3^2}{R^2}&0\\
	0& 0& C_5^2\\
\end{bmatrix}  \,.
\end{equation}
Since $\mathbf{b}^\sharp$ and $\mathbf{c}^\sharp$ have a block-diagonal form with respect to the frame $\{\mathbf{e}_r,\mathbf{e}_\Theta,\mathbf{e}_z \}$, and $b^{zz}$ and $c^{zz}$ are constant, it can be shown that $\operatorname{div} \mathbf{b}^\sharp$ and $\operatorname{div} \mathbf{c}^\sharp$ lie in planes of constant $z$. Knowing that $\mathbf{n}$ and $\mathbf{n}_{,R}$ also lie in planes of constant $z$, one concludes that the universality constraints \eqref{eq:Universality-Constraints-StoP-Radial-1} and \eqref{eq:Universality-Constraints-StoP-Radial-2} are satisfied. As the principal invariants are constant, the remaining universality constraints are also satisfied. Hence, when $C_1^2 \,(C_2^2+1)=1$, Family $5$ deformations are universal in fiber-reinforced solids. However, it is straightforward to show that this family of deformations is a subset of \textit{Family $S_4$} universal deformations (as it consists of an in-plane deformation combined with a uniform stretch along the constant binormal direction). Therefore, it is not a new class of universal deformations.

\begin{remark}
For a compressible isotropic Cauchy elastic solid reinforced by a single family of cylindrically radial straight fibers, when the inextensibility constraint holds, Family $5$ universal deformations of incompressible isotropic solids reduce to a family of universal deformations that maps straight fibers to planar curves of non-vanishing curvature.
\end{remark}

%

Now assume that the undeformed fibers are straight lines parallel to the $X$-axis. The tangent vector to an undeformed fiber $\mathbf{N}=\frac{\partial}{\partial X}$ can be expressed in the cylindrical coordinate basis as $\mathbf{N}=\cos \Theta \,\mathbf{E}_R-\frac{\sin \Theta}{R} \mathbf{E}_\Theta$. Accordingly
\begin{equation} 
	\mathbf{n}=C_1 \,\cos \Theta \,\mathbf{e}_r
	+\frac{\left(C_2 \,\cos \Theta-C_3 \,\sin \Theta \right)}{R}\,	\mathbf{e}_\theta \,.
\end{equation}
Imposing the inextensibility constraint $\lVert \mathbf{n} \rVert_{\mathbf{g}}^2=g_{ab} \,n^a \,n^b=1$ gives us
\begin{equation} \label{eq:Inextensibility Const-Family 5-StoP-Constant invar-1}
	\left(C_1^2+C_1^2 \,C_2^2 \right) \,\cos^2 \Theta
	+C_1^2 \,C_3^2 \,\sin^2 \Theta-C_1^2 \,C_2 \,C_3 \,\sin 2\Theta =1\,,
\end{equation}
in which we have used $\mathbf{g}=\operatorname{diag} (1,r^2,1)$ and $r=C_1 R$. After some simplifications, \eqref{eq:Inextensibility Const-Family 5-StoP-Constant invar-1} reduces to read
\begin{equation} 
	\frac{\left(C_1^2+C_1^2\,C_2^2-C_1^2 \,C_3^2 \right)}{2} \,\cos 2\Theta
	-C_1^2 \,C_2 \,C_3 \, \sin 2\Theta +\frac{\left(C_1^2+C_1^2\,C_2^2+C_1^2 \,C_3^2 \right)}{2}=1\,,
\end{equation}
which holds only if $C_1^2+C_1^2\,C_2^2-C_1^2 \,C_3^2 =0$, $C_1^2 \,C_2 \,C_3=0$, and $C_1^2+C_1^2\,C_2^2+C_1^2 \,C_3^2=2$. Therefore, the only admissible solution is $C_1=C_3=1$ and $C_2=0$ which leads to a homogeneous deformation.  Consequently, the deformed fibers are straight lines.

Finally, note that when the deformed fibers are curves with non-vanishing curvature, the universality constraints for compressible isotropic hyperelastic solids are the same as those given by \eqref{eq:Universality-Constraints-StoP-G-1}--\eqref{eq:Universality-Constraints-StoP-G-5} \citep{Yavari2025Fibers}. Therefore, the universal deformations obtained in \S\ref{Sec:Straight fibers to Planar curves} also apply to compressible hyperelastic solids.

The universal deformations identified in this work for compressible isotropic Cauchy (and also hyperelastic) solids reinforced by a single family of straight inextensible fibers are summarized in Tables~\ref{table:UniversalStraightFibers} and \ref{table:UniversalPlanarFibers}. Table~\ref{table:UniversalStraightFibers} lists the universal deformations for which the fibers remain straight in the current configuration, considering cylindrically radial and spherically radial reference fiber distributions. Table~\ref{table:UniversalPlanarFibers} summarizes the universal deformations for which the undeformed fibers, initially either parallel to the $X$-axis or cylindrically radial, are mapped into planar curves of non-vanishing curvature lying in parallel planes. Note that in Table~\ref{table:UniversalPlanarFibers}, $\Phi_{,X} \ne 0$ for \textit{Family $X_1$} and \textit{Family $X_2$}, and $\Phi_{,R} \ne 0$ for \textit{Family $S_3$} and \textit{Family $S_4$}.

\vskip 0.2in
\begin{table}[hbt!]
\small
\renewcommand{\arraystretch}{1.6}
\begin{center}
\resizebox{\textwidth}{!}{%
\begin{tabular}{|c|c|c|c|}
\hline
Reference Fibers & Family & Universal Deformations & $\mathbf{C}^{\flat}$ \\
\hline

Cylindrically radial
& $0_S$
& $\begin{dcases}
x=X+k_1 \,Z+x_0\,,\\
y=Y+k_2 \,Z+y_0\,,\\
z=\bar{c}_0 \,Z+z_0\,,
\end{dcases}$
& $\begin{bmatrix}
1&0&k_1\\
0&1&k_2\\
k_1&k_2&c_3^2
\end{bmatrix}$\\
\hline

Cylindrically radial
& $S_1$
& $\begin{dcases}
x=R+x_0\,,\\
y=p_1\,\Theta+q_1\,Z+y_0\,,\\
z=p_2\,\Theta+q_2\,Z+z_0\,,
\end{dcases}$
& $\begin{bmatrix}
1&0&0\\
0&P_1&Q_1\\
0&Q_1&T_1
\end{bmatrix}$\\
\hline

Cylindrically radial
& $S_2$
& $\begin{dcases}
r=R+R_0\,,\\
\theta=C_1\,\Theta+C_2\,Z+C_5\,,\\
z=C_3\,\Theta+C_4\,Z+C_6\,,
\end{dcases}$
& $\begin{bmatrix}
1&0&0\\
0&P_2&Q_2\\
0&Q_2&T_2
\end{bmatrix}$\\
\hline

Spherically radial
& $P_1$
& $\begin{dcases}
r=R+R_0\,,\\
\theta=\Theta\,,\\
\phi=\Phi\,,
\end{dcases}$
& $\begin{bmatrix}
1&0&0\\
0&(R+R_0)^2&0\\
0&0&(R+R_0)^2\sin^2\Theta
\end{bmatrix}$\\
\hline

\end{tabular}%
}
\end{center}
\vspace{-0.1in}

\caption[]{Universal deformations of compressible isotropic Cauchy elastic solids reinforced by a single family of inextensible fibers that remain straight in the current configuration. The reference fibers are either cylindrically radial or spherically radial. For cylindrically radial fibers, Family $0_S$ is a subset of homogeneous deformations. Family $S_1$ represents straightening and shearing of a cylindrical shell sector, while Family $S_2$ combines radial deformation, bending, torsion, extension, and shearing. For spherically radial fibers, Family $P_1$ corresponds to a constant radial deformation of a spherical shell. Here, $P_1=p_1^2+p_2^2$, $Q_1=p_1q_1+p_2q_2$, $T_1=q_1^2+q_2^2$, $P_2=(R+R_0)^2C_1^2+C_3^2$, $Q_2=(R+R_0)^2C_1C_2+C_3C_4$, and $T_2=(R+R_0)^2C_2^2+C_4^2$.}

\label{table:UniversalStraightFibers}
\end{table}

\vskip 0.2in
\begin{table}[hbt!]
\small
\renewcommand{\arraystretch}{1.5}
\begin{center}
\resizebox{\textwidth}{!}{%
\setcellgapes{6pt}
\makegapedcells
\begin{tabular}{|c|c|c|c|}
\hline
Reference Fibers & Family & Universal Deformations & $\mathbf{C}^{\flat}$\\
\hline

Parallel to $X$-axis
& $X_1$
& $\begin{dcases}
x=\displaystyle\int_{X_0}^{X}\cos\Phi(\xi,R)\,d\xi+G(R)\,,\\
y=\displaystyle\int_{X_0}^{X}\sin\Phi(\xi,R)\,d\xi+H(R)\,,\\
z=C_3\,\Theta+C_4\,,
\end{dcases}$
& $\begin{bmatrix}
1&A_R\sin\Theta&A_R\cos\Theta\\
A_R\sin\Theta&B_R\sin^2\Theta+D\cos^2\Theta&
(B_R-D)\sin\Theta\cos\Theta\\
A_R\cos\Theta&(B_R-D)\sin\Theta\cos\Theta&
B_R\cos^2\Theta+D\sin^2\Theta
\end{bmatrix}$\\
\hline

Parallel to $X$-axis
& $X_2$
& $\begin{dcases}
x=\displaystyle\int_{X_0}^{X}\cos\Phi(\xi,Y)\,d\xi+G(Y)\,,\\
y=\displaystyle\int_{X_0}^{X}\sin\Phi(\xi,Y)\,d\xi+H(Y)\,,\\
z=\bar C\,Z+\bar C_2\,,
\end{dcases}$
& $\begin{bmatrix}
1&A_Y&0\\
A_Y&B_Y&0\\
0&0&\bar C^2
\end{bmatrix}$\\
\hline

Cylindrically radial
& $S_3$
& $\begin{dcases}
x=\displaystyle\int_{R_0}^{R}\cos\Phi(\xi,Z)\,d\xi+G(Z)\,,\\
y=\displaystyle\int_{R_0}^{R}\sin\Phi(\xi,Z)\,d\xi+H(Z)\,,\\
z=C_1\,\Theta+C_2\,,
\end{dcases}$
& $\begin{bmatrix}
1&0&A_Z\\
0&C_1^2&0\\
A_Z&0&B_Z
\end{bmatrix}$\\
\hline

Cylindrically radial
& $S_4$
& $\begin{dcases}
x=\displaystyle\int_{R_0}^{R}\cos\Phi(\xi,\Theta)\,d\xi+G(\Theta)\,,\\
y=\displaystyle\int_{R_0}^{R}\sin\Phi(\xi,\Theta)\,d\xi+H(\Theta)\,,\\
z=C_1\,Z+C_2\,,
\end{dcases}$
& $\begin{bmatrix}
1&A_\Theta&0\\
A_\Theta&B_\Theta&0\\
0&0&C_1^2
\end{bmatrix}$\\
\hline

\end{tabular}%
}
\end{center}
\vspace{-0.1in}

\caption[]{Universal deformations of compressible isotropic Cauchy elastic solids reinforced by a single family of inextensible fibers that are mapped into planar curves with nonzero curvature. The reference fibers are either parallel to the $X$-axis or cylindrically radial. Families $X_1$ and $S_3$ involve straightening followed by an in-plane deformation, while Families $X_2$ and $S_4$ involve an in-plane deformation combined with a uniform stretch along the constant binormal direction. Here, $A_t=x_{,s}x_{,t}+y_{,s}y_{,t}$ and $B_t=x_{,t}^2+y_{,t}^2$, where $(s,t)=(X,R)$ for Family $X_1$, $(s,t)=(X,Y)$ for Family $X_2$, $(s,t)=(R,Z)$ for Family $S_3$, and $(s,t)=(R,\Theta)$ for Family $S_4$. For Family $X_1$, $R=\sqrt{(Y+C_2)^2+(Z+C_1)^2}$, $\Theta=\arctan\left(\frac{Y+C_2}{Z+C_1}\right)$, and $D=\frac{C_3^2}{R^2}$.}

\label{table:UniversalPlanarFibers}
\end{table}

\section{Conclusions} \label{Sec:Conclusions}

We studied universal deformations of compressible, isotropic Cauchy elastic solids reinforced by a single family of inextensible fibers, considering several distinct fiber distributions in the reference configuration. In the first part of this paper, we examined universal deformations that map the fibers into straight lines in the deformed body. Accordingly, we considered three distinct fiber distributions in the reference configuration, namely, cylindrically radial, planar concentric circular, and spherically radial fibers.
For cylindrically radial fibers, we showed that when at least one of the principal invariants of the right Cauchy--Green tensor is nonconstant, the cylindrical surfaces normal to the fibers in the reference configuration are mapped to planes or cylinders normal to the deformed fibers. This gives two families of universal deformations: (i) \textit{Family $S_1$}, describing straightening and shearing of a cylindrical shell sector, and (ii) \textit{Family $S_2$}, consisting of radial deformation, bending, torsion, extension, and shearing of a cylindrical sector. 
In the case where all three principal invariants are constant, we identified \textit{Family $0_S$ universal deformations}, which is a subset of homogeneous deformations. In this case, we also showed that a subset of \textit{Family $S_2$} deformations, consisting of deformations that are not necessarily homogeneous, is universal. These deformations have a non-trivial intersection with Family $5$ universal deformations of incompressible isotropic solids.
We further examined the case of concentric circular fibers within $Z=\operatorname{constant}$ planes and found that no universal deformation maps these fibers into straight lines.
In the case of spherically radial fibers, that is, inextensible fibers extending radially from the center of a sphere in the reference configuration, we showed that the only family of universal deformations that maps the fibers into straight lines is \textit{Family $P_1$}, consisting of spherically symmetric deformations of a spherical shell of the form $r=R+R_0$, where $R_0$ is a constant.
These universal deformations are inhomogeneous for $R_0\neq 0$. Moreover, we showed that, apart from rigid body motions, no universal deformation exists in this case for which the right Cauchy--Green strain tensor has constant principal invariants.

In the second part of the paper, we studied universal deformations that map the inextensible fibers into planar curves with nonzero curvature. Two fiber distributions in the reference configuration were considered: (i) straight fibers parallel to the Cartesian $X$-axis, and (ii) cylindrically radial fibers. Moreover, it was assumed that the deformed fibers lie in a fixed family of parallel planes.

When at least one principal invariant of the right Cauchy--Green tensor is nonconstant and two principal invariants are functionally independent, our analysis reveals two families of universal deformations for each of the two fiber distributions. The first family of deformations may be interpreted as a cylindrical sector that is first straightened into a rectangular block, followed by an in-plane deformation of the block in the plane spanned by $\mathbf{n}$ and $\nabla_{\mathbf{n}} \mathbf{n}$---\textit{Family $X_1$} and \textit{Family $S_3$ universal deformations}, corresponding to fibers parallel to the X-axis and cylindrically radial fibers, respectively. The second family consists of an in-plane deformation in the plane spanned by $\mathbf{n}$ and $\nabla_{\mathbf{n}} \mathbf{n}$, combined with a uniform stretch in the direction normal to this plane---\textit{Family $X_2$} and \textit{Family $S_4$ universal deformations}. In all four families, the Finger deformation tensor is block-diagonal with respect to the Frenet frame of the deformed fibers. 

When at least one principal invariant of the right Cauchy--Green strain tensor is nonconstant and $\nabla I_i, \, i=1,2,3$, are all parallel, we introduced the basis $\{\mathbf{e}_\xi, \mathbf{e}_\eta,\mathbf{e}_z\}$, where $\mathbf{e}_\xi$ is parallel to $\nabla I_i$, and showed that the Finger deformation tensor has a block-diagonal form with respect to either the $\{\mathbf{e}_\xi, \mathbf{e}_\eta\}$ subspace or the $\{\mathbf{e}_\eta, \mathbf{e}_z\}$ subspace. Since $\mathbf{e}_z$ is an eigenvector of $\mathbf{b}$ in the former case, any universal deformation, if one exists, must belong to one of the families already identified in this paper. We then investigated two cases corresponding to the latter and demonstrated that they do not yield any new families of universal deformations. Nevertheless, a complete investigation of the existence of universal deformations when $\nabla I_i$ are parallel and eigenvectors of the Finger deformation tensor is left for future work.
In the case of constant principal invariants, we demonstrated that Family $5$ of universal deformations of incompressible isotropic solids reduces to a subset of \textit{Family $S_4$}, and hence is universal in fiber-reinforced solids. We also showed that homogeneous deformations do not map the straight inextensible fibers into planar curves. 

Since the universality constraints for compressible isotropic Cauchy elastic solids reinforced by a family of inextensible fibers coincide with those for their hyperelastic counterparts when the deformed fibers are either straight lines or planar curves with nonzero curvature, the universal deformations obtained in this study are also universal for the corresponding fiber-reinforced hyperelastic solids.

The results obtained in this work may have applications in the design and mechanical analysis of fiber-reinforced solids in which the fibers are significantly stiffer than the surrounding matrix, including fibrous biological tissues and fiber-reinforced elastomeric composites. In such materials, the mechanical response is strongly influenced by the distribution and geometry of the reinforcing fibers. The present analysis demonstrates that the geometry of the fibers in both the reference and deformed configurations imposes significant restrictions on the admissible universal deformations. In particular, the newly identified families of inhomogeneous universal deformations, involving bending, shearing, torsion, and extension, provide examples of finite deformations that can be sustained independently of the specific constitutive response within the material class considered. These solutions may serve as benchmark problems for assessing numerical methods and computational formulations for fiber-reinforced solids with inextensibility constraints. They may also be useful for examining the predictions of different constitutive models under prescribed deformation fields, with the corresponding boundary tractions depending on the material response. Furthermore, the classification and nonexistence results provide insight into the relationship between fiber geometry and the admissible deformations of reinforced solids. Although the assumption of perfectly inextensible fibers is an idealization, the resulting solutions may provide useful limiting cases for the study of solids reinforced by fibers with very high stiffness relative to the surrounding matrix.

In this study, we investigated universal deformations that map straight fibers into planar curves. However, the case in which the gradients of all the principal invariants are mutually parallel and are eigenvectors of the Finger deformation tensor remains to be investigated. The characterization of universal deformations that map straight fibers into planar curves whose planes are not necessarily parallel would constitute a substantial extension of the present work. A more general direction for future research is the classification of universal deformations in which the deformed fibers are nonplanar curves. Such a classification could be pursued for different reference fiber distributions. Finally, the characterization of universal deformations in solids reinforced by multiple families of inextensible fibers would be another natural extension of the present work.

%

\bibliographystyle{abbrvnat}
\bibliography{ref}

\end{document}